\documentclass[journal]{IEEEtran}
\usepackage[T1]{fontenc}
\usepackage[utf8]{inputenc}
\usepackage{textcomp}
\usepackage{amsmath,amssymb}
\usepackage{graphicx}
\usepackage{booktabs,array,makecell}
\usepackage{cite}
\usepackage[hidelinks]{hyperref}
\begin{document}

\title{RISTO and Intraday Context: Factored Order Book Tokenization and Session Memory for Predicting Limit Order Book Mid-Price Direction}

\author{Jeremias~Shadbolt, Henri~Hansen, and~Juho~Kanniainen%
\thanks{This work has been submitted to the IEEE for possible publication. Copyright may be transferred without notice, after which this version may no longer be accessible.}%
\thanks{J. Shadbolt, H. Hansen, and J. Kanniainen are with Tampere University, Tampere, Finland (e-mail: jeremias.shadbolt@tuni.fi).}}

\markboth{Shadbolt \MakeLowercase{\textit{et al.}}: RISTO and Intraday Context}%
{Shadbolt \MakeLowercase{\textit{et al.}}: RISTO and Intraday Context}

\maketitle

\begin{abstract}
We study two aspects of predicting mid-price direction from limit order book (LOB) events: input representation and temporal modeling. We evaluate discrimination, discrimination by confidence, calibration, and inference latency on 94 days of LOBSTER data for AAPL, TSLA, and NVDA. To isolate the representation, we fix an LSTM and a Transformer classifier and vary only the input. We introduce RISTO (Relative Invariant Structured Tokenization for Order Books), a factored tokenizer that combines discrete embeddings with continuous residuals, and compare it with a LOBERT-style joint-vocabulary encoding and a DeepLOB-style raw order book tensor. To isolate memory, we fix RISTO and compare eight models, from stateless attention and recurrence to cross-window stateful recurrence, attention-based retrieval, and four test-time-training neural memories. RISTO is the best calibrated representation under both models. It outperforms the raw book, and on the LSTM, it retains an advantage when the raw book is given the same event fields. Against the LOBERT-style encoding, it is level at low confidence, more discriminative from confidence 0.6 upward, and lower in expected calibration error (ECE). Carrying a recurrent state through the trading day makes an LSTM more discriminative in every asset and horizon and better calibrated on aggregate, within 1\% of the stateless LSTM's latency. The test-time-training models are 7--25\(\times\) slower, have higher ECE than every baseline, and trail the stateful LSTM by 0.046--0.072 macro-F1. At short event-time horizons, the compact intraday state outperforms both stateless models and test-time training; whether test-time adaptation shows improvement at wall-clock horizons remains open.
\end{abstract}


\section{Introduction}\label{sec:intro}

\IEEEPARstart{P}{redicting} the direction of the mid-price from the limit order book (LOB) is a canonical microstructure problem with a low signal-to-noise ratio, nonstationarity \cite{cao2003svm}, and irregularly timed events \cite{engle1998acd}. We examine two research questions. First (RQ1), holding the downstream model fixed, does a tokenizer that exploits the structure of order book events improve discrimination and calibration over a flat joint-vocabulary encoding and a raw order book? Second (RQ2), does intraday context improve discrimination over fixed-length sequence models, and does test-time training add to what cheaper cross-window state provides?

On representation, tokenizing the event stream gives the largest single improvement, consistent with the findings of LOBERT \cite{lobert}. Under both downstream models, RISTO's in-bin macro-F1 exceeds that of the standardized raw book tensor of DeepLOB \cite{zhang2019deeplob} in every confidence bin, by \(0.153\)--\(0.211\) on an LSTM and \(0.160\)--\(0.309\) on a Transformer from confidence \(0.6\) upward. Further, RISTO is confident more often, with \(13.1\%\) of predictions at or above \(0.7\), against \(3.5\%\) for the raw book on the LSTM. On the LSTM, most of that discrimination gain comes from exposing the message stream, but little of the calibration gain does: given the message fields, the raw book's ECE stays at \(0.072\), against RISTO's \(0.039\), and RISTO still leads it in every confidence bin. Against a LOBERT-style joint-vocabulary encoding \cite{lobert}, RISTO is level at low confidence and ahead from \(0.6\) upward, by \(0.032\)--\(0.060\) in-bin macro-F1 on the LSTM and \(0.035\)--\(0.052\) on the Transformer. It places more of its predictions at or above \(0.7\) (\(13.1\%\) vs.~\(11.7\%\) on the LSTM, \(14.0\%\) vs.~\(12.9\%\) on the Transformer) and has lower NLL, Brier score, and aggregate ECE (\(0.039\) vs.~\(0.049\) on the LSTM, \(0.037\) vs.~\(0.048\) on the Transformer). Its embedding is slower: it takes \(2.9\) ms per \(512\)-event sequence, \(32\%\) of the LSTM's forward pass, and lowers batched LSTM throughput by about a third relative to LOBERT.

On intraday context, the results separate carrying context forward in a fixed-form state (a recurrent state or a cache of window summaries) from adapting a neural memory's parameters at inference. The stateful LSTM raises aggregate macro-F1 from \(0.484\) to \(0.495\) and MCC from \(0.257\) to \(0.269\), exceeds the stateless LSTM on macro-F1 in all 12 asset--horizon cells, and lowers ECE from \(0.037\) to \(0.025\). It takes \(8.3\) ms per \(512\)-event sequence, \(1.01\times\) the stateless LSTM, and attention-based retrieval over past windows adds \(14\%\) to that without improving on the carried state. The four test-time-training memory models have higher ECE than every baseline, trail the stateful LSTM by \(0.046\)--\(0.072\) aggregate macro-F1, and take \(7\)--\(25\times\) as long per sequence. Predictability differs across assets, in line with Kolm et al.~\cite{kolm2023deep}, who relate an LSTM's forecasting performance across 115 Nasdaq stocks to market-microstructure characteristics and find that information-rich stocks are predicted more accurately. Our three assets rank the same way by event rate (Table~\ref{tab:data}). Averaged over horizons and the four baselines, NVDA (\(11.5\)M events per median day) reaches macro-F1 \(0.520\) and MCC \(0.304\), TSLA (\(7.5\)M) \(0.505\) and \(0.272\), and AAPL (\(4.2\)M) \(0.444\) and \(0.209\) (Table S13). AAPL has the lowest macro-F1 and MCC of the three for every baseline at every horizon; NVDA leads TSLA at \(h\le20\), is level with it at \(h=50\), and trails it at \(h=100\). The gain from the carried state is not confined to the more predictable assets: the stateful LSTM leads the stateless LSTM in every asset--horizon cell, and its mean macro-F1 gain is largest on AAPL (\(0.020\), against \(0.006\) on TSLA and \(0.007\) on NVDA).

Existing approaches feed networks raw normalized LOB tensors \cite{zhang2019deeplob}, structured patches \cite{lit2025}, or convolutional features followed by masked self-attention \cite{wallbridge2020}. LOBERT \cite{lobert}, which reports leading performance on mid-price and next-message prediction, maps each event to one entry in a joint vocabulary. None of them handles the three properties of LOB events together. An event is a composite of type, side, price, and size, so a joint vocabulary must enumerate their combinations rather than learn each field's effect. Order sizes and price distances from the mid are heavy-tailed, so uniform bins spend most of their resolution where few events lie, and discretization of any kind discards precision. Prices carry meaning mainly relative to the current mid, whose level drifts across days. RISTO (Relative Invariant Structured Tokenization for Order Books) addresses each property directly: separately embedded fields, quantile bins with bounded within-bin residuals, mid-relative prices, a shared per-level book encoder, and an explicit elapsed-time feature. Each downstream model then receives this structure as input and does not have to learn it.

These models also classify each fixed window independently and discard everything earlier in the session. Volatility clusters within and across trading days \cite{cont2001empirical,andersen1997intraday}, and order flow and liquidity behave as long-memory processes in event time \cite{lillo2004long,bouchaud2009markets}, so information about the prevailing regime may extend beyond a window. State carried across the trading day could retain it, and an adaptive memory could also adjust as the regime shifts. In test-time training (TTT), part of the model, the neural memory, is updated by gradient descent during inference \cite{sun2024ttt,behrouz2025titans}. Memory-augmented and test-time adaptive architectures have helped in long-context language modeling \cite{behrouz2025titans,hwang2024fam}, incremental document and dialogue processing \cite{incremental2025}, and video understanding \cite{wu2022memvit,balazevic2024mcvit,yin2020madrnn,memhier2025}. All our stateful models carry context across the windows of a trading day and are reset at the day boundary. With retention scope held equal, comparing stateless and stateful models measures the value of intraday context, and comparing the TTT models against stateful recurrence and retrieval measures what test-time parameter adaptation adds over these non-adaptive mechanisms.

We answer both questions with controlled ablations on LOBSTER data for AAPL, TSLA, and NVDA at horizons of \(h\in\{10,20,50,100\}\) events. The contributions are as follows:

\begin{enumerate}
\item RISTO, a factored discrete--continuous tokenizer for order book events, evaluated by an ablation that fixes the downstream model and varies only the input. RISTO outperforms the raw book; controls show that most of the discrimination gain comes from exposing the message stream and most of the calibration gain from the encoding. Against a LOBERT-style encoding, RISTO has \(20\)--\(23\%\) lower expected calibration error and, on predictions with confidence of \(0.6\) or more, \(0.032\)--\(0.060\) higher macro-F1. On less confident predictions, their macro-F1 scores differ by less than one seed standard deviation, except that RISTO leads by \(0.037\) on the Transformer in \([0.5,0.6)\). These advantages hold on average across asset--horizon cells. Leave-one-out ablations on the LSTM quantify what PLGS companding, the engineered continuous features, and the book encoder each contribute in the presence of the other two.
\item A controlled comparison of intraday memory for event-level LOB prediction, including, to our knowledge, the first application of TTT neural memory to LOB data. The carried recurrent state improves discrimination in every asset and horizon and puts more predictions in the most confident bin without loss of in-bin discrimination. The stateful LSTM and memory-bank LSTM take \(1.01\times\) and \(1.15\times\) the stateless LSTM's latency, well within the time a window of events takes to arrive at the average event rate. Retrieval and TTT memory add nothing to the carried state at these horizons.
\item An evaluation protocol that reports calibration (ECE, MCE, Brier score, NLL), selective prediction, and inference cost alongside discrimination (macro-F1, MCC), with every model reading the same events. The tokenizer ablation reports the inference cost for its three endpoint representations.
\end{enumerate}

The supplementary material contains Appendices A--H, Tables S1--S17, and Figs. S1 and S2.

\section{Related Work}\label{sec:related}

The FI-2010 benchmark established mid-price movement as a machine-learning task \cite{ntakaris2018}. It was first addressed with CNNs and LSTMs \cite{tsantekidis2017cnn,tsantekidis2017}, with later work refining the LSTM cell's output for high-frequency forecasting \cite{ntakaris2026lstm}. DeepLOB combined convolution with recurrence and demonstrated cross-instrument transfer \cite{zhang2019deeplob}. Attention-based successors followed, from temporal attention over bilinear projections \cite{tran2019tabl} and causal convolution with masked self-attention \cite{wallbridge2020} to dual-attention transformers \cite{berti2025tlob} and patch-based transformers that fine-tune on recent data at inference time \cite{lit2025}. LOBERT then included tokenizing individual messages into a joint vocabulary and pretraining a bidirectional encoder by masked-message modeling \cite{lobert}. Most of this work reports accuracy or F1 on independent fixed windows. We differ in representation, by factoring each event into separately embedded fields rather than treating the book as a tensor or the message as a single token, and in evaluation, by measuring the value of intraday memory with calibration, selective prediction, and inference cost alongside discrimination.

Memory-augmented sequence models \cite{ma2020taxonomy} run from differentiable external memories \cite{graves2014ntm,graves2016dnc,quan2020ealwm} and fast-weight programmers \cite{schmidhuber1992,ba2016,schlag2021} to linear-recurrent and state-space models \cite{katharopoulos2020,gu2023mamba,beck2024xlstm} and test-time training \cite{sun2020ttt,sun2024ttt,behrouz2025titans}. A linear associative memory written by key--value outer products is linear attention, and its delta-rule write is one gradient step on a squared reconstruction error \cite{katharopoulos2020,schlag2021,yang2024deltanet}; the neural memories we study replace the linear inner model with an MLP updated by gradient descent at inference \cite{behrouz2025titans}. Thus, our stateful baselines and neural memories share a framework: all carry state across windows, and they differ in whether that state has a fixed form, such as a hidden vector or a cache of retrieved representations, or resides in weights updated as the sequence unfolds. Unlike inference-time fine-tuning on labeled data \cite{lit2025}, these updates are self-supervised and happen within each forward pass.

A classifier is considered calibrated when its confidence matches its accuracy: of the predictions made with \(80\%\) confidence, some \(80\%\) should be correct. Modern neural networks, however, are often poorly calibrated \cite{guo2017calibration}. Calibration is commonly measured with the expected calibration error (ECE) \cite{naeini2015ece} and proper scoring rules such as the Brier score \cite{brier1950} and negative log-likelihood (NLL). Selective classification measures accuracy on the most confident predictions, trading coverage for risk \cite{geifman2017selective}. In LOB prediction, Bayesian uncertainty has been used for position sizing \cite{zhang2018bdlob}, and benchmarks show that models degrade on new data \cite{prata2024lobcast} and that standard metrics assess forecast quality poorly \cite{briola2025deep}. Yet calibration is rarely reported, although a trading system that sizes or filters positions by confidence depends on it.

\section{Problem Formulation and Data}\label{sec:problem}

A trading session is an ordered event stream \(E=(e_i)_{i=1}^{n}\) with \(e_i=(\tau_i,m_i,B_i)\): a timestamp \(\tau_i\) at nanosecond resolution, a message \(m_i=(\text{type},\text{side},\text{price},\text{size})\) from the LOBSTER taxonomy \cite{huang2011lobster}, and the book \(B_i\) to 10 levels per side. We keep order submissions, partial cancellations, deletions, and visible executions (LOBSTER types 1--4); all event counts, including the horizon \(h\), refer to this filtered stream. The reference mid \(p_i=\tfrac12\big(a_{i}^{(1)}+b_{i}^{(1)}\big)\) is taken from the post-event book, so every label starts from a price a live system can observe at \(\tau_i\). With the relative return \(r_{i,h}=(p_{i+h}-p_i)/p_i\) and a symmetric deadband \(\theta_h\), the label is
\begin{equation}
y_{i,h}=
\begin{cases}
\text{up} & r_{i,h}>+\theta_h,\\
\text{down} & r_{i,h}<-\theta_h,\\
\text{neutral} & \text{otherwise.}
\end{cases}
\end{equation}
For each ticker and horizon, \(\theta_h\) is set on the training days so that the training labels are split equally into three classes. The mid moves in half-tick steps and is often unchanged over a few events, so where more than a third of training mids are unchanged (every ticker at \(h\in\{10,20\}\), AAPL and NVDA at \(h=50\)), we use \(\theta_h=0\): any move of the mid is directional, and neutral means the mid did not move. The realized neutral share is \(68.5\)--\(79.1\%\) at \(h=10\); the equal split is reached only at \(h=100\) and, for TSLA, at \(h=50\) (Table S1, Fig. S1).

The horizon counts events. The median inter-event gap is \(11\)--\(23\,\mu\)s, while the average gap over a median day is \(2\)--\(6\) ms; 100 events can pass in a millisecond inside a burst or take seconds when the book is quiet. Fixed wall-clock horizons, where a horizon spans a set clock interval regardless of activity, are outside the scope of this paper and the subject of ongoing work.

We use event-level LOBSTER data for AAPL, TSLA, and NVDA over \(94\) trading days (1 October 2025--13 February 2026), split chronologically into \(75\) training, \(9\) validation, and \(10\) test days per asset (Table~\ref{tab:data}).

\begin{table}[!t]
\centering
\caption{Dataset profile. Events and windows are the totals across the three splits; median \(\Delta t\) is the per-day median inter-event gap. Every asset has \(75\) training, \(9\) validation, and \(10\) test days. Sessions run 09:30--16:00 ET (\(6.5\) h), apart from the 13:00 ET early closes on 28 November and 24 December.}
\label{tab:data}
\footnotesize
\begin{tabular}{@{}lrrrr@{}}
\toprule
Asset & Events & Med.\ events/day & Windows & Med.\ \(\Delta t\) \\
\midrule
AAPL & \(467\)M & \(4.2\)M & \(0.91\)M & \(11.1\,\mu\)s \\
TSLA & \(690\)M & \(7.5\)M & \(1.35\)M & \(23.0\,\mu\)s \\
NVDA & \(1{,}349\)M & \(11.5\)M & \(2.64\)M & \(21.2\,\mu\)s \\
\bottomrule
\end{tabular}
\end{table}

\section{RISTO Representation}\label{sec:tok}

\begin{figure*}[!t]
\centering
\includegraphics[width=0.8\textwidth]{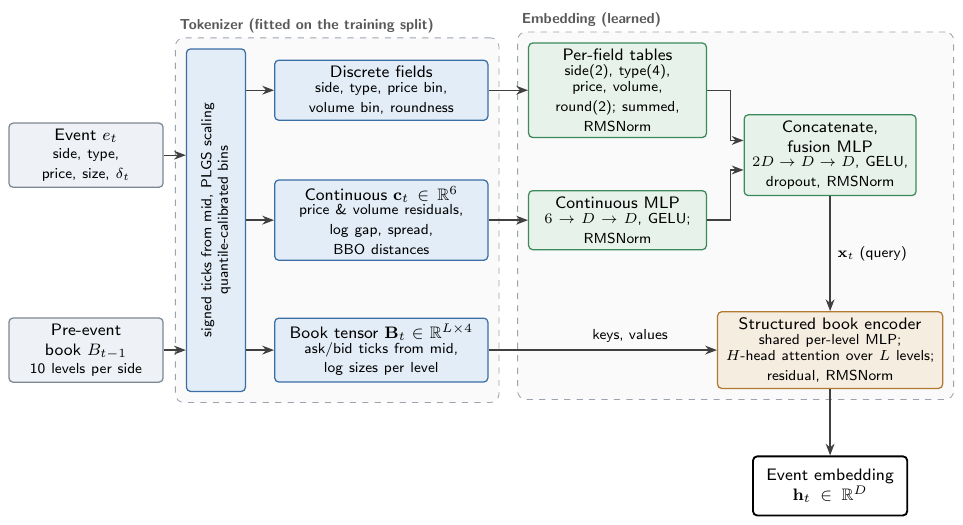}
\caption{RISTO maps each event and its pre-event book, via PLGS scaling and quantile bins, into three streams: five factored discrete fields, a continuous vector \(\mathbf{c}_{t} \in \mathbb{R}^{6}\), and a per-level book tensor \(\mathbf{B}_{t} \in \mathbb{R}^{L \times 4}\). The discrete and continuous streams are fused into \(\mathbf{x}_{t}\), which the book encoder refines by attention over the \(L\) levels (\(\mathbf{x}_{t}\) as query, \(\mathbf{B}_{t}\) as keys and values), giving the event embedding \(\mathbf{h}_{t} \in \mathbb{R}^{D}\).}
\label{fig:tokenizer-embedding}
\end{figure*}

RISTO maps each event to a token made of a factored discrete code and bounded continuous residuals, computed from a signed, mid-relative, scaled view of the book (Fig.~\ref{fig:tokenizer-embedding}). Appendix B gives the full specification.

\subsection{Field Factorization and Quantile Bins}\label{sec:tok-fields}

Each event has five discrete fields: side, message type, price bin, volume bin, and round-lot flag, with cardinalities \((2,4,6,8,2)\). The tokenizer learns one table per field and sums them,
\begin{equation}
\begin{aligned}
z_i={}&e^{\text{side}}_{\kappa^{\text{side}}_i}+e^{\text{type}}_{\kappa^{\text{type}}_i}+e^{\text{pb}}_{\kappa^{\text{pb}}_i}\\
&+e^{\text{vb}}_{\kappa^{\text{vb}}_i}+e^{\text{rd}}_{\kappa^{\text{rd}}_i},
\end{aligned}
\end{equation}
where \(\kappa^{f}_i\) is the code of field \(f\) for event \(e_i\). The \(22\) field vectors replace the \(768\) rows of the full product, and every example trains one row of each table. Therefore, a rare combination is built from rows trained on all examples that share its components \cite{mikolov2013distributed,borisov2024tabular,rendle2010fm}. Because the field vectors are summed, the embedding gives each field the same effect whatever the other fields are: a large volume bin shifts it by the same vector at the best quote as five ticks away. The MLP that fuses it with the continuous features and the attention over the book are nonlinear and can learn some such interactions from the sum.

Price and volume bin edges are quantiles of each ticker's training data, and a bounded residual gives the value's position in its bin \cite{gorishniy2022embeddings}. For a price bin with center \(c_k\) and half-width \(w_k\),
\begin{equation}
u^{\text{p}} = \operatorname{sign}(\Delta)\,\operatorname{clip}\!\left(\frac{|x|-c_k}{w_k},\,-1,\,1\right),
\end{equation}
where \(x=\operatorname{PLGS}(\Delta)\) is the scaled offset of the message price from the mid; the volume residual is computed in log space. Coarse, parameter-cheap bins thereby keep sub-bin resolution.

\subsection{Mid-Relative Prices and Companding}\label{sec:tok-plgs}

Message prices are measured in signed ticks from the pre-event mid, and book quotes are measured as their distance in ticks from the same mid. This removes the drifting price level and makes ``\(+2.5\) ticks from mid'' the same event on every ticker \cite{sirignano2019universal}. Tick distances are compressed by a log-tailed form of LOBERT's piecewise linear-geometric scaling (PLGS) \cite{lobert},
\begin{equation}
\operatorname{PLGS}(x)=\frac{\operatorname{sign}(x)}{\nu_{\max}}
\begin{cases}
|x|, & |x|\le\nu_{s},\\
\nu_{s}+\log(1+|x|-\nu_{s}), & |x|>\nu_{s},
\end{cases}
\end{equation}
with \(\nu_{s}=10\) and \(\nu_{\max}=20\) ticks, and sizes by \(\log(1+v)\).

\subsection{Book Encoder, Elapsed Time, and Composition}\label{sec:tok-book}

The ten-level book is encoded by one per-level MLP shared across levels, followed by cross-attention in which the current event is the query and the levels are keys and values. Each level is a four-vector of the PLGS-scaled ask and bid distances from the mid and their log sizes. Weight sharing is a DeepSets-style prior \cite{zaheer2017deepsets}, so a pattern learned at one depth transfers to all, and the attention step is pooling by multi-head attention \cite{lee2019settransformer} with the event as query. Because events are irregularly sampled, the tokenizer also emits the log-compressed inter-event gap as content, a simpler alternative to learned time representations \cite{xu2019functional,kazemi2019time2vec}. The continuous channel holds six features: the price and volume residuals, gap, spread, and signed distances beyond the best ask and bid. The token and continuous embeddings are RMS-normalized, concatenated, and fused by an MLP; the book encoding is added residually and the sum is RMS-normalized, giving the \([B,T,D]\) input of every model in Section~\ref{sec:memory}.

\subsection{Differences From LOBERT and the Raw Book}\label{sec:tok-contrast}

LOBERT \cite{lobert} maps each message to one token of a flat joint vocabulary on fixed price and volume grids, measures prices from the opposing best quote, fuses a scaled book snapshot through a learned gate, and uses elapsed time only as position, through continuous-time rotary attention. RISTO differs on all five points, so the comparison is between two complete representations. Raw-tensor pipelines, such as DeepLOB \cite{zhang2019deeplob}, feed the standardized depth-ten book and omit the message stream. Our raw controls add the message fields back while keeping the raw encoding, which separates what the model sees from how it is encoded.

\section{Session-Memory Models}\label{sec:memory}

Every model follows the pipeline embedding \(\rightarrow\) model \(\rightarrow\) linear three-class head, with RISTO as the embedding. The eight models differ in how they accumulate information within and across windows (Table~\ref{tab:ladder}); Appendix C describes them in full.

\begin{table*}[!t]
\centering
\caption{The eight models of the memory ablation. PMT: Position-wise Memory Transformer. All share the RISTO embedding, the linear head, and the loss of Section~\ref{sec:protocol-shared}. Every stateful model detaches its carried state at each window boundary and resets it at the start of each trading day (Section~\ref{sec:mem-context}). Inference latency is reported in Section~\ref{sec:res-latency}.}
\label{tab:ladder}
\footnotesize
\begin{tabular}{@{}>{\raggedright\arraybackslash}p{0.22\textwidth}>{\raggedright\arraybackslash}p{0.22\textwidth}>{\raggedright\arraybackslash}p{0.25\textwidth}>{\raggedright\arraybackslash}p{0.23\textwidth}@{}}
\toprule
Model & Within-window mixing & State carried across windows & Memory mechanism \\
\midrule
Transformer & causal attention & none & -- \\
LSTM & gated recurrence & none & -- \\
Stateful LSTM & gated recurrence & hidden and cell states, all layers & -- \\
Memory-bank LSTM & gated recurrence & hidden and cell states; \(\le N\) window summaries & FIFO cache, cross-attention read \\
PMT-Pure & memory writes & memory weights, momentum & gated into the residual stream \\
PMT & memory writes; attention & memory weights, momentum & gated into the residual stream \\
PMT-Stacked & memory writes; attention at the last layer & memory weights, momentum, per layer & stacked; per-layer QKV projections \\
PMT-Recall & memory writes; attention at every layer & memory weights, momentum, per layer & stacked; retrievals as attention context \\
\bottomrule
\end{tabular}
\end{table*}

\subsection{Baselines}\label{baselines}

The Transformer mixes all events of a window under a causal mask, with continuous-time rotary embeddings \cite{su2024roformer} that rotate queries and keys by a clock of accumulated log-compressed gaps. The LSTM \cite{hochreiter1997} uses the standard forget-gate cell, as more complex variants are not expected to add value \cite{greff2017lstm}; however, this is left untested. It reads elapsed time only through the tokenizer, and its stateful variant carries its hidden and cell states across the consecutive windows of a trading day, with truncated backpropagation through time: the state is detached at each window boundary. The memory-bank LSTM adds a first-in-first-out cache of up to \(N\in\{64,128,256\}\) past-window summaries, read by cross-attention with gated fusion.

\subsection{Test-Time-Training Neural Memory}\label{sec:mem-ttt}

\begin{figure*}[!t]
\centering
\includegraphics[width=0.90\textwidth]{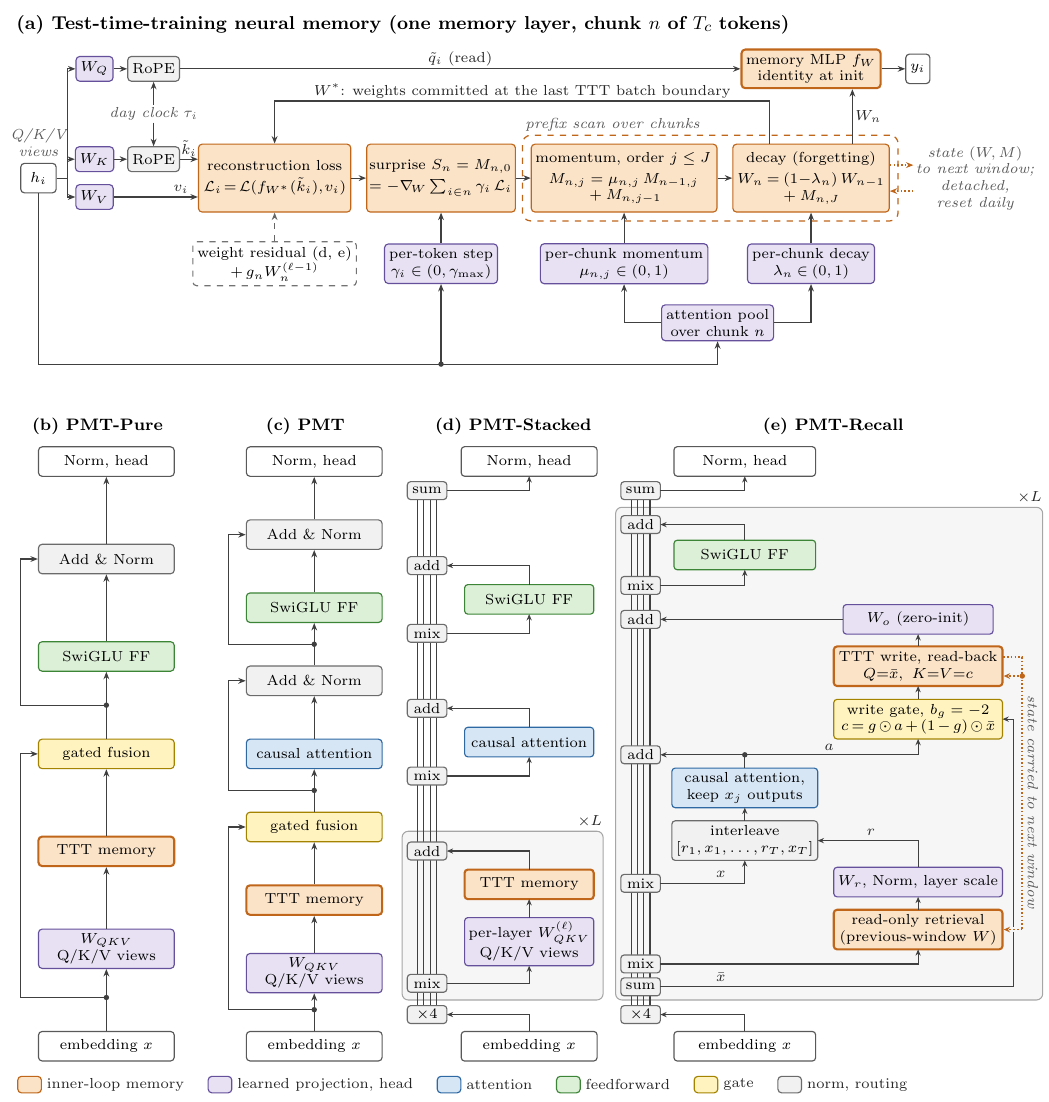}
\caption{Test-time-training neural memory and the four variants. (a) One memory layer for chunk \(n\): keys and queries are rotated by the day's continuous-time clock, the write evaluates the reconstruction loss at the committed weights \(W^{*}\), weights it by the per-token step size, and folds momentum and decay over chunks. A read evaluates the memory MLP at the scanned weights. Every trading day in a batch adapts its own copy of the weights. The dashed input is the weight residual between stacked layers, enabled in all reported runs. (b) PMT-Pure: one memory layer, no attention. (c) PMT: causal attention after the memory. (d) PMT-Stacked: stacked memory layers, with attention after the last. (e) PMT-Recall: read-only retrieval from the previous window's memory, causal attention over interleaved retrieved and current tokens, a gated write, and a read-back through a zero-initialized projection. The state written in one window is the state from which the next window's retrieval and write start, and attention values are carried from layer to layer as a value residual. Orange boxes are the memory of panel (a); Norm is RMSNorm; attention uses the same continuous-time rotary embedding as the memory. In (d) and (e), the four parallel lines are residual streams joined by hyper-connections: ``\(\times 4\)'' copies the embedding into the four streams, ``mix'' is a block's learned weighted read of the streams, ``add'' its learned weighted write to each of them, and ``sum'' their total, \(\bar{x}\) in (e). Appendix C.2 describes each panel in detail.}
\label{fig:ttt-architectures}
\end{figure*}

The memory is a residual MLP \(f_W\) whose weights \(W\) are its state \cite{sun2024ttt,behrouz2025titans} (Fig.~\ref{fig:ttt-architectures}a). Reading is a forward pass; writing moves \(W\) along the negative gradient of a self-supervised key\(\rightarrow\)value reconstruction loss, with queries, keys, and values from separate learned projections. Within each chunk \(n\) of \(T_c\) tokens, a per-token step size \(\gamma_i\in(0,\gamma_{\max})\), a decay \(\lambda_n\in(0,1)\), and \(J\) momentum coefficients \(\mu_{n,j}\) are read by small heads from the residual stream. The surprise of chunk \(n\) is \(S_n = -\nabla_W \sum_{i \in n} \gamma_i\, \mathcal{L}\big(f_W(k_i), v_i\big)\), evaluated at the weights committed at the last TTT batch boundary. Momentum orders are chained, \(M_{n,j} = \mu_{n,j}\, M_{n-1,j} + M_{n,j-1}\) with \(M_{n,0} = S_n\), and \(W_n = (1-\lambda_n)\,W_{n-1} + M_{n,J}\). Because the surprises do not depend on the running weights, both recursions are linear and are folded by an associative prefix scan \cite{martin2018parallelizing}, making TTT tractable at LOB stream lengths. The inner loop updates only the memory MLP's weights; the outer loop trains everything else, including the memory's initial weights.

We call this family the Position-wise Memory Transformer (PMT), a Titans-style adaptation \cite{behrouz2025titans} to order book events in which each key, query, and value represents a single event. The write rule is that of Titans, and our implementation builds on \texttt{titans-pytorch} \cite{wang2025titanspytorch}, from which it takes the chained momentum orders and the weight residual between stacked layers. Our changes are the continuous-time clock that rotates keys and queries, memory carried through the trading day and reset at the next, and, in PMT-Recall, retrieved tokens interleaved with the current ones instead of prepended, a gated write, and a zero-initialized read-back. We instantiate four variants (Fig.~\ref{fig:ttt-architectures}b--e), each adding to the one before. PMT-Pure gates a single memory module into the residual stream, and PMT follows the same module with causal attention. PMT-Stacked and PMT-Recall \cite{behrouz2025titans} stack memory layers. PMT-Stacked applies attention after the last memory layer. PMT-Recall reads the memory as it stood at the end of the previous window, interleaves the retrieved tokens with the current ones for causal attention, and then commits a gated write. PMT-Stacked and PMT-Recall also replace the single residual stream with four parallel streams joined by hyper-connections \cite{zhu2025hyperconnections}: each block reads a learned mixture of the streams and adds its output to every stream with learned weights. These connections take the place of the normalization after each residual addition and, in PMT-Stacked, of the gated fusion. PMT-Pure and PMT keep a single stream.

\subsection{Intraday Context}\label{sec:mem-context}

Each non-overlapping window of \(T=512\) events yields one prediction, for the label of its last event, with a trading day having roughly \(10^4\) windows. The stateful LSTM's context is everything since the open, compressed into a fixed-size state. The memory-bank LSTM, in addition, can retrieve the last \(N\) window summaries. The TTT models carry their memory weights, momentum, and rotary clock across windows, and a window's final event reads weights that include the window's own writes. State is reset at each day's first window in training and evaluation alike, and all models are scored on the same test windows.

\section{Experimental Protocol}\label{sec:protocol}

\subsection{Shared Training}\label{sec:protocol-shared}

Both ablations share the chronological split of Section~\ref{sec:problem} and are trained and evaluated per asset and horizon; a cell is one asset--horizon combination. Every model uses a cross-entropy loss weighted by inverse training-class frequency, a standard cost-sensitive treatment of class imbalance \cite{khan2018costsensitive}, AdamW \cite{loshchilov2019adamw}, mixed precision, and a one-cycle schedule \cite{smith2019superconvergence}. Weights are averaged uniformly over each epoch \cite{izmailov2018swa}, and early stopping and checkpoint selection use validation macro-F1. Each configuration is trained from scratch under eight seeds, and results are seed means.

\subsection{Tokenizer Ablation}\label{sec:protocol-tok}

We fix the downstream model, a stateless LSTM or Transformer with one fixed configuration per model and horizon (Table S4), and vary only the input (Table S2). RISTO and a reimplementation of LOBERT's representation, without its pretraining, encoder, or decoding heads, are the two tokenized endpoints; both read the same pre-event book. Our fitted LOBERT-style vocabulary covers all \(266\) feasible combinations of its grids. The original vocabulary of \(293\) tokens includes three reserved tokens, adds a fifth message type for hidden orders, and was fit on 2015 Nasdaq ITCH data for four other stocks \cite{lobert}. Three DeepLOB-style controls \cite{zhang2019deeplob} use the depth-ten book as a 40-vector, z-scored causally with the moments of up to five preceding days. Raw (linear) projects it linearly; raw (MLP) uses a two-layer MLP as a capacity control; and raw \(+\) msg appends the message fields RISTO ingests (z-scored price, size, and gap; side; and one-hot type) as an information-matching control. Three leave-one-out variants replace PLGS with linear scaling (RISTO \(-\) PLGS), withhold the book (RISTO \(-\) book), or replace the engineered continuous features with raw z-scored counterparts at equal parameter count (RISTO raw-continuous). The endpoints run on both models; the other variants on the LSTM only. We also time the forward pass on one NVIDIA GH200 (Appendix~D.3).

\subsection{Memory Ablation}\label{sec:protocol-mem}

We fix RISTO and vary the downstream model across the eight models of Section~\ref{sec:memory}, with a majority-class predictor and a class-prior sampler as floors. Each model is tuned separately for every cell with \(16\) trials of a multivariate TPE sampler \cite{bergstra2011tpe} and a median pruner \cite{akiba2019optuna}, and the selected configuration is retrained under eight seeds (Appendix H). Latency is the median single-sequence forward pass on a GH200, embedding included, with stateful models carrying state between calls.

\subsection{Metrics}\label{sec:metrics}

Discrimination is measured by macro-F1 and the Matthews correlation coefficient (MCC) \cite{matthews1975,gorodkin2004}. Calibration is measured by ECE and MCE over six top-label confidence bins, \([1/3,0.5)\), \([0.5,0.6)\), \([0.6,0.7)\), \([0.7,0.8)\), \([0.8,0.9)\), and \([0.9,1]\), and by the Brier score and NLL \cite{murphy1973,brier1950}. For selective prediction, we report the coverage of each bin and the macro-F1 within it (tokenizer ablation), or the coverage and macro-F1 at or above each threshold (memory ablation). Because the bins are defined on raw confidence, we read coverage together with calibration.

\section{Results}\label{sec:results}

All results are means over the 12 cells and eight seeds. The tokenizer ablation uses fixed configurations, so its RISTO rows differ from the tuned models of the memory ablation.

\subsection{Tokenizer Ablation}\label{sec:res-tok}

\paragraph{Finding T1: against the LOBERT-style encoding, RISTO is level at low confidence, more discriminative at high confidence, confident more often, and better calibrated}

\begin{figure*}[!t]
\centering
\includegraphics[width=0.9\textwidth]{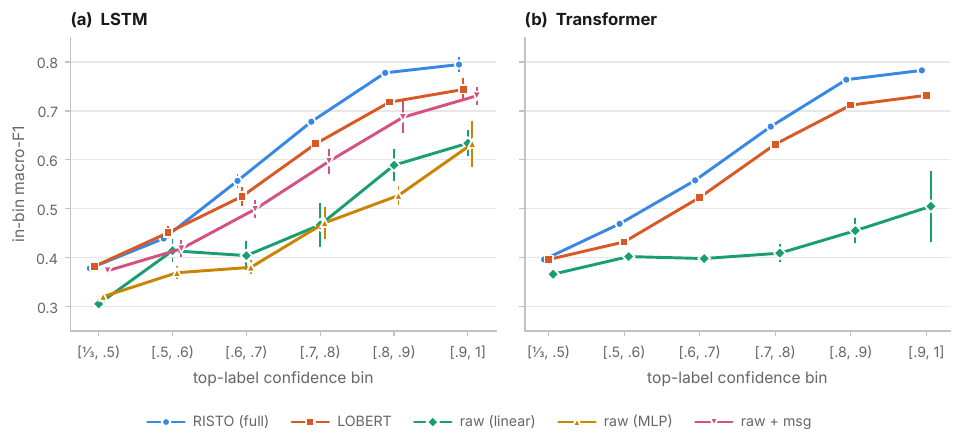}
\caption{Tokenizer ablation: in-bin macro-F1 per top-label confidence bin, mean over 12 cells and eight seeds; whiskers: seed standard deviation. (a) LSTM, endpoints and raw-book controls. (b) Transformer, endpoints. Appending the message fields to the raw book (raw \(+\) msg) recovers most, but not all, of RISTO's lead over raw (linear); a heavier projection (raw (MLP)) does not. Coverage per bin is shown in Table S5.}
\label{fig:tok-inbin}
\end{figure*}

On the LSTM, RISTO's in-bin macro-F1 leads LOBERT's in every bin from \(0.6\) upward, by \(0.032\)--\(0.060\), most in \([0.8,0.9)\) (\(0.778\) vs.~\(0.718\)); in the two lowest bins, it trails by \(0.004\) and \(0.012\), within LOBERT's seed standard deviation (Fig.~\ref{fig:tok-inbin}). On the Transformer, the two are level in the lowest bin, and RISTO leads in every other, by \(0.035\)--\(0.052\). RISTO places more predictions at or above confidence \(0.7\) (\(13.1\%\) vs.~\(11.7\%\) on the LSTM, \(14.0\%\) vs.~\(12.9\%\) on the Transformer) and has \(20\)--\(23\%\) lower ECE, with lower MCE, Brier score, and NLL on both models (Table~\ref{tab:tok_ece}). On the Transformer, both encodings receive elapsed time through the same rotary positions and RISTO still leads, so its gap feature does not account for the difference.

\begin{table*}[!t]
\centering
\caption{Tokenizer ablation: calibration (lower is better), means over 12 cells and eight seeds. Seed standard deviations are presented in Table S6. Conditions marked -- on the Transformer were run on the LSTM only. Bold marks the best value in each column.}
\label{tab:tok_ece}
\footnotesize
\begin{tabular}{@{}lrrrrrrrr@{}}
\toprule
& \multicolumn{4}{c}{LSTM} & \multicolumn{4}{c}{Transformer} \\
\cmidrule(lr){2-5}\cmidrule(l){6-9}
Representation & ECE & MCE & Brier & NLL & ECE & MCE & Brier & NLL \\
\midrule
RISTO (full) & \textbf{0.039} & \textbf{0.081} & \textbf{0.576} & \textbf{0.952} & \textbf{0.037} & \textbf{0.089} & \textbf{0.572} & \textbf{0.949} \\
LOBERT & 0.049 & 0.101 & 0.592 & 0.972 & 0.048 & 0.098 & 0.589 & 0.991 \\
raw (linear) & 0.072 & 0.245 & 0.641 & 1.055 & 0.070 & 0.207 & 0.605 & 1.004 \\
raw (MLP) & 0.099 & 0.228 & 0.646 & 1.062 & -- & -- & -- & -- \\
raw \(+\) msg & 0.072 & 0.144 & 0.635 & 1.032 & -- & -- & -- & -- \\
RISTO \(-\) PLGS & 0.052 & 0.124 & 0.601 & 0.992 & -- & -- & -- & -- \\
RISTO raw-continuous & 0.053 & 0.112 & 0.597 & 0.986 & -- & -- & -- & -- \\
RISTO \(-\) book & 0.050 & 0.100 & 0.594 & 0.982 & -- & -- & -- & -- \\
\bottomrule
\end{tabular}
\end{table*}

RISTO's advantage costs inference time (Table~\ref{tab:tok_cost}): its embedding takes \(2.94\) ms per window against LOBERT's \(1.16\) ms, and under batching, it cuts LSTM throughput by about a third and more than doubles peak memory. The rest of the classifier costs the same for all three representations.

\begin{table*}[!t]
\centering
\caption{Inference cost at the fixed configurations (one NVIDIA GH200): median latency in ms per \(512\)-event window of the embedding alone and of the full classifiers; the embedding's share of the LSTM latency; LSTM throughput (\(10^3\) sequences/s) and peak memory (MiB) at \(256\) windows per batch; CPU tokenization rate (\(10^6\) messages/s). GPU cost depends only on tensor shapes and the model configuration, which all assets share, so it is measured on TSLA on the first test day, 2 February 2026. Latencies are medians over \(200\) passes after \(10\) warm-up passes, timed with CUDA events and averaged over horizons; the embedding is timed in the LSTM runs. Tokenization excludes file reading and parsing and uses the median of three repeats. Fig. S2 plots the same measurements. Bold marks the best value in each column (highest for throughput and tokenization rate, lowest for the rest).}
\label{tab:tok_cost}
\footnotesize
\begin{tabular}{@{}lrrrrrrr@{}}
\toprule
Representation & \makecell[r]{Emb.\\(ms)} & \makecell[r]{LSTM\\(ms)} & \makecell[r]{Transf.\\(ms)} & \makecell[r]{Emb.\\share} & \makecell[r]{Through-\\put} & \makecell[r]{Memory\\(MiB)} & \makecell[r]{Tokeni-\\zation} \\
\midrule
RISTO & 2.94 & 9.27 & 7.90 & 31.7\% & 15.5 & 2,394 & 0.50 \\
LOBERT & 1.16 & 7.88 & 7.15 & 14.7\% & 24.2 & \textbf{986} & 0.50 \\
raw (linear) & \textbf{0.31} & \textbf{7.18} & \textbf{6.56} & \textbf{4.3\%} & \textbf{25.8} & 1,047 & \textbf{0.92} \\
\bottomrule
\end{tabular}
\end{table*}

\paragraph{Finding T2: tokenizing the event stream outperforms the raw book; given the same message fields, the raw book recovers most of the discrimination gap but little of the calibration gap}

From confidence \(0.6\) upward, RISTO's in-bin macro-F1 exceeds raw (linear) by \(0.153\)--\(0.211\) on the LSTM and \(0.160\)--\(0.309\) on the Transformer. On the LSTM, the raw book is rarely confident, with \(84.2\%\) of predictions below \(0.5\) and \(3.5\%\) at or above \(0.7\), against RISTO's \(49.1\%\) and \(13.1\%\). Raw (MLP), with \(14\times\) the projection parameters, is less often confident than raw (linear) and worse calibrated (ECE \(0.099\) vs.~\(0.072\)), so projection capacity does not explain the gap. Raw \(+\) msg recovers \(52\)--\(62\%\) of RISTO's in-bin lead over raw (linear) from \(0.6\) upward and raises the share at or above \(0.7\) to \(10.2\%\), but closes none of the ECE gap (\(0.072\)), \(9\%\) of the Brier gap, and \(22\%\) of the NLL gap. At matched information, RISTO still leads in every bin, by \(0.058\)--\(0.091\) from \(0.6\) upward, with ECE \(0.039\) against \(0.072\). LOBERT also leads raw \(+\) msg on every calibration measure, closing \(70\)--\(88\%\) of the gap from raw (linear) to RISTO.

\subsection{RISTO Component Ablation}\label{sec:res-loo}

\paragraph{Finding T3: each of RISTO's mechanisms is needed for its calibration and its confident tail}

Removing any one mechanism raises ECE from \(0.039\) to \(0.050\)--\(0.053\) and worsens MCE, Brier score, and NLL (Table~\ref{tab:tok_ece}). Each removal also shrinks the share of predictions at or above confidence \(0.7\) from \(13.1\%\) to \(8.7\)--\(9.4\%\), below raw \(+\) msg, and lowers in-bin macro-F1 in every bin. The book encoder matters most between confidence \(0.6\) and \(0.9\), where its removal costs \(0.090\)--\(0.125\) in-bin macro-F1; replacing PLGS costs most on MCE, Brier score, and NLL.

\subsection{Memory Ablation}\label{sec:res-mem}

\paragraph{Finding M1: cross-window state improves discrimination and calibration together; test-time memory lowers discrimination and raises calibration error, with marginal gains on the proper scoring rules}

\begin{figure*}[!t]
\centering
\includegraphics[width=0.75\textwidth]{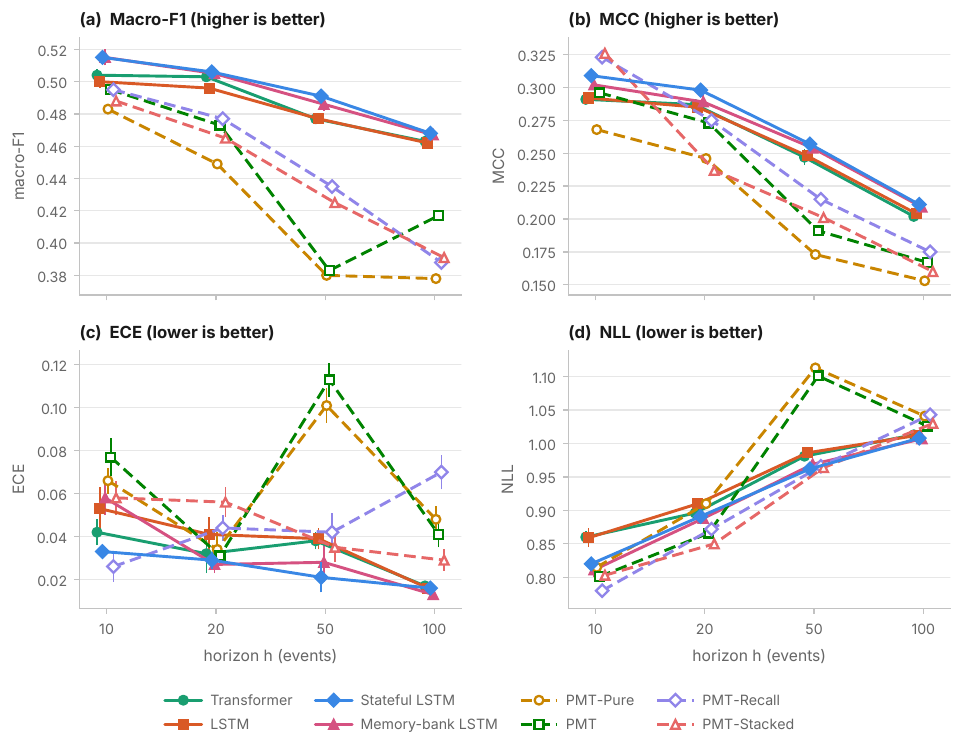}
\caption{Memory ablation by horizon, averaged over AAPL, NVDA, and TSLA; mean over eight seeds; whiskers: seed standard deviation. Solid lines: baselines; dashed lines: TTT variants. (a) Macro-F1 and (b) MCC: the stateful LSTM has the highest macro-F1 at every horizon (tied with the memory-bank LSTM at \(h = 10\)). (c) ECE: the stateful LSTM's gain over the LSTM is concentrated at \(h \le 50\); PMT-Pure and PMT peak at \(h = 50\), driven by AAPL. (d) NLL.}
\label{fig:mem-horizon}
\end{figure*}

The stateful LSTM improves every aggregate measure over the stateless LSTM (Table~\ref{tab:mem_aggregate}): macro-F1 \(0.495\) against \(0.484\), MCC \(0.269\) against \(0.257\), and the lowest ECE (\(0.025\) against \(0.037\)) and MCE of any model. It exceeds the LSTM on macro-F1, MCC, and NLL in all 12 cells (Table S13), by less than \(0.005\) macro-F1 in five. The discrimination gain is largest at \(h=10\), and the calibration gain is confined to \(h\le50\) (Fig.~\ref{fig:mem-horizon}). In the four cells where both LSTMs were tuned to the same single-layer architecture, the stateful LSTM leads in all four (mean \(0.007\) macro-F1). The memory-bank LSTM matches the stateful LSTM on macro-F1, Brier score, and NLL and trails it on MCC, ECE, and MCE.

\begin{table*}[!t]
\centering
\caption{Memory ablation, means over 12 cells and eight seeds; Table S7 adds seed standard deviations, and Tables S8 and S9 break the results down by horizon. Higher is better for macro-F1 and MCC, lower for the rest. ms/seq is the median single-sequence latency on an NVIDIA GH200, embedding included. PMT variants as in Table~\ref{tab:ladder}. Bold marks the best value in each quality column.}
\label{tab:mem_aggregate}
\footnotesize
\begin{tabular}{@{}lrrrrrrr@{}}
\toprule
Model & macro-F1 & MCC & ECE & MCE & Brier & NLL & ms/seq \\
\midrule
Transformer & 0.487 & 0.257 & 0.032 & 0.085 & 0.566 & 0.937 & 6.9 \\
LSTM & 0.484 & 0.257 & 0.037 & 0.076 & 0.569 & 0.942 & 8.2 \\
Stateful LSTM & \textbf{0.495} & \textbf{0.269} & \textbf{0.025} & \textbf{0.062} & 0.557 & 0.920 & 8.3 \\
Memory-bank LSTM & 0.493 & 0.264 & 0.031 & 0.075 & 0.556 & 0.919 & 9.4 \\
PMT-Pure & 0.423 & 0.210 & 0.062 & 0.130 & 0.579 & 0.970 & 60.5 \\
PMT & 0.442 & 0.232 & 0.065 & 0.114 & 0.570 & 0.949 & 62.5 \\
PMT-Recall & 0.449 & 0.247 & 0.046 & 0.095 & 0.555 & 0.915 & 208.1 \\
PMT-Stacked & 0.442 & 0.231 & 0.045 & 0.078 & \textbf{0.551} & \textbf{0.912} & 195.6 \\
\bottomrule
\end{tabular}
\end{table*}

The TTT models reach aggregate macro-F1 \(0.423\)--\(0.449\) and MCC \(0.210\)--\(0.247\), below every baseline; only at \(h=10\) do PMT-Stacked and PMT-Recall reach the highest MCC of any model (\(0.326\) and \(0.323\) against \(0.309\)). Each has a higher ECE than every baseline (\(0.045\)--\(0.065\) against \(0.025\)--\(0.037\)). PMT-Stacked and PMT-Recall have the lowest Brier score and NLL, by at most \(0.006\) and \(0.008\), a lead that comes from AAPL at \(h=50\), where PMT-Pure and PMT are badly miscalibrated; without that cell, PMT-Stacked and PMT-Recall are level with the memory-bank LSTM (Appendix F.1).

\subsection{Selective Prediction}\label{sec:res-selective}

\paragraph{Finding M2: the carried state keeps at least as many confident predictions and is more discriminative at every threshold}

\begin{figure*}[!t]
\centering
\includegraphics[width=0.75\textwidth]{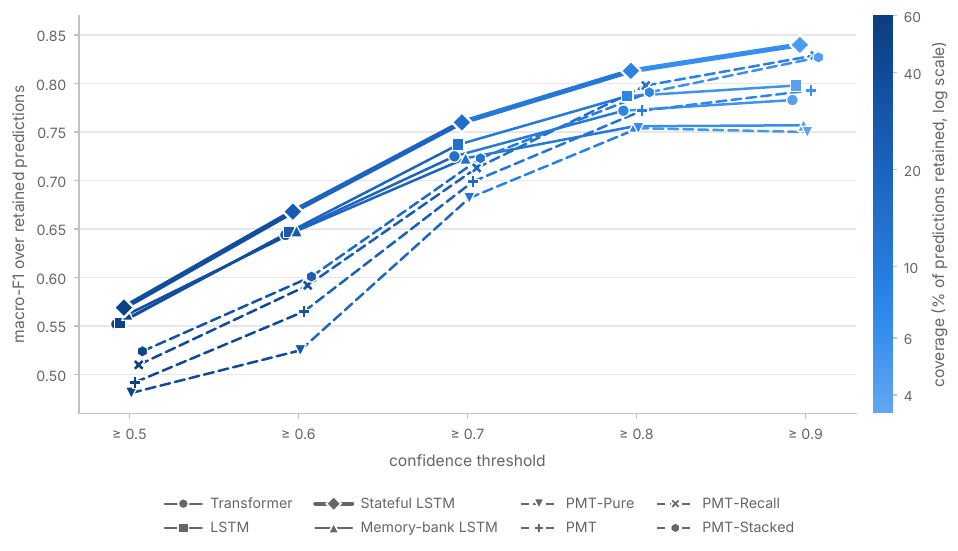}
\caption{Selective prediction: macro-F1 over the predictions retained at each confidence threshold, mean over 12 cells and eight seeds. Marker and segment color give coverage on a logarithmic scale; marker shape and line style identify the model (solid: baselines; dashed: TTT variants), with the stateful LSTM drawn heavier. The stateful LSTM has the highest retained macro-F1 at every threshold while retaining at least as many predictions as the LSTM.}
\label{fig:coverage}
\end{figure*}

For every model, \(82\)--\(88\%\) of predictions fall below confidence \(0.7\). The stateful LSTM retains at least as many predictions as the LSTM at every threshold and is more discriminative at every threshold, by \(0.016\) macro-F1 at \(0.5\) rising to \(0.042\) at \(0.9\), where it holds \(4.7\%\) of predictions against \(4.1\%\) (Fig.~\ref{fig:coverage}, Table S10). It is the only baseline that improves on the LSTM in both coverage and macro-F1 at every threshold, and its lower ECE shows that the extra confidence is warranted. The memory-bank LSTM nearly matches its coverage but falls below the LSTM's macro-F1 from \(0.7\) upward. Two TTT models retain more predictions than any baseline at every threshold, at lower macro-F1 than the LSTM up to \(0.7\), and no TTT model matches the stateful LSTM at any threshold.

\subsection{Latency}\label{sec:res-latency}

\paragraph{Finding M3: carrying state is nearly free; test-time training is 7--25 times slower}

The stateful LSTM takes \(8.27\) ms per \(512\)-event sequence, \(1.01\times\) the LSTM, and the retrieval cache adds \(14\%\); the TTT models take \(7.3\)--\(25\times\) as long as the stateful LSTM (Table~\ref{tab:mem_aggregate}). A model keeps pace if it scores a window before the next \(512\) events arrive: \(1.0\)--\(2.9\) s at the average pace of a median day, which every model meets, and \(5.7\)--\(11.8\) ms at the median inter-event gap inside bursts, which the baselines meet on NVDA and TSLA and exceed on AAPL by up to \(1.7\times\), while the TTT models exceed every burst budget by \(5.1\)--\(37\times\). The budget measures throughput only: at \(h=10\), the horizon spans about \(0.1\)--\(0.25\) ms at the median gap, so during bursts, every model returns its forecast after the predicted move has resolved (Appendix F.3).

\section{Discussion}\label{sec:disc}

For RQ1, the largest step in discrimination over a DeepLOB-style snapshot is informational: routing the message fields through the raw projection recovers \(52\)--\(62\%\) of RISTO's in-bin lead from confidence \(0.6\) upward, and projection capacity does not substitute for it. Calibration depends instead on the encoding. The same fields leave ECE unchanged, while both tokenized encodings close most of the calibration gap. What remains at matched information, \(0.058\)--\(0.091\) in-bin macro-F1 from \(0.6\) upward and lower ECE, MCE, NLL, and Brier score, is the contribution of the encoding. Against LOBERT, RISTO's advantage lies in the confident tail, where a live system would act. The two encodings are level across the least confident half of predictions, which is consistent with factorization having little to generalize to here: LOBERT's coarse grids leave no feasible field combination unobserved in training. The price is an embedding that adds \(1.4\) ms per window, costs about a third of the batched throughput, and more than doubles peak memory. The book encoder holds \(321{,}192\) of the embedding's \(477{,}632\) parameters and probably most of its peak memory, so it is where that cost could be recovered, although it carries much of the confident tail (Finding T3).

For RQ2, intraday context helps, and its simplest form captures the benefit. Carrying an LSTM's state through the day improves discrimination in every cell, improves calibration on aggregate, and makes predictions more decisive, at \(1\%\) added latency, which leaves a recurrent model more than two orders of magnitude inside the average event rate and near the burst-pace budget. The gains are small in absolute terms (\(0.011\) macro-F1, \(0.012\) ECE) but consistent across cells and seeds. Explicit retrieval adds latency and no discrimination, and test-time adaptation lowers discrimination and raises calibration error at \(7\)--\(25\times\) the latency, beyond the burst-pace budget on every name. A plausible reason, which we do not test, is that a move over \(10\)--\(100\) events is driven mostly by the immediate state of the book, so day-long history has little to explain. This motivates a study at wall-clock horizons, where the target can span enough of the session for slowly varying regime information to carry predictive weight and where an online-adapting memory has, in principle, the most room to contribute. There, the \(7\)--\(25\times\) latency cost of test-time training may also be easier to justify.

\section{Limitations}\label{sec:lim}

The memory ablation is controlled in architecture but not in tuning: 16 trials cover the TTT models' larger search spaces least, so small differences may partly reflect tuning effort. The tokenizer controls and leave-one-out run on the LSTM only, and session memory is not tested with the LOBERT representation. The study uses event time and short horizons, leaving wall-clock horizons unexplored, and covers three liquid US equities from one provider. Calibration is reported without temperature scaling, which would also move predictions between confidence bins, so the coverage comparisons of Findings T1--T3 and M2 are specific to uncalibrated outputs. The class-weighted loss shifts probabilities toward minority classes, as class rebalancing is known to do \cite{fernando2022dwb,dong2025calibsurvey}, so absolute calibration errors partly reflect the weighting, most at the imbalanced short horizons; because every model shares the loss, the comparisons between models are unaffected in kind. Reported uncertainty is seed variation only and does not capture variation across the 10 test days. Thus, small differences, such as the \(0.011\) aggregate macro-F1 gain from the carried state, are not tested for significance across days, and the test period covers a single market regime.

\section{Conclusion}\label{sec:conc}

RISTO exposes the message stream directly in the input. Under a fixed causal model, it outperforms the raw order book, retains an advantage over the raw book once the message fields are exposed, most clearly in calibration, and matches a LOBERT-style encoding at low confidence while leading it at high confidence and in calibration, at the cost of a more expensive embedding. With RISTO fixed, carrying a recurrent state through the trading day makes the model more discriminative in every asset and horizon, better calibrated on aggregate, and more decisive at the confident end. Retrieval over past windows adds cost without adding discrimination, and test-time-training neural memory does not pay off at short event horizons: it has higher ECE than every baseline, trails the stateful LSTM by \(0.046\)--\(0.072\) aggregate macro-F1, and takes \(7\)--\(25\times\) its latency. Whether test-time learning becomes worthwhile at wall-clock horizons remains an open question.

\section*{Acknowledgment}
The authors wish to acknowledge CSC -- IT Center for Science, Finland, for computational resources.


\begin{thebibliography}{99}

\bibitem{cao2003svm}
L. J. Cao and F. E. H. Tay, ``Support vector machine with adaptive parameters in financial time series forecasting,'' \emph{IEEE Trans. Neural Netw.}, vol.~14, no.~6, pp.~1506--1518, 2003, doi: 10.1109/TNN.2003.820556.

\bibitem{engle1998acd}
R. F. Engle and J. R. Russell, ``Autoregressive conditional duration: A new model for irregularly spaced transaction data,'' \emph{Econometrica}, vol.~66, no.~5, pp.~1127--1162, 1998, doi: 10.2307/2999632.

\bibitem{lobert}
E. Linna, K. Baltakys, A. Iosifidis, and J. Kanniainen, ``LOBERT: Generative AI foundation model for limit order book messages,'' in \emph{Proc. NeurIPS Workshop Generative AI Finance}, 2025, arXiv:2511.12563.

\bibitem{zhang2019deeplob}
Z. Zhang, S. Zohren, and S. Roberts, ``DeepLOB: Deep convolutional neural networks for limit order books,'' \emph{IEEE Trans. Signal Process.}, vol.~67, no.~11, pp.~3001--3012, 2019.

\bibitem{kolm2023deep}
P. N. Kolm, J. Turiel, and N. Westray, ``Deep order flow imbalance: Extracting alpha at multiple horizons from the limit order book,'' \emph{Math. Finance}, vol.~33, no.~4, pp.~1044--1081, 2023.

\bibitem{lit2025}
Y. Xiao, C. Ventre, Y. Wang, H. Li, Y. Huan, and B. Liu, ``LiT: Limit order book transformer,'' \emph{Front. Artif. Intell.}, vol.~8, Art. no.~1616485, 2025.

\bibitem{wallbridge2020}
J. Wallbridge, ``Transformers for limit order books,'' 2020, \emph{arXiv:2003.00130}.

\bibitem{cont2001empirical}
R. Cont, ``Empirical properties of asset returns: Stylized facts and statistical issues,'' \emph{Quant. Finance}, vol.~1, no.~2, pp.~223--236, 2001, doi: \href{https://doi.org/10.1080/713665670}{10.1080/713665670}.

\bibitem{andersen1997intraday}
T. G. Andersen and T. Bollerslev, ``Intraday periodicity and volatility persistence in financial markets,'' \emph{J. Empirical Finance}, vol.~4, no.~2--3, pp.~115--158, 1997.

\bibitem{lillo2004long}
F. Lillo and J. D. Farmer, ``The long memory of the efficient market,'' \emph{Stud. Nonlinear Dyn. Econometrics}, vol.~8, no.~3, 2004, doi: \href{https://doi.org/10.2202/1558-3708.1226}{10.2202/1558-3708.1226}.

\bibitem{bouchaud2009markets}
J.-P. Bouchaud, J. D. Farmer, and F. Lillo, ``How markets slowly digest changes in supply and demand,'' in \emph{Handbook of Financial Markets: Dynamics and Evolution}, T. Hens and K. R. Schenk-Hopp\'{e}, Eds. Amsterdam, The Netherlands: North-Holland, 2009, pp.~57--160, arXiv:0809.0822.

\bibitem{sun2024ttt}
Y. Sun, X. Li, K. Dalal \emph{et al.}, ``Learning to (learn at test time): RNNs with expressive hidden states,'' in \emph{Proc. 42nd Int. Conf. Mach. Learn. (ICML)}, 2025, pp.~57503--57522, arXiv:2407.04620.

\bibitem{behrouz2025titans}
A. Behrouz, P. Zhong, and V. Mirrokni, ``Titans: Learning to memorize at test time,'' in \emph{Proc. Adv. Neural Inf. Process. Syst. (NeurIPS)}, 2025, arXiv:2501.00663.

\bibitem{hwang2024fam}
D. Hwang, W. Wang, Z. Huo, K. C. Sim, and P. Moreno Mengibar, ``TransformerFAM: Feedback attention is working memory,'' 2024, \emph{arXiv:2404.09173}.

\bibitem{incremental2025}
W. Li, Y. Wang, J. Shi, W. Zhou, Q. Tian, and H. Li, ``Incremental transformer: Efficient encoder for incremented text over MRC and conversation tasks,'' in \emph{Proc. 31st Int. Conf. Comput. Linguist. (COLING)}, 2025, pp.~8819--8829.

\bibitem{wu2022memvit}
C.-Y. Wu, Y. Li, K. Mangalam, H. Fan, B. Xiong, J. Malik, and C. Feichtenhofer, ``MeMViT: Memory-augmented multiscale vision transformer for efficient long-term video recognition,'' in \emph{Proc. IEEE/CVF Conf. Comput. Vis. Pattern Recognit. (CVPR)}, 2022, arXiv:2201.08383.

\bibitem{balazevic2024mcvit}
I. Bala\v{z}evi\'{c}, Y. Shi, P. Papalampidi, R. Chaabouni, S. Koppula, and O. J. H\'{e}naff, ``Memory consolidation enables long-context video understanding,'' in \emph{Proc. 41st Int. Conf. Mach. Learn. (ICML)}, 2024, pp.~2527--2542, arXiv:2402.05861.

\bibitem{yin2020madrnn}
C. Yin, J. Tang, Z. Xu, and Y. Wang, ``Memory augmented deep recurrent neural network for video question answering,'' \emph{IEEE Trans. Neural Netw. Learn. Syst.}, vol.~31, no.~9, pp.~3159--3167, 2020, doi: 10.1109/TNNLS.2019.2938015.

\bibitem{memhier2025}
B. Zhang, J. Gao, and Y. Yuan, ``Memory-enhanced hierarchical transformer for video paragraph captioning,'' \emph{Neurocomputing}, vol.~615, Art. no.~128835, 2025.

\bibitem{ntakaris2018}
A. Ntakaris, M. Magris, J. Kanniainen, M. Gabbouj, and A. Iosifidis, ``Benchmark dataset for mid-price forecasting of limit order book data with machine learning methods,'' \emph{J. Forecasting}, vol.~37, no.~8, pp.~852--866, 2018.

\bibitem{tsantekidis2017cnn}
A. Tsantekidis, N. Passalis, A. Tefas, J. Kanniainen, M. Gabbouj, and A. Iosifidis, ``Forecasting stock prices from the limit order book using convolutional neural networks,'' in \emph{Proc. IEEE 19th Conf. Bus. Informat. (CBI)}, 2017, pp.~7--12.

\bibitem{ntakaris2026lstm}
A. Ntakaris, M. Gabbouj, and J. Kanniainen, ``Optimizing the output of long short-term memory cell for high-frequency forecasting in financial markets,'' \emph{IEEE Trans. Neural Netw. Learn. Syst.}, vol.~37, no.~2, pp.~795--808, 2026, doi: 10.1109/TNNLS.2025.3611887.

\bibitem{tsantekidis2017}
A. Tsantekidis, N. Passalis, A. Tefas, J. Kanniainen, M. Gabbouj, and A. Iosifidis, ``Using deep learning to detect price change indications in financial markets,'' in \emph{Proc. 25th Eur. Signal Process. Conf. (EUSIPCO)}, 2017.

\bibitem{tran2019tabl}
D. T. Tran, A. Iosifidis, J. Kanniainen, and M. Gabbouj, ``Temporal attention-augmented bilinear network for financial time-series data analysis,'' \emph{IEEE Trans. Neural Netw. Learn. Syst.}, vol.~30, no.~5, pp.~1407--1418, 2019, doi: 10.1109/TNNLS.2018.2869225.

\bibitem{berti2025tlob}
L. Berti and G. Kasneci, ``TLOB: A novel transformer model with dual attention for price trend prediction with limit order book data,'' 2025, \emph{arXiv:2502.15757}.

\bibitem{ma2020taxonomy}
Y. Ma and J. C. Pr\'{i}ncipe, ``A taxonomy for neural memory networks,'' \emph{IEEE Trans. Neural Netw. Learn. Syst.}, vol.~31, no.~6, pp.~1780--1793, 2020, doi: 10.1109/TNNLS.2019.2926466.

\bibitem{graves2014ntm}
A. Graves, G. Wayne, and I. Danihelka, ``Neural Turing machines,'' 2014, \emph{arXiv:1410.5401}.

\bibitem{graves2016dnc}
A. Graves \emph{et al.}, ``Hybrid computing using a neural network with dynamic external memory,'' \emph{Nature}, vol.~538, pp.~471--476, 2016.

\bibitem{quan2020ealwm}
Z. Quan, W. Zeng, X. Li, Y. Liu, Y. Yu, and W. Yang, ``Recurrent neural networks with external addressable long-term and working memory for learning long-term dependences,'' \emph{IEEE Trans. Neural Netw. Learn. Syst.}, vol.~31, no.~3, pp.~813--826, 2020, doi: 10.1109/TNNLS.2019.2910302.

\bibitem{schmidhuber1992}
J. Schmidhuber, ``Learning to control fast-weight memories: An alternative to dynamic recurrent networks,'' \emph{Neural Comput.}, vol.~4, no.~1, pp.~131--139, 1992.

\bibitem{ba2016}
J. Ba, G. Hinton, V. Mnih, J. Z. Leibo, and C. Ionescu, ``Using fast weights to attend to the recent past,'' in \emph{Proc. Adv. Neural Inf. Process. Syst. (NeurIPS)}, 2016.

\bibitem{schlag2021}
I. Schlag, K. Irie, and J. Schmidhuber, ``Linear transformers are secretly fast weight programmers,'' in \emph{Proc. Int. Conf. Mach. Learn. (ICML)}, 2021.

\bibitem{katharopoulos2020}
A. Katharopoulos, A. Vyas, N. Pappas, and F. Fleuret, ``Transformers are RNNs: Fast autoregressive transformers with linear attention,'' in \emph{Proc. Int. Conf. Mach. Learn. (ICML)}, 2020.

\bibitem{gu2023mamba}
A. Gu and T. Dao, ``Mamba: Linear-time sequence modeling with selective state spaces,'' 2023, \emph{arXiv:2312.00752}.

\bibitem{beck2024xlstm}
M. Beck, K. P\"{o}ppel \emph{et al.}, ``xLSTM: Extended long short-term memory,'' in \emph{Proc. Adv. Neural Inf. Process. Syst. (NeurIPS)}, 2024, arXiv:2405.04517.

\bibitem{sun2020ttt}
Y. Sun, X. Wang, Z. Liu, J. Miller, A. Efros, and M. Hardt, ``Test-time training with self-supervision for generalization under distribution shifts,'' in \emph{Proc. Int. Conf. Mach. Learn. (ICML)}, 2020.

\bibitem{yang2024deltanet}
S. Yang, B. Wang, Y. Zhang, Y. Shen, and Y. Kim, ``Parallelizing linear transformers with the delta rule over sequence length,'' in \emph{Proc. Adv. Neural Inf. Process. Syst. (NeurIPS)}, 2024.

\bibitem{guo2017calibration}
C. Guo, G. Pleiss, Y. Sun, and K. Q. Weinberger, ``On calibration of modern neural networks,'' in \emph{Proc. 34th Int. Conf. Mach. Learn. (ICML)}, 2017, pp.~1321--1330.

\bibitem{naeini2015ece}
M. P. Naeini, G. F. Cooper, and M. Hauskrecht, ``Obtaining well calibrated probabilities using Bayesian binning,'' in \emph{Proc. 29th AAAI Conf. Artif. Intell.}, 2015, pp.~2901--2907.

\bibitem{brier1950}
G. W. Brier, ``Verification of forecasts expressed in terms of probability,'' \emph{Monthly Weather Rev.}, vol.~78, no.~1, pp.~1--3, 1950.

\bibitem{geifman2017selective}
Y. Geifman and R. El-Yaniv, ``Selective classification for deep neural networks,'' in \emph{Proc. Adv. Neural Inf. Process. Syst. (NeurIPS)}, 2017, pp.~4878--4887.

\bibitem{zhang2018bdlob}
Z. Zhang, S. Zohren, and S. Roberts, ``BDLOB: Bayesian deep convolutional neural networks for limit order books,'' in \emph{Proc. 3rd Workshop Bayesian Deep Learn. (NeurIPS)}, 2018, arXiv:1811.10041.

\bibitem{prata2024lobcast}
M. Prata, G. Masi, L. Berti, V. Arrigoni, A. Coletta, I. Cannistraci, S. Vyetrenko, P. Velardi, and N. Bartolini, ``LOB-based deep learning models for stock price trend prediction: A benchmark study,'' \emph{Artif. Intell. Rev.}, vol.~57, no.~5, 2024, doi: \href{https://doi.org/10.1007/s10462-024-10715-4}{10.1007/s10462-024-10715-4}.

\bibitem{briola2025deep}
A. Briola, S. Bartolucci, and T. Aste, ``Deep limit order book forecasting: A microstructural guide,'' \emph{Quant. Finance}, vol.~25, no.~7, pp.~1101--1131, 2025, doi: \href{https://doi.org/10.1080/14697688.2025.2522911}{10.1080/14697688.2025.2522911}.

\bibitem{huang2011lobster}
R. Huang and T. Polak, ``LOBSTER: Limit order book reconstruction system,'' Humboldt Univ. Berlin, Berlin, Germany, Tech. Rep., 2011, SSRN 1977207.

\bibitem{mikolov2013distributed}
T. Mikolov, I. Sutskever, K. Chen, G. Corrado, and J. Dean, ``Distributed representations of words and phrases and their compositionality,'' in \emph{Proc. Adv. Neural Inf. Process. Syst. (NeurIPS)}, 2013.

\bibitem{borisov2024tabular}
V. Borisov, T. Leemann, K. Se{\ss}ler, J. Haug, M. Pawelczyk, and G. Kasneci, ``Deep neural networks and tabular data: A survey,'' \emph{IEEE Trans. Neural Netw. Learn. Syst.}, vol.~35, no.~6, pp.~7499--7519, 2024, doi: 10.1109/TNNLS.2022.3229161.

\bibitem{rendle2010fm}
S. Rendle, ``Factorization machines,'' in \emph{Proc. IEEE Int. Conf. Data Mining (ICDM)}, 2010.

\bibitem{gorishniy2022embeddings}
Y. Gorishniy, I. Rubachev, and A. Babenko, ``On embeddings for numerical features in tabular deep learning,'' in \emph{Proc. Adv. Neural Inf. Process. Syst. (NeurIPS)}, 2022, arXiv:2203.05556.

\bibitem{sirignano2019universal}
J. Sirignano and R. Cont, ``Universal features of price formation in financial markets: Perspectives from deep learning,'' \emph{Quant. Finance}, vol.~19, no.~9, pp.~1449--1459, 2019.

\bibitem{zaheer2017deepsets}
M. Zaheer, S. Kottur, S. Ravanbakhsh, B. P\'{o}czos, R. Salakhutdinov, and A. Smola, ``Deep sets,'' in \emph{Proc. Adv. Neural Inf. Process. Syst. (NeurIPS)}, 2017.

\bibitem{lee2019settransformer}
J. Lee, Y. Lee, J. Kim, A. R. Kosiorek, S. Choi, and Y. W. Teh, ``Set transformer: A framework for attention-based permutation-invariant neural networks,'' in \emph{Proc. Int. Conf. Mach. Learn. (ICML)}, 2019, pp.~3744--3753.

\bibitem{xu2019functional}
D. Xu, C. Ruan, E. Korpeoglu, S. Kumar, and K. Achan, ``Self-attention with functional time representation learning,'' in \emph{Proc. Adv. Neural Inf. Process. Syst. (NeurIPS)}, 2019.

\bibitem{kazemi2019time2vec}
S. M. Kazemi, R. Goel, S. Eghbali, J. Ramanan, J. Sahota, S. Thakur, S. Wu, C. Smyth, P. Poupart, and M. Brubaker, ``Time2Vec: Learning a vector representation of time,'' 2019, \emph{arXiv:1907.05321}.

\bibitem{su2024roformer}
J. Su, M. Ahmed, Y. Lu, S. Pan, B. Wen, and Y. Liu, ``RoFormer: Enhanced transformer with rotary position embedding,'' \emph{Neurocomputing}, vol.~568, Art. no.~127063, 2024, arXiv:2104.09864.

\bibitem{hochreiter1997}
S. Hochreiter and J. Schmidhuber, ``Long short-term memory,'' \emph{Neural Comput.}, vol.~9, no.~8, pp.~1735--1780, 1997.

\bibitem{greff2017lstm}
K. Greff, R. K. Srivastava, J. Koutn\'{i}k, B. R. Steunebrink, and J. Schmidhuber, ``LSTM: A search space odyssey,'' \emph{IEEE Trans. Neural Netw. Learn. Syst.}, vol.~28, no.~10, pp.~2222--2232, 2017, doi: 10.1109/TNNLS.2016.2582924.

\bibitem{martin2018parallelizing}
E. Martin and C. Cundy, ``Parallelizing linear recurrent neural nets over sequence length,'' in \emph{Proc. Int. Conf. Learn. Represent. (ICLR)}, 2018.

\bibitem{wang2025titanspytorch}
P. Wang, ``titans-pytorch: Unofficial implementation of Titans in PyTorch,'' GitHub repository, 2025. [Online]. Available: \url{https://github.com/lucidrains/titans-pytorch}

\bibitem{zhu2025hyperconnections}
D. Zhu, H. Huang \emph{et al.}, ``Hyper-connections,'' in \emph{Proc. Int. Conf. Learn. Represent. (ICLR)}, 2025, arXiv:2409.19606.

\bibitem{khan2018costsensitive}
S. H. Khan, M. Hayat, M. Bennamoun, F. A. Sohel, and R. Togneri, ``Cost-sensitive learning of deep feature representations from imbalanced data,'' \emph{IEEE Trans. Neural Netw. Learn. Syst.}, vol.~29, no.~8, pp.~3573--3587, 2018, doi: 10.1109/TNNLS.2017.2732482.

\bibitem{loshchilov2019adamw}
I. Loshchilov and F. Hutter, ``Decoupled weight decay regularization,'' in \emph{Proc. Int. Conf. Learn. Represent. (ICLR)}, 2019.

\bibitem{smith2019superconvergence}
L. N. Smith and N. Topin, ``Super-convergence: Very fast training of neural networks using large learning rates,'' in \emph{Proc. SPIE 11006, Artif. Intell. Mach. Learn. Multi-Domain Oper. Appl.}, 2019, arXiv:1708.07120.

\bibitem{izmailov2018swa}
P. Izmailov, D. Podoprikhin, T. Garipov, D. Vetrov, and A. G. Wilson, ``Averaging weights leads to wider optima and better generalization,'' in \emph{Proc. Conf. Uncertainty Artif. Intell. (UAI)}, 2018.

\bibitem{bergstra2011tpe}
J. Bergstra, R. Bardenet, Y. Bengio, and B. K\'{e}gl, ``Algorithms for hyper-parameter optimization,'' in \emph{Proc. Adv. Neural Inf. Process. Syst. (NeurIPS)}, 2011.

\bibitem{akiba2019optuna}
T. Akiba, S. Sano, T. Yanase, T. Ohta, and M. Koyama, ``Optuna: A next-generation hyperparameter optimization framework,'' in \emph{Proc. 25th ACM SIGKDD Int. Conf. Knowl. Discov. Data Min. (KDD)}, 2019.

\bibitem{matthews1975}
B. W. Matthews, ``Comparison of the predicted and observed secondary structure of T4 phage lysozyme,'' \emph{Biochim. Biophys. Acta}, vol.~405, no.~2, pp.~442--451, 1975.

\bibitem{gorodkin2004}
J. Gorodkin, ``Comparing two K-category assignments by a K-category correlation coefficient,'' \emph{Comput. Biol. Chem.}, vol.~28, no.~5--6, pp.~367--374, 2004.

\bibitem{murphy1973}
A. H. Murphy, ``A new vector partition of the probability score,'' \emph{J. Appl. Meteorol.}, vol.~12, pp.~595--600, 1973.

\bibitem{fernando2022dwb}
K. R. M. Fernando and C. P. Tsokos, ``Dynamically weighted balanced loss: Class imbalanced learning and confidence calibration of deep neural networks,'' \emph{IEEE Trans. Neural Netw. Learn. Syst.}, vol.~33, no.~7, pp.~2940--2951, 2022, doi: 10.1109/TNNLS.2020.3047335.

\bibitem{dong2025calibsurvey}
J. Dong \emph{et al.}, ``A survey on confidence calibration of deep learning-based classification models under class imbalance data,'' \emph{IEEE Trans. Neural Netw. Learn. Syst.}, vol.~36, no.~9, pp.~15664--15684, 2025, doi: 10.1109/TNNLS.2025.3565159.

\end{thebibliography}
\end{document}

\title{Supplementary Material for ``RISTO and Intraday Context: Factored Order Book Tokenization and Session Memory for Predicting Limit Order Book Mid-Price Direction''}
\author{Jeremias~Shadbolt, Henri~Hansen, and~Juho~Kanniainen}
\markboth{Shadbolt \MakeLowercase{\textit{et al.}}: RISTO and Intraday Context (Supplementary Material)}%
{Shadbolt \MakeLowercase{\textit{et al.}}: RISTO and Intraday Context (Supplementary Material)}
\maketitle

Section numbers, Tables I--V and Figs. 1--5 refer to the main paper; Tables S1--S17 and Figs. S1 and S2 are in this supplement. PMT is the Position-wise Memory Transformer; its four variants, PMT-Pure, PMT, PMT-Stacked and PMT-Recall, are described in Appendix C.2.

\section*{Appendix A: Data and Labels}

\subsection*{A.1 Event Stream and Direction Labels}

We treat a trading session as a marked point process: an ordered stream \(E=(e_i)_{i=1}^{n}\), where each event \(e_i=(\tau_i,m_i,B_i)\) carries a timestamp \(\tau_i\) (seconds after midnight, at nanosecond resolution), a message mark \(m_i=(\text{type},\text{side},\text{price},\text{size})\) from the LOBSTER taxonomy \cite{huang2011lobster}, and the book state \(B_i\) to ten levels per side. We exclude executions of hidden orders (LOBSTER type 5), which do not change the visible book, and cross trades (type 6), the opening and closing auction prints; the data contain no trading halts (type 7), so the stream consists of order submissions, partial cancellations, deletions and visible executions (types 1--4), the four message types of Appendix B.1. All event counts, including the horizon \(h\), refer to this filtered stream. The label's reference mid-price is taken from the best quotes of the post-event book, \(p_i=\tfrac12\big(a_{i}^{(1)}+b_{i}^{(1)}\big)\), the mid as it stands once \(e_i\) has resolved. Anchoring the label there excludes the price impact of \(e_i\) itself from the labeled move, so every label starts from a price that a live system can observe at \(\tau_i\). Sampling is irregular: the inter-event gap \(\delta_i=\tau_i-\tau_{i-1}\) is a heavy-tailed, activity-dependent random variable. Appendix B.5 therefore encodes elapsed time explicitly, and the horizon defined below counts events.

We predict the direction of the mid-price over a horizon of \(h\) events. The forward reference is the post-event mid \(h\) events ahead, \(p^{+}_{i,h}=p_{i+h}\), taken at that single event, and the relative return is \(r_{i,h}=(p^{+}_{i,h}-p_i)/p_i\). A symmetric deadband \(\theta_h\) then gives the label
\begin{equation}
y_{i,h}=
\begin{cases}
\text{up} & r_{i,h}>+\theta_h,\\ \text{down} & r_{i,h}<-\theta_h,\\ \text{neutral} & \text{otherwise.}
\end{cases}
\end{equation}
The thresholds are calibrated per ticker and horizon on the window-end samples of the 75 training days and applied to validation and test. For each (ticker, \(h\)) pair, \(\theta_h\) is set so that the training labels reach an equal three-way split, one third per class. Because \(\theta_h\) is a relative return, labels are comparable across price levels and instruments, except for moves close to the half-tick step, discussed below. The up and down classes are moves that exceed the threshold, and the neutral class holds the moves within it \cite{lopezdeprado2018}: where \(\theta_h>0\) it absorbs changes too small to distinguish from microstructure noise, and where \(\theta_h=0\) (below) it holds only the samples in which the mid did not move.

The balanced split is not always reachable. The mid is the average of two prices on a one-cent grid, so it moves in steps of half a tick, \(\$0.005\), and over short horizons it is often unchanged. When more than a third of training samples have \(r_{i,h}=0\), the neutral class exceeds its target share even at \(\theta_h=0\); no threshold can reduce it, and raising \(\theta_h\) only enlarges it. This holds for every ticker at \(h\in\{10,20\}\) and for AAPL and NVDA at \(h=50\). In these cells we use the lowest threshold, \(\theta_h=0\), so that any move of the mid is directional. The smallest possible move is one half-tick, \(0.005/p\) in relative terms at price \(p\), so the label in these cells is the sign of any mid change, and neutral means that the mid did not move. Table S1 lists the thresholds and the resulting class balance.

Because the mid rarely moves over a few events, the realized class balance is skewed towards neutral at short horizons (\(68.5\)--\(79.1\%\) neutral at \(h{=}10\)). It reaches the balanced target only once the horizon is long enough for the mid to move in most samples, that is, at \(h{=}50\) for TSLA and at \(h{=}100\) for all (Fig. S1; Table S1). The up and down tails are symmetric throughout.

\begin{figure}[!t]
\centering
\includegraphics[width=0.9\linewidth]{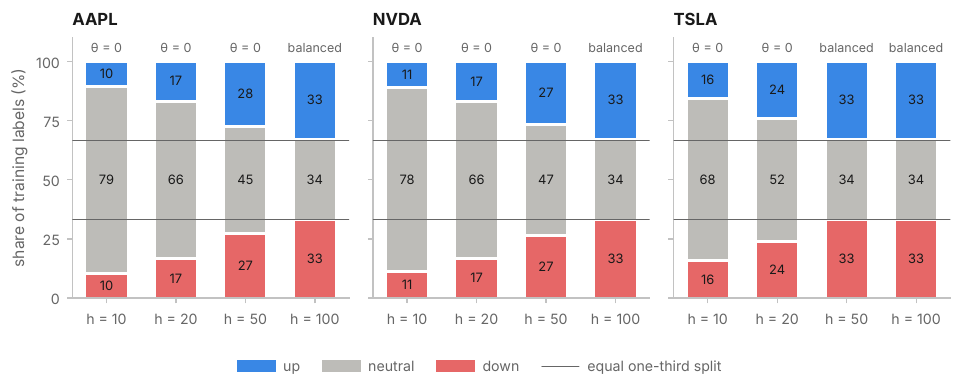}
\caption{Realized three-class label balance on the \(75\) training days, per asset and horizon. Each bar stacks the down (bottom), neutral and up (top) shares in percent; the two horizontal rules mark the equal one-third split. Where more than a third of training mids are unchanged even at \(\theta _{h} = 0\) (labeled \(\theta = 0\)), the threshold is set to zero and any half-tick move is directional, so the neutral class holds only unchanged mids. The equal split is reached only at \(h = 100\), and for TSLA also at \(h = 50\) (labeled balanced). Up and down shares are symmetric throughout.}
\label{fig:class-balance}
\end{figure}

\begingroup\footnotesize\setlength{\tabcolsep}{4pt}
\begin{longtable}{@{}lrrrrrc@{}}
\caption{Label thresholds \(\theta_h\) (relative return, post-event) and realized three-class balance on the \(75\) training days. ``Balanced'' marks the cells where the equal three-way target is reachable. Elsewhere the share of unchanged mids exceeds one third even at \(\theta_h=0\), so \(\theta_h=0\) is used and any half-tick move of the mid is directional (Appendix A.1). The up and down tails stay symmetric, so class weighting corrects prevalence without introducing directional bias. Labels are computed over window-end samples.}\label{tab:s1}\\
\toprule
Asset & \(h\) & \(\theta_h\) (\(\times10^{-5}\)) & down (\%) & neutral (\%) & up (\%) & balanced \\
\midrule
\endfirsthead
\multicolumn{7}{@{}l}{\emph{Table~S1, continued}} \\
\toprule
Asset & \(h\) & \(\theta_h\) (\(\times10^{-5}\)) & down (\%) & neutral (\%) & up (\%) & balanced \\
\midrule
\endhead
\midrule
\multicolumn{7}{@{}r}{\emph{continued on next page}} \\
\endfoot
\bottomrule
\endlastfoot
AAPL & 10 & 0 & 10.4 & 79.1 & 10.5 & no \\
 & 20 & 0 & 16.7 & 66.5 & 16.8 & no \\
 & 50 & 0 & 27.4 & 45.1 & 27.5 & no \\
 & 100 & 1.820 & 33.0 & 34.2 & 32.8 & yes \\
NVDA & 10 & 0 & 11.1 & 77.8 & 11.1 & no \\
 & 20 & 0 & 16.9 & 66.2 & 16.9 & no \\
 & 50 & 0 & 26.6 & 46.8 & 26.6 & no \\
 & 100 & 2.490 & 33.0 & 34.1 & 32.9 & yes \\
TSLA & 10 & 0 & 15.8 & 68.5 & 15.7 & no \\
 & 20 & 0 & 24.1 & 51.8 & 24.1 & no \\
 & 50 & 1.116 & 33.0 & 34.1 & 32.9 & yes \\
 & 100 & 2.297 & 33.0 & 34.1 & 32.9 & yes \\
\end{longtable}
\endgroup

\subsection*{A.2 Event Time versus Clock Time}

The horizon \(h\) counts events. A fixed clock interval carries varying information depending on session phase, whereas an \(h\)-event horizon partially normalizes information arrival. In exchange, the clock-time span \(\Delta\tau_{i,h}=\tau_{i+h}-\tau_i\) is a state-dependent random variable: a hundred events at the open can span a different wall-clock interval than a hundred at midday. To relate the two clocks, we report the inter-event gap directly (Table~I). The median gap is \(11\)--\(23\,\mu\)s across the three tickers, while the average gap over a median day, the \(6.5\)\,h session divided by the median daily event count of Table~I, is roughly \(2\)--\(6\)\,ms, about \(100\) to \(500\) times larger. The gap distribution is therefore heavily skewed: within a burst of activity, a hundred events can pass in about a millisecond, but because the span of a horizon is largely determined by its longest gaps, a hundred events can take seconds when the book is less active. We study short-horizon prediction in event time, \(h\in\{10,20,50,100\}\). Fixed wall-clock horizons, where a horizon spans a set clock interval regardless of activity, are outside the scope of this paper and the subject of ongoing work.

\section*{Appendix B: RISTO Specification}

RISTO maps each order-book event to a token comprising a factorized discrete code and bounded continuous residuals, derived from a signed, mid-relative, scaled representation of the book. Each component below addresses one statistical property of order book data.

\subsection*{B.1 Field Factorization}

Each event is described by five discrete fields: side, message type, price bin, volume bin, and volume round-lot flag, with cardinalities \((C_{\text{side}}, C_{\text{type}},C_{\text{pb}},C_{\text{vb}},C_{\text{rd}}) = (2,4,6,8,2)\). The tokenizer learns one embedding table per field and forms the token additively,
\begin{equation}
z_i=e^{\text{side}}_{\kappa^{\text{side}}_i}+e^{\text{type}}_{\kappa^{\text{type}}_i}+e^{\text{pb}}_{\kappa^{\text{pb}}_i}+e^{\text{vb}}_{\kappa^{\text{vb}}_i}+e^{\text{rd}}_{\kappa^{\text{rd}}_i},
\end{equation}
where \(\kappa^{f}_i\) is the code of field \(f\) for
event \(e_i\). The \(\sum_f C_f=22\) field vectors replace the \(\prod_f C_f=768\) rows of the full product, a \(35\times\) reduction in token-table parameters (\(5{,}632\) against \(196{,}608\) at \(d=256\)). The saving is confined to the tables: the embedding's total of \(477{,}632\) parameters (Table S3) is largely due to the fusion MLP and the \(321{,}192\)-parameter book encoder.

This is an additive structural constraint on the joint embedding: each field contributes a term that does not depend on the other fields. Every example updates one row in each of the five field tables, so a row is trained by every example that carries its field value, rather than only by examples carrying one specific combination. Any combination of individually seen field values is therefore representable, and a rare or unseen combination is built from rows trained on all examples sharing its components. Replacing one-hot categorical codes with learned embeddings, and composing them additively across fields, follows work on distributed word representations, entity embeddings and factorization machines \cite{mikolov2013distributed,guo2016entity,rendle2010fm,borisov2024tabular}. The constraint trades expressiveness for parameter efficiency and generalization: the additive layer cannot represent cross-field interactions itself, and the non-linear downstream fusion and book attention can recover some of them. We do not measure how much is lost relative to an unrestricted joint embedding. Tokens are packed to and from a single mixed-radix integer for cache efficiency; the integer is a storage detail, and the function class the network sees is the factored one.

\subsection*{B.2 Quantile Bins and Within-Bin Residuals}

Price and volume bin edges are calibrated from quantiles of each ticker's training data, pooled across training days sampled at regular intervals throughout the training split. Price bins are defined on the absolute PLGS-scaled offset from the mid, whereas volume bins are defined on order size. Fixed boundaries can put most observations of a skewed distribution into a few bins. Quantile boundaries aim to spread training observations evenly across bins, so that each embedding row is trained on a similar number of events. Because both quantities are discrete and exhibit mass points, bin edges are placed between distinct observed values so that tied observations remain in the same bin. Consequently, a large mass point cannot be divided across bins, and occupancy may remain uneven where such a point accounts for a large share of observations. The round-lot flag is a boolean field.

Quantile-based calibration adapts the price vocabulary to the distribution of observed message activity. The training-set occupancy need not carry over to validation and test data, nor does marginal uniformity imply uniformity of the joint distribution, since the fields are dependent. Quantile binning with a within-bin position is close to the piecewise-linear encoding of numerical features used in deep tabular models \cite{gorishniy2022embeddings}.

For price and volume the tokenizer additionally emits a bounded residual giving the value's position within its bin, passed through the shared continuous projection together with the other continuous features. For a bin with center \(c_k\) and half-width \(w_k\), the price residual is
\begin{equation}
u^{\text{p}} = \operatorname{sign}(\Delta)\,\operatorname{clip}\!\left(\frac{|x|-c_k}{w_k},\,-1,\,1\right),
\end{equation}
where \(x=\operatorname{PLGS}(\Delta)\) is the scaled
offset of the message price from the mid. The magnitude of \(u^{\text{p}}\) is the value's distance from the bin center in half-widths, and its sign is the product of the side of the mid and the side of the bin center on which the value falls, so the residual alone identifies neither. The side field and the features giving the price relative to the best bid and offer (BBO) carry the side of the mid, and together with them the residual fixes the within-bin position. The volume residual is computed in log space,
\begin{equation}
u^{\text{v}} = \operatorname{clip}\!\left(\frac{\log(1+v)-\log(1+c_k)}{\log(1+c_k+w_k)-\log(1+c_k)},\,-1,\,1\right),
\end{equation}
so it saturates at \(-1\) before the lower bin edge. The
residual decouples resolution from bin count: coarse, parameter-cheap bins retain sub-bin resolution because the fine location is encoded in the residual. The open-ended top bin \([b_K,\infty)\) takes its lower edge \(b_K\) as center and the width of the bin below as half-width \(w_K\), so within it the residual magnitude runs from \(0\) at \(b_K\) to \(1\) at \(b_K+w_K\). Values beyond \(b_K+w_K\) saturate and share a single representation, the top bin's embedding with a residual of magnitude one. This bounds the input for out-of-range test events, but it also means the tokenizer does not resolve the far tail of the training distribution beyond that point.

\subsection*{B.3 Signed Mid-Relative References and Scaling}

Message prices are measured in ticks from the pre-event mid, positive above the mid and negative below, and book quotes as their distance in ticks from the same mid (Appendix B.4). The representation is therefore invariant to the absolute price level. The tokenizer bins the absolute distance, and the sign enters through the price residual and the BBO-relative features. Within an asset this removes a drifting, direction-uninformative coordinate and keeps the model in the approximately stationary space of distance from the mid. Across assets it makes AAPL, TSLA, and NVDA events commensurable: ``\(+2.5\) ticks from mid'' denotes the structurally same event on every ticker. The asset-agnostic form follows large-scale evidence that microstructure relationships are largely universal across stocks \cite{sirignano2019universal}. It would also allow one model to be trained on several assets, which we leave to future work; here every model is trained and evaluated per asset.

Tick distances, covering message prices, the spread, the BBO-relative features, and the book's quote distances, are compressed by a log-tailed form of LOBERT's piecewise linear-geometric scaling (PLGS) \cite{lobert},
\begin{equation}
\operatorname{PLGS}(x)=\operatorname{sign}(x)\cdot
\begin{cases}
|x|/\nu_{\max} & |x|\le\nu_{s},\\
\big(\nu_{s}+\log(1+|x|-\nu_{s})\big)/\nu_{\max} & |x|>\nu_{s},
\end{cases}
\end{equation}
with \(\nu_{s}=10\) and \(\nu_{\max}=20\) ticks. These
match LOBERT's transition point and scale for prices, but where LOBERT's geometric tail saturates at \(\nu_{\max}\), the logarithmic tail does not. This is a nonlinear companding of a heavy-tailed signal, similar to \(\mu\)-law encoding \cite{vandenoord2016wavenet}, and an alternative to learned adaptive or stationary-feature normalization for non-stationary LOB data \cite{passalis2020dain,tsantekidis2018stationary}. Order and quote sizes are compressed separately with \(\log(1+v)\).

\subsection*{B.4 Structured per-Level Book Encoder}

The full ten-level book is encoded by a single per-level MLP applied with shared weights to every level, followed by query-conditioned cross-attention. In the cross-attention, the current event is the query and the levels are keys and values. Each level is a four-vector describing both sides of the book at one depth: the PLGS-scaled distances of the ask and bid quotes from the pre-event mid, in ticks, and the log sizes available at each. Both distances are measured outward from the mid, so they are non-negative, and the side is given by position within the vector rather than by sign. Weight sharing is a DeepSets-style permutation prior \cite{zaheer2017deepsets}: a depth is the same kind of object wherever it sits, its identity recoverable from its own content, the tick distances of its ask and bid quotes, rather than from an index. This allows a pattern learned at one depth to transfer to all. The cross-attention makes relevance content-addressed: the model learns which depths matter for the event that just arrived, which is intended to let it handle book shapes not seen in training. The attention step is a form of pooling by multi-head attention \cite{lee2019settransformer}, with the event embedding taking the place of a learned seed query, so the encoder remains permutation-invariant over levels.

\subsection*{B.5 Continuous-Time Encoding and Composition}

Because events are irregularly sampled, order alone distorts temporal structure; hence, we make elapsed time explicit. The tokenizer emits the log-compressed inter-event gap as a feature in the continuous channel, beside the price and volume residuals. This makes timing available as content to every downstream model, recurrent or attentional, and is a simpler alternative to the learned functional time representations of \cite{xu2019functional} and \cite{kazemi2019time2vec}. The unscaled per-event gap is also returned by the extractor alongside the tokens, so that downstream models which use elapsed time positionally can consume it directly (Section~V).

The continuous channel holds six features per event: the bin-coupled residuals for price and volume, the log-compressed inter-event gap, and the PLGS-scaled spread and signed distances of the message price beyond the best ask and best bid. The factored-token and continuous embeddings are each RMS-normalized before being concatenated and fused by an MLP; the book-encoder output is then added residually to the fused embedding and the sum RMS-normalized. The fused sequence is the \([B,T,D]\) tensor consumed by every model in Section~V. Fig. 1 summarizes the pipeline.

\subsection*{B.6 Differences From LOBERT and Raw Representations}

LOBERT \cite{lobert} tokenizes each message into a single token drawn from a flat joint vocabulary over side, type, quantized price, quantized volume and round-lot flag, and pretrains a bidirectional encoder over these tokens by masked-message reconstruction. The comparison below is with the original representation; our reimplementation (Appendix D.2) keeps that representation, drops the pretraining, encoder and decoding heads, and reads the pre-event book \(B_{i-1}\) like every other variant. RISTO differs on five points: (i) it sums one embedding table per field, where LOBERT has one row per field combination; (ii) its price and volume edges are data-driven quantiles coupled to bounded within-bin residuals, so resolution is not tied to vocabulary size, while LOBERT uses fixed quantization grids and carries scaled magnitudes as separate continuous features; (iii) it measures prices in signed ticks from the mid, bins their magnitude, and carries the sign and the distances beyond both best quotes as continuous features, while LOBERT measures prices from the opposing best quote only; (iv) it reads the pre-event book through a shared per-level encoder with event-conditioned cross-attention, while LOBERT fuses a scaled post-event snapshot into the token embedding through a learned gate; and (v) it supplies the elapsed gap as content in the embedding (Appendix B.5), which models may also use positionally. LOBERT's input embedding merges only the message token, the scaled price and volume, and the book snapshot. Its PLGS-scaled time gap is a regression target in pretraining, and elapsed time enters its encoder only as position, through continuous-time RoPE in self-attention alongside learned absolute positional embeddings.

Because the two representations differ in multiple ways, the comparison measures each one as a whole and does not isolate factorization.

Raw-tensor pipelines such as DeepLOB \cite{zhang2019deeplob} feed the network the standardized depth-ten book, \([\,p^{(l)}_a,v^{(l)}_a,p^{(l)}_b,v^{(l)}_b\,]_{l=1}^{10}\), and leave it to learn its own normalization and invariances. RISTO builds these invariances in: it measures prices from the mid, compands magnitudes, and treats book levels as exchangeable objects, where the raw tensor uses absolute prices, z-scores and fixed positions in a vector. The raw tensor also omits the message stream entirely, so it sees the state of the book but not the event that changed it. Our raw variants (Appendix D.2) separate these two differences by adding the message fields back while keeping the raw encoding.

\section*{Appendix C: Session-Memory Models}

Every neural model follows the same pipeline, \(\text{embedding}\rightarrow\text{model}\rightarrow\text{prediction head}\): RISTO provides the common input representation, the downstream model is swappable, and an identical linear head predicts the three classes (Appendix D.1). The eight models differ in how they accumulate information within and across windows; Appendix C.3 compares what each carries through the trading day, and Table~II summarizes them.

\subsection*{C.1 Baselines: Stateless Models, Cross-Window State and Retrieval}

The Transformer gives uncompressed all-pairs mixing within a window using only a causal mask. Elapsed time enters twice: as content, through the tokenizer's elapsed-time feature (Appendix B.5), and as position, through continuous-time rotary embeddings \cite{su2024roformer}. The raw per-event gap, normalized by the training-set median gap and then log-compressed, is accumulated into a clock, and the queries and keys of every attention block are rotated by angles proportional to it. Attention logits therefore depend on the clock distance between two events rather than on their ordinal distance in the window. Because each gap is compressed before accumulation, this distance grows with both the elapsed time and the number of intervening events, and the logits are invariant to shifts of the clock. The neural-memory models of Appendix C.2 apply the same rotation at their memory reads and attention blocks. The LSTM \cite{hochreiter1997} gives gated causal recurrence in the standard forget-gate form, which performs as well as more complex variants \cite{greff2017lstm}. It is initialized for gradient flow \cite{bengio1994longterm} (orthogonal recurrent weights for approximate dynamical isometry \cite{saxe2013}, forget-bias one). It reads elapsed time only through the tokenizer's elapsed-time feature and encodes order through its recurrence; with no query--key product to rotate, it takes no rotary positions.

The stateful LSTM has the same architecture as the LSTM, but its recurrent state is carried across consecutive windows of a trading day and reset at each day's open. The mechanism is truncated backpropagation through time, where the state is detached at each window boundary, so forward state spans the session while the backward graph stays bounded to one window.

The memory-bank LSTM adds a FIFO bank of past-window summaries to the stateful recurrence, queried by cross-attention with gated fusion. Past entries are stored detached; the current summary is appended before retrieval, the only path by which the summarizer receives gradient. It tests attention-based retrieval over compressed history, as distinct from the parametric test-time-training memory of the models below.

\subsection*{C.2 Test-Time-Training Neural Memory}

In place of stored key--value slots, the memory is a residual MLP whose weights are its state, updated by gradient descent during the forward pass \cite{sun2024ttt,behrouz2025titans} (Fig. 2a). Reading is a forward pass of the MLP; writing moves its weights along the negative gradient of a self-supervised key\(\rightarrow\)value reconstruction loss. Queries, keys and values pass through separate learned projections, and in all variants except PMT-Recall they are also drawn from separately projected views of the residual stream. Tying keys to values would let the identity-initialized memory reconstruct each value from its own key at zero loss, and the surprise signal, the gradient of that loss, would vanish; the key--value pair that forms the target is likewise decoupled from the query used at retrieval. The write is shaped by a learned per-token step size and learned per-chunk momentum and decay, produced by small heads over the residual stream; together they form a learned optimizer. The inner model itself is an MLP with its output projections zero-initialized so that at initialization the memory is an identity map and a read returns its query unchanged.

Memory weights are held per sequence: they are replicated across the batch from the learned initial weights, so every trading day in a batch adapts its own copy, and the per-example gradients for all copies are computed in a single batched pass by vectorized mapping over the batch dimension (\texttt{torch.func.vmap}).

Within each chunk of \(T_c\) tokens, three modulators control the write, each a sigmoid over a linear head: a per-token step size \(\gamma_i \in (0, \gamma_{\max})\) read from the token itself, and a decay \(\lambda_n \in (0,1)\) and \(J\) momentum coefficients \(\mu_{n,j} \in (0,1)\) read from an attention-pooled representation of chunk \(n\). The heads' weights are zero-initialized and their biases tuned (Table S15), so the modulators start constant; negative step and decay biases make the memory start with small steps and little forgetting. The surprise of chunk \(n\) is the step-weighted gradient of the reconstruction loss over its tokens, \(S_n = -\nabla_W \sum_{i \in n} \gamma_i\, \mathcal{L}\big(f_W(k_i), v_i\big)\), computed per sample at the weights \(W\) committed at the most recent test-time-training batch boundary rather than at the running weights. Momentum orders are chained, \(M_{n,j} = \mu_{n,j}\, M_{n-1,j} + M_{n,j-1}\) with \(M_{n,0} = S_n\), and the memory weights evolve as \(W_n = (1-\lambda_n)\,W_{n-1} + M_{n,J}\), so \(\lambda_n\) sets the rate of forgetting. Because the surprises do not depend on the running weights, both recursions are linear and first-order, and they are folded by an associative prefix scan rather than a sequential loop; this is the primitive that makes linear attention and linear recurrences parallelizable \cite{katharopoulos2020,martin2018parallelizing}, and it makes test-time training tractable at LOB event-stream lengths. Keys at writing and queries at reading are rotated by the same continuous-time clock as the Transformer's attention, carried across windows so that a whole trading day shares one clock. Because the memory is an MLP rather than a dot product, the rotation does not make reads depend only on time differences; it tags each key and query with its position on the day's clock. Stacked memory layers add a weight residual: the per-chunk memory weights of the layer below, scaled by a learned per-chunk gate, are added to the weights at which a layer evaluates its own surprise.

The construction is bilevel. The inner loop performs the per-chunk test-time-training update described above, modifying only the memory MLP's content weights. The outer loop trains everything else: the residual-stream QKV projections, the memory's own query, key and value projections, the three modulator heads (step size, momentum, decay), chunk pooling, gating networks, layer scales, retrieval projections, attention and feedforward blocks, the memory MLP's normalization and residual-scale parameters, which the inner loop leaves fixed, and the memory's initial weights.

The memory couples to the sequence model in two ways: where the memory is inserted, as a layer in the residual stream or as context interleaved for attention to read, and whether within-window attention runs alongside it. We call this family the Position-wise Memory Transformer (PMT), a Titans-style adaptation \cite{behrouz2025titans} to order book events in which each key, query and value represents a single event. The write rule is that of Titans, and our implementation builds on \texttt{titans-pytorch} \cite{wang2025titanspytorch}, from which it takes the chained momentum orders and the weight residual between stacked layers. Our changes are the continuous-time clock that rotates keys and queries, memory carried through the trading day and reset at the next, and, in PMT-Recall, retrieved tokens interleaved with the current ones instead of prepended, a gated write and a zero-initialized read-back. We instantiate four variants (Table~II, Fig. 2b--e), ordered, like the baselines, so that each adds to the one before. PMT-Pure is a single neural memory module with no attention, whose output is fused into the residual stream by a learned gate and followed by a SwiGLU feedforward \cite{shazeer2020glu}. It measures how the memory performs on its own and is the reference on which the other variants build. PMT adds a causal self-attention block after the memory read, pairing the memory with within-window mixing. PMT-Stacked and PMT-Recall \cite{behrouz2025titans} then add depth and change how memory and attention interact by stacking \(L_{\text{mem}}\) neural memory layers.

PMT-Stacked gives each memory layer its own QKV projection of the residual stream, initialized with gain \(1/\sqrt{1+\ell}\) for layer \(\ell = 0, \dots, L_{\text{mem}}-1\); each layer's memory output joins the residual path through hyper-connections, described below, rather than through the learned gate of PMT-Pure. Causal attention and a SwiGLU feedforward are applied only after the final memory layer. Each of its memory layers writes and reads in one pass.

PMT-Recall applies attention and feedforward at every layer and has no residual-stream QKV projection: the memory's own projections act directly on the residual and on the gated write content. It separates reading from writing in three phases. First, a read-only retrieval queries the memory as it stood at the end of the previous window, without changing its weights. Second, the retrieved tokens \(r_j\) are interleaved with the current tokens \(x_j\) as \([r_1, x_1, \dots, r_T, x_T]\), and causal attention runs over the interleaved sequence. Under the causal mask, \(x_j\) attends only to retrievals \(r_{\le j}\); prepending all retrievals instead would let \(x_j\) read \(r_{>j}\), which depend on later inputs. Each pair shares one timestamp, so the interleaving leaves the rotary clock unchanged, and only the outputs at the current-token positions are kept. Across stacked layers, the attention values are also carried upward as a value residual: each layer's attention combines its own values with those passed up from the layer below, so later layers retain direct access to earlier-layer token content (Fig. 2e). Third, the layer commits a write with \(Q\) the pre-attention residual and \(K, V\) a sigmoid-gated blend of attention output and pre-attention residual; the gate bias is initialized at \(-2\), so the written content starts close to the pre-attention residual. The write pass's own retrieval, which is causal at chunk granularity (Appendix C.3), is added back to the residual through a zero-initialized projection. Together with the weight residual between stacked layers, which is enabled in all reported runs, this read-back carries the task loss to the write controls (keys, values, step size, decay, momentum and write gate); without either path, a write would affect only the state carried to the next window, which is detached, and the write controls would receive no gradient. Separating the phases keeps the retrieval that attention reads free of the current window's writes, and keeps the memory from storing content before attention has shaped it.

PMT-Stacked and PMT-Recall replace the single residual stream with hyper-connections \cite{zhu2025hyperconnections}. The embedded events are copied into four parallel streams, each with its own learned offset (Fig. 2d--e). Every memory, attention and feedforward block reads a weighted mixture of the streams and adds its output back to each stream with a separate weight; both sets of weights are learned and include an input-dependent term. The streams are summed before the prediction head. Their sum also serves as PMT-Recall's pre-attention residual, \(\bar{x}\) in Fig. 2e; in the first layer, this is the event embedding itself. Hyper-connections take the place of the gated fusion of PMT-Pure and PMT and of the normalization after each residual addition; attention and feedforward blocks still normalize their own inputs.

\subsection*{C.3 Intraday Context}

Each window of \(T=512\) events yields one prediction, for the label of its last event (Appendix A). Windows do not overlap and are cut in chronological order within each trading day, so a day contributes roughly \(10^4\) consecutive windows for the names studied (Table~I). The eight models differ in what, beyond the current window, informs that prediction (Table~II).

The LSTM starts every window from zero hidden and cell states, and the Transformer's causal attention spans only the window's own events, with no key--value cache carried forward. Both therefore predict from a fixed context of 512 events, whatever the time of day. The LSTM's stateful variant carries the final hidden and cell states of every layer from one window to the next, so the first event of window \(k\) is processed from the state left by the last event of window \(k-1\). Its context is everything since the start of the day, compressed into a fixed-size state. The memory-bank LSTM carries the same hidden and cell states and, in addition, a first-in-first-out bank of window summaries, one per past window, each produced by attention pooling over that window's LSTM outputs. The bank holds at most \(N\in\{64,128,256\}\) entries (Table S16). The window's top hidden state queries, by cross-attention, a learned sentinel, the bank, and the current window's own summary, and a learned gate mixes the retrieved vector with the hidden state. Explicit retrieval therefore reaches back \(N\) windows, \(32{,}768\) to \(131{,}072\) events, a fraction of a trading day; older context survives only through the recurrent state. Bank entries carry no positional encoding, so retrieval is by content rather than recency.

The four test-time-training models carry the state of each neural memory module: the memory MLP weights as of the last committed update, the newest written weights and the momentum of the inner update rule, and the memory's rotary clock. Because every chunk length divides \(T\), no partially filled chunk is carried across a window boundary. Because the clock is carried, the memory's continuous-time positions accumulate the compressed inter-event gaps since the start of the day rather than restarting at each window. Written weights are adopted at every inner batch boundary of one or two chunks. Both sizes divide the window length (Table S15), so every window, and therefore every day, begins on a commit boundary. Within a window, the memory is written chunk by chunk (Appendix C.2), and reads are causal at chunk granularity: every position except the last of a chunk reads the weights left by the preceding chunk, and the last position reads the weights that include its own chunk, all of whose tokens precede or coincide with it. The memory therefore adapts inside the window as well as across windows, and the window's final event, the position from which its prediction is made, always reads weights that include the window's own writes. In the \(16\) of \(48\) selected configurations with \(T_c=512\) (Table S17), a window is a single chunk, so every other position reads only the weights carried in from earlier windows. The per-chunk weight trajectory of a window is used only within that forward pass, by the window's own reads and by the weight residuals between layers; it is dropped at the window boundary. Attention, where present, spans only the current window, as in the Transformer. The cross-window context of these models is therefore whatever the day's sequence of writes has stored in the memory weights: parametric, fixed in size, and accumulated by gradient steps rather than by gated recurrence.

In every stateful model the carried state is detached at each window boundary (truncated backpropagation through time): the forward pass sees the whole day so far, but gradients flow only within the current window. Parameters that shape what is carried forward, such as the LSTM gates, the bank summarizer and the memory's write controls, are therefore trained only through their effect on the current window's prediction.

State is initialized at each day's first window, with zero recurrent states, an empty bank and the learned initial memory weights, and is discarded after its last, in training and evaluation alike. For every model the test split, and for the stateful models also the validation split, is streamed one day per batch row: batch step \(t\) holds the \(t\)-th window of every day in a group of days that run in parallel and all rows of a group start their day together. The stateless models are scored on the same test layout with state carrying switched off, so every model is evaluated on the same windows. Days differ in number of windows; once a day has exhausted its windows, its row repeats the day's last window with an ignored target, so it does not distort the metrics.

\section*{Appendix D: Experimental Protocol}

\subsection*{D.1 Shared Model, Head and Loss}

All ablations share the chronological whole-day split of Appendix A and are trained and evaluated per asset, on non-overlapping windows of \(T=512\) events. Both ablations use the same pipeline of embedding \(\rightarrow\) model \(\rightarrow\) prediction head, where the head is a linear layer over the three classes. Every model is trained with the same cross-entropy loss, weighted by inverse class frequency with weights fit on the training split, a standard cost-sensitive treatment of class imbalance \cite{khan2018costsensitive}. Optimization uses AdamW \cite{loshchilov2019adamw}, automatic mixed precision, and a one-cycle learning-rate schedule \cite{smith2019superconvergence} of \(10\%\) warm-up followed by cosine decay, whose peak and starting rate are set per model family (Appendix D.4). The stateful models differ from the stateless ones in how batches are formed, which carrying state through a day requires (Appendix C.3).

Within each epoch, the weights reached after every optimizer update are averaged uniformly, as in stochastic weight averaging \cite{izmailov2018swa}, so that the evaluated weights reflect the whole epoch rather than its last stretch of data. Validation, early stopping on validation macro-F1 and checkpoint selection all use these epoch-averaged weights, and the best epoch's averaged weights are restored before test evaluation. Because the embedding, head, loss, training loop and tuning procedure are held fixed within each ablation, differences can be attributed to the component being varied: the input representation in the tokenizer ablation and the downstream model in the memory ablation.

\subsection*{D.2 Tokenizer Ablation Conditions}

We fix the downstream model and vary only the input representation (Table S2). Every variant is trained and evaluated separately for each asset and each horizon \(h\in\{10,20,50,100\}\); a cell is one asset--horizon combination.

Every variant is built on the same event stream and differs only in how it represents it. Windows and labels are identical across variants. RISTO and LOBERT fit their representations on the training split alone: RISTO calibrates its bin edges and LOBERT builds its vocabulary over the training days. The untokenized variants are instead normalized causally, each day with the moments of the days before it, as described below. Because quantile edges are invariant under monotone transforms, RISTO \(-\) PLGS assigns the same price codes as RISTO; it changes the residuals, the continuous features and the book encoder's inputs.

The ablation uses two simple causal models, the stateless LSTM and Transformer of Section~V. No variant carries state across windows, so the ablation does not test whether LOBERT's representation would outperform RISTO's in combination with intraday memory. On the Transformer, every variant receives elapsed time through the model's continuous-time rotary positions, whereas the LSTM does not. All variants on a given model and horizon share one fixed configuration used unchanged for every asset (Table S4), and no variant receives its own hyperparameter search. Training follows Appendix D.1, with batches of 256 windows, at most 30 epochs and early stopping on validation macro-F1 with a patience of 10 epochs; the best epoch's weights are restored before test evaluation. Each variant is trained in each cell from scratch under eight seeds, as independent single-GPU runs, and the tables report means over seeds. The seed sets the initialization of the embedding, model and head, the dropout masks, and the shuffling of training windows into batches.

The three endpoint variants, RISTO, LOBERT and raw (linear), are run on both models; the two remaining raw controls and the RISTO leave-one-out are run on the LSTM only, so the attribution questions are answered on one fixed model.

RISTO is the full representation of Section~IV. LOBERT is a reimplementation of the representation of \cite{lobert} without the masked-message pretraining, bidirectional encoder or decoding heads of the full model; the comparison therefore tests LOBERT's representation alone.

In the LOBERT-style variant, each message becomes one token of a joint vocabulary over side, type, price level, volume level and round-lot flag. Price is measured in ticks from the opposing best quote of the pre-event book and quantized at \(0\), \(1\), \(2\), \(3\), \(5\) and \(10\) ticks, with executions fixed at price level \(0\); volume is quantized at \(0\), \(50\), \(100\) and \(200\) shares (Table S2). The continuous input is the PLGS-scaled signed price distance and the PLGS-scaled volume. LOBERT's PLGS-scaled time gap is a pretraining target rather than an input, so it is not used. The same pre-event book \(B_{i-1}\) that RISTO reads enters through LOBERT's gated fusion, with exponentially scaled sizes and clipped quote distances. The vocabulary is fitted on the training days, alongside three reserved tokens for padding, masking and unknown combinations. A test message whose combination did not occur in training is mapped to the unknown token; it still contributes its continuous price and volume, its position and the gated book, so only its discrete identity is lost. In practice this does not arise. The grids allow \(2\times(3\times6+1)\times4\times2=304\) combinations, of which the \(38\) with volume level \(0\) and the round-lot flag set would require a zero-volume message. The fitted vocabulary contains all remaining \(266\) (\(269\) tokens with the reserved ones), so the unknown token is neither trained nor reached at test time. LOBERT reports \(293\) tokens \cite{lobert}, which include the same three reserved tokens, leaving \(290\) message tokens against our \(266\). Its vocabulary adds a fifth message type for hidden orders, which our event stream excludes (Appendix A.1), and it was fitted on 2015 Nasdaq ITCH data for four stocks, so its tokens are the combinations observed there rather than every feasible one. The LOBERT-style embedding has \(409{,}600\) parameters against RISTO's \(477{,}632\) (Table S3).

To test whether tokenizing the event stream at all beats the canonical raw-tensor input, we add three DeepLOB-style variants \cite{zhang2019deeplob} built on the depth-ten book, represented as a 40-element vector per event. Following DeepLOB \cite{zhang2019deeplob}, each day is z-scored with the pooled moments of up to five preceding trading days, so the normalization is causal and stays calibrated as absolute price levels drift over the test period. Raw (linear) feeds the 40-vector through a single linear projection to \(d\) and is the floor proper: it measures what the canonical raw book achieves without representational engineering. Raw (MLP) holds that input fixed but replaces the projection with a two-layer MLP of hidden width \(2d\). As a capacity control, it tests whether a heavier nonlinear projection alone can match a tokenizer. Raw \(+\) msg keeps the linear projection but appends the message fields RISTO ingests: price, size and inter-event time, z-scored as in DeepLOB \cite{zhang2019deeplob}, together with the side sign and a one-hot event type. The plain book snapshot discards the event stream that RISTO tokenizes, so this control matches RISTO's information content but not its form, and separates what the model sees from how it is encoded.

Three further variants each change one RISTO mechanism and keep the rest. RISTO \(-\) PLGS replaces the linear-then-log companding with linear scaling where RISTO applies it. RISTO \(-\) book withholds the book snapshot, so the structured per-level book encoder is unused and no resting sizes reach the model; the best quote prices still enter through the spread and BBO distances. RISTO raw-continuous replaces RISTO's engineered continuous features with the unscaled counterparts of the same quantities: signed ticks from the pre-event mid, volume, inter-event time, spread in ticks, and ticks beyond the best ask and the best bid, z-scored with training-split statistics. It keeps the column order and width, the continuous projection, the tokens and the book encoder, so its parameter count equals RISTO's, and it isolates the feature engineering of the continuous channel at matched information content.

\begingroup\footnotesize\setlength{\tabcolsep}{4pt}
\begin{longtable}{@{}>{\raggedright\arraybackslash}p{0.12\linewidth}>{\raggedright\arraybackslash}p{0.13\linewidth}>{\raggedright\arraybackslash}p{0.18\linewidth}>{\raggedright\arraybackslash}p{0.18\linewidth}>{\raggedright\arraybackslash}p{0.17\linewidth}>{\raggedright\arraybackslash}p{0.10\linewidth}@{}}
\caption{Tokenizer ablation conditions. All conditions are built from the same events, pre-event book, labels and inter-event times, and feed the same downstream model, head, loss and training protocol (Appendix D.1), with the same fixed per-horizon hyperparameters. On the Transformer, every condition also receives the inter-event gap through continuous-time RoPE applied to the attention queries and keys; the LSTM uses no rotary positions. Rolling z-score: each day is standardized with the pooled moments of up to five preceding trading days; when fewer than five are available, those available are used.}\label{tab:s2}\\
\toprule
Condition & Discrete code & Bin edges & Continuous input & Book input & Models \\
\midrule
\endfirsthead
\multicolumn{6}{@{}l}{\emph{Table~S2, continued}} \\
\toprule
Condition & Discrete code & Bin edges & Continuous input & Book input & Models \\
\midrule
\endhead
\midrule
\multicolumn{6}{@{}r}{\emph{continued on next page}} \\
\endfoot
\bottomrule
\endlastfoot
RISTO & five summed per-field tables & per-ticker training quantiles; 6 price, 8 volume bins & price and volume residuals in \([-1,1]\); log-compressed gap; PLGS spread and BBO distances & \(B_{i-1}\); shared per-level MLP, event-conditioned cross-attention & LSTM, Transformer \\
LOBERT & one joint token per message; learned absolute positions & fixed grids: price \(0/1/2/3/5/10\) ticks from opposing best quote; volume \(0/50/100/200\); round-lot flag & PLGS price and volume; no time feature & \(B_{i-1}\); exp-scaled sizes, clipped opposing best quote distances; gated fusion & LSTM, Transformer \\
raw (linear) & none & -- & none & \(B_{i-1}\) as a 40-vector, rolling z-score; linear projection & LSTM, Transformer \\
raw (MLP) & none & -- & none & as raw (linear); two-layer MLP, hidden width \(2d\) & LSTM \\
raw \(+\) msg & none & -- & z-scored price, size and gap; side sign; one-hot type & as raw (linear), projected jointly with the message fields & LSTM \\
RISTO \(-\) PLGS & as RISTO & training quantiles, refit on the linear scale & as RISTO, linear scaling & as RISTO, linear scaling & LSTM \\
RISTO raw-continuous & as RISTO & as RISTO & six raw counterparts, z-scored & as RISTO & LSTM \\
RISTO \(-\) book & as RISTO & as RISTO & as RISTO (spread and BBO distances kept) & none & LSTM \\
\end{longtable}
\endgroup

\begingroup\footnotesize\setlength{\tabcolsep}{4pt}
\begin{longtable}{@{}lr@{}}
\caption{Parameter counts per tokenizer variant at the fixed configurations of Table S4. ``Embedding'' counts the representation only. RISTO \(-\) book excludes the book encoder it does not run.}\label{tab:s3}\\
\toprule
Representation & Embedding parameters \\
\midrule
\endfirsthead
\multicolumn{2}{@{}l}{\emph{Table~S3, continued}} \\
\toprule
Representation & Embedding parameters \\
\midrule
\endhead
\midrule
\multicolumn{2}{@{}r}{\emph{continued on next page}} \\
\endfoot
\bottomrule
\endlastfoot
RISTO (full) & \(477{,}632\) \\
LOBERT & \(409{,}600\) \\
raw (linear) & \(10{,}752\) \\
raw (MLP) & \(152{,}576\) \\
raw \(+\) msg & \(12{,}800\) \\
RISTO \(-\) PLGS & \(477{,}632\) \\
RISTO raw-continuous & \(477{,}632\) \\
RISTO \(-\) book & \(156{,}440\) \\
\end{longtable}
\endgroup

\begingroup\footnotesize\setlength{\tabcolsep}{4pt}
\begin{longtable}{@{}lrlrrr@{}}
\caption{Fixed configurations of the tokenizer ablation, shared by every representation and asset at a given model and horizon. Width is \(d=256\) throughout; \(\eta\) is the base learning rate of the schedule of Appendix D.1.}\label{tab:s4}\\
\toprule
Model & \(h\) & Structure & Dropout & \(\eta\) & Weight decay \\
\midrule
\endfirsthead
\multicolumn{6}{@{}l}{\emph{Table~S4, continued}} \\
\toprule
Model & \(h\) & Structure & Dropout & \(\eta\) & Weight decay \\
\midrule
\endhead
\midrule
\multicolumn{6}{@{}r}{\emph{continued on next page}} \\
\endfoot
\bottomrule
\endlastfoot
Transformer & 10 & depth 4, ff\(\times\)2 & 0.10 & \(2.5\!\times\!10^{-4}\) & 0.015 \\
Transformer & 20 & depth 4, ff\(\times\)3 & 0.10 & \(2.5\!\times\!10^{-4}\) & 0.015 \\
Transformer & 50 & depth 4, ff\(\times\)4 & 0.10 & \(2.5\!\times\!10^{-4}\) & 0.015 \\
Transformer & 100 & depth 4, ff\(\times\)4 & 0.10 & \(2.5\!\times\!10^{-4}\) & 0.015 \\
LSTM & 10 & 2 layers & 0.10 & \(2.5\!\times\!10^{-3}\) & 0.015 \\
LSTM & 20 & 2 layers & 0.10 & \(2.5\!\times\!10^{-3}\) & 0.015 \\
LSTM & 50 & 2 layers & 0.10 & \(2.5\!\times\!10^{-3}\) & 0.015 \\
LSTM & 100 & 2 layers & 0.10 & \(2.5\!\times\!10^{-3}\) & 0.015 \\
\end{longtable}
\endgroup

\subsection*{D.3 Measuring Inference Cost}

For the tokenizer ablation, we record for every cell the parameter count of the embedding (Table S3); the downstream model and head are identical across representations at a given model and horizon. We also time the forward pass of the full classifier and of the embedding alone on one NVIDIA GH200: single-sequence latency under bfloat16 autocast and in full precision, and throughput and peak GPU memory at \(256\) windows per batch. Each setting is timed over \(200\) calls after \(10\) warm-up calls, each call bracketed by synchronized CUDA events, and we report the median. The CPU tokenization rate of each fitted representation is measured separately, over three passes of one test day (Table~IV).

For the memory ablation, latency is timed on an NVIDIA GH200 GPU for the forward pass of each model at its tuned configuration, including the embedding, on single sequences of \(512\) events. Every model is timed on \(200\) calls, with the stateful models carrying their state from one call to the next, as over a trading day. Before timing, \(10\) untimed warm-up calls absorb lazy initialization and cuDNN algorithm selection. For the memory-bank LSTM the warm-up is extended to \(N{+}1\) calls, \(N\) being its bank size, so that the bank is full before timing starts. The timed calls reuse one input sequence. No layer branches on input values, and the stateful models' carried state still changes on every call, so the memory update runs against evolving state, as it would over a trading day. Warm-up and timed call counts are recorded per model (Table S12). Each configuration's latency is the median over its timed calls, and the reported latency of a model is the mean of these medians over the \(12\) asset\(\times\)horizon configurations of the ablation.

\subsection*{D.4 Memory Ablation and Hyperparameter Search}

We fix the RISTO representation and vary only the downstream model across the eight models of Section~V. Two parameter-free floors, the majority-class predictor and a class-prior sampler fit from training-set class frequencies, provide lower bounds. The stateful models are trained and evaluated on whole days streamed in order, carrying state across windows and resetting it at each day boundary; the stateless models see each window independently (Appendix C.3). The stateless models are trained in batches of \(256\) windows. Test results are means over eight seeds, as described below.

Each model in the memory ablation is tuned separately for every asset \(a\in\{\text{AAPL},\text{NVDA},\text{TSLA}\}\) and horizon \(h\in\{10,20,50,100\}\) for \(16\) trials, pruned trials included. Tuning is done using a multivariate TPE sampler \cite{bergstra2011tpe} and a median pruner \cite{akiba2019optuna}, which, after a warm-up of five epochs, terminates a trial whose intermediate validation macro-F1 falls below the median of earlier trials at the same epoch.

Sixteen trials cover the hyperparameter space only sparsely; we chose this budget to keep the study computationally feasible. Each trial trains for at most \(30\) epochs and is scored by the validation macro-F1 of its best epoch. The winning configuration of each study is then retrained and evaluated from scratch under eight random seeds, as independent single-GPU runs. The parameter-free floors have no tunable hyperparameters, and the tokenizer ablation uses no search (Appendix D.2). Search ranges and the configuration selected for every model, asset and horizon are given in Appendix H (Tables S15, S16 and S17).

For the test-time-training models the search samples the peak learning rate \(\eta_{\max}\) and a ratio \(\omega\), and the one-cycle schedule starts from \(\omega\,\eta_{\max}\); for the baselines it samples the base rate \(\eta\), and the schedule peaks at \(\alpha\eta\) with a fixed per-model multiplier \(\alpha\) (\(3\) for the Transformer and LSTM, \(1.5\) for the stateful LSTM, \(1.25\) for the memory-bank LSTM).

In the test-time-training models, dropout acts only inside the causal attention blocks. The embedding, the neural memory (its MLP and both its read and write passes), the feed-forward blocks and the prediction head use no dropout. PMT-Pure has no attention block, so dropout does not apply to it.

\subsection*{D.5 Metrics}

Discrimination is summarized by macro-averaged F1 and the Matthews correlation coefficient (MCC) \cite{matthews1975,gorodkin2004}. Macro-F1 assigns equal weight to each class regardless of support, so no single class skews the summary; because it is a one versus rest average, it does not distinguish which of the other classes accounts for an error within each class-specific score. A constant predictor can nonetheless obtain a nonzero macro-F1 that grows with class imbalance, because the predicted class receives a nonzero F1. Always predicting a class with prevalence \(\pi\) yields an F1 of \(2\pi/(1+\pi)\) for that class and zero for the remaining \(K-1\) classes, so
\begin{equation}
\text{macro-F1} = \frac{2\pi}{K(1+\pi)},
\end{equation}
which approaches \(1/K\) as \(\pi \to 1\). MCC summarizes
the association between multiclass predictions and targets using the full confusion matrix. Values near zero indicate little predictive association and a value of \(1\) indicates perfect agreement. In the multiclass case the minimum lies between \(-1\) and \(0\), depending on the class distribution. For a constant prediction the predicted labels have zero variance, so both the numerator and the denominator of MCC are zero; the coefficient is then undefined, and we report it as zero. We prefer these measures to accuracy because the class thresholds are calibrated on the training split, so class shares shift on validation and test days, and accuracy then rewards whichever class happens to be most frequent rather than directional skill. The majority floor of Table S8 is the macro-F1 of an always-neutral predictor under the training-split class priors of Table S1; because class shares shift on test days, it is a reference level rather than that predictor's realized test score.

Calibration is measured with expected and maximum calibration error (ECE, MCE), negative log-likelihood (NLL), and the Brier score, which admits a standard calibration decomposition \cite{murphy1973,brier1950}. ECE reports the support-weighted mean absolute gap between confidence and empirical accuracy across the six top-label confidence bins defined below, the same bins used for the selective-prediction results, and is the headline calibration measure; MCE reports the largest such gap over these bins and can reveal localized miscalibration that ECE attenuates through averaging. NLL penalizes assigning low probability to the observed class, strongly penalizing confidently wrong predictions. The Brier score is a bounded quadratic proper scoring rule.

Selective prediction is summarized by top-label confidence. Test predictions are grouped into six disjoint bins, \([1/3,0.5)\), \([0.5,0.6)\), \([0.6,0.7)\), \([0.7,0.8)\), \([0.8,0.9)\) and \([0.9,1]\). Together they cover all predictions, because top-label confidence over three classes is at least \(1/3\). For the tokenizer ablation we report each bin's coverage, the percentage of test predictions it holds, and its in-bin macro-F1 (Table S5). For the memory ablation we report operating points: at each threshold from \(0.5\) to \(0.9\), the coverage, which is the sum of the bins at or above the threshold, and the macro-F1 over the predictions retained (Tables S10 and S11). Because the bins are defined on raw confidence, a model's bin shares depend on its calibration as well as on how it ranks predictions, so we read them together with the calibration measures above.

We time single-sequence forward-pass latency per model on an NVIDIA GH200 GPU at sequence length \(512\), including the embedding cost, with the stateful models carrying their state across calls. The timing protocol is given in Appendix D.3. Embedding cost is benchmarked separately in Table~IV.

\section*{Appendix E: Tokenizer Ablation, Extended Results}

Results average over the twelve asset\(\times\)horizon cells of AAPL, TSLA and NVDA and over eight seeds, with seed standard deviations. Discrimination is read from Table S5, as the share of test predictions in each top-label confidence bin and the macro-F1 within it; calibration is given in Table S6 and inference cost in Table~IV. All tokenizer-ablation results use the fixed configurations of Table S4 rather than the tuned configurations of the memory ablation, so the RISTO rows here differ from the LSTM and Transformer rows of Appendix F.1.

\begingroup\footnotesize\setlength{\tabcolsep}{4pt}
\begin{longtable}{@{}lrrrrrr@{}}
\caption{Tokenizer ablation, selective prediction by top-label confidence bin: coverage (share of test predictions in each bin, \%) and in-bin macro-F1, averages over the AAPL, TSLA and NVDA asset\(\times\)horizon cells and eight seeds. All rows share the fixed configuration of Appendix D.2.}\label{tab:s5}\\
\toprule
Representation & \([1/3,0.5)\) & \([0.5,0.6)\) & \([0.6,0.7)\) & \([0.7,0.8)\) & \([0.8,0.9)\) & \([0.9,1]\) \\
\midrule
\endfirsthead
\multicolumn{7}{@{}l}{\emph{Table~S5, continued}} \\
\toprule
Representation & \([1/3,0.5)\) & \([0.5,0.6)\) & \([0.6,0.7)\) & \([0.7,0.8)\) & \([0.8,0.9)\) & \([0.9,1]\) \\
\midrule
\endhead
\midrule
\multicolumn{7}{@{}r}{\emph{continued on next page}} \\
\endfoot
\bottomrule
\endlastfoot
\multicolumn{7}{@{}l}{\emph{coverage (\%), LSTM}} \\
RISTO (full) & 49.1 \(\pm\) 1.2 & 25.9 \(\pm\) 1.4 & 11.9 \(\pm\) 0.4 & 5.3 \(\pm\) 0.3 & 3.9 \(\pm\) 0.2 & 3.9 \(\pm\) 0.3 \\
LOBERT & 53.3 \(\pm\) 1.0 & 24.1 \(\pm\) 1.1 & 10.9 \(\pm\) 0.5 & 5.1 \(\pm\) 0.4 & 3.4 \(\pm\) 0.1 & 3.2 \(\pm\) 0.2 \\
raw (linear) & 84.2 \(\pm\) 2.5 & 8.3 \(\pm\) 1.1 & 4.0 \(\pm\) 0.9 & 1.8 \(\pm\) 0.5 & 0.8 \(\pm\) 0.1 & 0.9 \(\pm\) 0.2 \\
raw (MLP) & 87.4 \(\pm\) 2.7 & 7.0 \(\pm\) 1.1 & 2.9 \(\pm\) 1.0 & 1.2 \(\pm\) 0.5 & 0.6 \(\pm\) 0.2 & 0.8 \(\pm\) 0.1 \\
raw \(+\) msg & 64.0 \(\pm\) 1.9 & 18.3 \(\pm\) 1.5 & 7.6 \(\pm\) 0.4 & 4.0 \(\pm\) 0.1 & 2.6 \(\pm\) 0.0 & 3.6 \(\pm\) 0.1 \\
RISTO \(-\) PLGS & 61.6 \(\pm\) 2.7 & 20.7 \(\pm\) 2.4 & 8.9 \(\pm\) 0.2 & 3.6 \(\pm\) 0.2 & 2.1 \(\pm\) 0.2 & 3.2 \(\pm\) 0.2 \\
RISTO raw-continuous & 63.0 \(\pm\) 1.4 & 19.9 \(\pm\) 0.3 & 8.5 \(\pm\) 0.9 & 3.5 \(\pm\) 0.7 & 2.0 \(\pm\) 0.2 & 3.2 \(\pm\) 0.3 \\
RISTO \(-\) book & 60.4 \(\pm\) 0.2 & 20.8 \(\pm\) 0.2 & 9.4 \(\pm\) 0.2 & 3.9 \(\pm\) 0.0 & 2.2 \(\pm\) 0.1 & 3.3 \(\pm\) 0.0 \\
\addlinespace
\multicolumn{7}{@{}l}{\emph{coverage (\%), Transformer}} \\
RISTO (full) & 49.5 \(\pm\) 0.4 & 24.6 \(\pm\) 0.6 & 11.9 \(\pm\) 0.1 & 6.3 \(\pm\) 0.2 & 3.7 \(\pm\) 0.1 & 4.0 \(\pm\) 0.1 \\
LOBERT & 50.6 \(\pm\) 0.3 & 25.4 \(\pm\) 0.2 & 11.0 \(\pm\) 0.1 & 5.4 \(\pm\) 0.1 & 3.4 \(\pm\) 0.1 & 4.1 \(\pm\) 0.0 \\
raw (linear) & 67.8 \(\pm\) 6.5 & 14.0 \(\pm\) 1.9 & 8.4 \(\pm\) 4.2 & 4.2 \(\pm\) 1.0 & 2.5 \(\pm\) 1.0 & 3.1 \(\pm\) 0.8 \\
\addlinespace
\multicolumn{7}{@{}l}{\emph{in-bin macro-F1, LSTM}} \\
RISTO (full) & 0.378 \(\pm\) .008 & 0.439 \(\pm\) .007 & 0.557 \(\pm\) .015 & 0.678 \(\pm\) .003 & 0.778 \(\pm\) .008 & 0.795 \(\pm\) .015 \\
LOBERT & 0.382 \(\pm\) .010 & 0.451 \(\pm\) .014 & 0.525 \(\pm\) .020 & 0.633 \(\pm\) .006 & 0.718 \(\pm\) .004 & 0.744 \(\pm\) .023 \\
raw (linear) & 0.305 \(\pm\) .009 & 0.414 \(\pm\) .024 & 0.404 \(\pm\) .030 & 0.467 \(\pm\) .045 & 0.589 \(\pm\) .033 & 0.634 \(\pm\) .027 \\
raw (MLP) & 0.320 \(\pm\) .009 & 0.369 \(\pm\) .013 & 0.380 \(\pm\) .014 & 0.471 \(\pm\) .033 & 0.527 \(\pm\) .020 & 0.633 \(\pm\) .047 \\
raw \(+\) msg & 0.373 \(\pm\) .005 & 0.418 \(\pm\) .017 & 0.499 \(\pm\) .018 & 0.597 \(\pm\) .026 & 0.687 \(\pm\) .033 & 0.731 \(\pm\) .018 \\
RISTO \(-\) PLGS & 0.341 \(\pm\) .015 & 0.406 \(\pm\) .029 & 0.498 \(\pm\) .032 & 0.648 \(\pm\) .014 & 0.708 \(\pm\) .022 & 0.725 \(\pm\) .043 \\
RISTO raw-continuous & 0.349 \(\pm\) .010 & 0.404 \(\pm\) .013 & 0.485 \(\pm\) .024 & 0.579 \(\pm\) .024 & 0.690 \(\pm\) .042 & 0.715 \(\pm\) .039 \\
RISTO \(-\) book & 0.347 \(\pm\) .005 & 0.391 \(\pm\) .005 & 0.467 \(\pm\) .005 & 0.560 \(\pm\) .005 & 0.653 \(\pm\) .002 & 0.723 \(\pm\) .035 \\
\addlinespace
\multicolumn{7}{@{}l}{\emph{in-bin macro-F1, Transformer}} \\
RISTO (full) & 0.396 \(\pm\) .003 & 0.469 \(\pm\) .002 & 0.558 \(\pm\) .002 & 0.668 \(\pm\) .005 & 0.764 \(\pm\) .003 & 0.783 \(\pm\) .004 \\
LOBERT & 0.396 \(\pm\) .002 & 0.432 \(\pm\) .003 & 0.523 \(\pm\) .001 & 0.632 \(\pm\) .004 & 0.712 \(\pm\) .004 & 0.732 \(\pm\) .007 \\
raw (linear) & 0.366 \(\pm\) .005 & 0.402 \(\pm\) .011 & 0.398 \(\pm\) .014 & 0.409 \(\pm\) .018 & 0.455 \(\pm\) .026 & 0.505 \(\pm\) .073 \\
\end{longtable}
\endgroup

\begingroup\footnotesize\setlength{\tabcolsep}{3pt}
\begin{longtable}{@{}lrrrrrrrr@{}}
\caption{Tokenizer ablation, calibration: expected and maximum calibration error (ECE, MCE), Brier score and negative log-likelihood (NLL); lower is better. Means over the twelve AAPL, TSLA and NVDA asset\(\times\)horizon cells and eight seeds. All rows share the fixed configuration of Appendix D.2, so the leave-one-out rows compare directly with RISTO (full). The capacity and information controls and the leave-one-out are run on the LSTM only.}\label{tab:s6}\\
\toprule
& \multicolumn{4}{c}{LSTM} & \multicolumn{4}{c}{Transformer} \\
\cmidrule(lr){2-5}\cmidrule(l){6-9}
Representation & ECE & MCE & Brier & NLL & ECE & MCE & Brier & NLL \\
\midrule
\endfirsthead
\multicolumn{9}{@{}l}{\emph{Table~S6, continued}} \\
\toprule
& \multicolumn{4}{c}{LSTM} & \multicolumn{4}{c}{Transformer} \\
\cmidrule(lr){2-5}\cmidrule(l){6-9}
Representation & ECE & MCE & Brier & NLL & ECE & MCE & Brier & NLL \\
\midrule
\endhead
\midrule
\multicolumn{9}{@{}r}{\emph{continued on next page}} \\
\endfoot
\bottomrule
\endlastfoot
RISTO (full) & 0.039\(\pm\).004 & 0.081\(\pm\).007 & 0.576\(\pm\).008 & 0.952\(\pm\).005 & 0.037\(\pm\).002 & 0.089\(\pm\).004 & 0.572\(\pm\).009 & 0.949\(\pm\).004 \\
LOBERT & 0.049\(\pm\).012 & 0.101\(\pm\).008 & 0.592\(\pm\).006 & 0.972\(\pm\).009 & 0.048\(\pm\).002 & 0.098\(\pm\).005 & 0.589\(\pm\).007 & 0.991\(\pm\).004 \\
raw (linear) & 0.072\(\pm\).007 & 0.245\(\pm\).004 & 0.641\(\pm\).012 & 1.055\(\pm\).015 & 0.070\(\pm\).011 & 0.207\(\pm\).008 & 0.605\(\pm\).009 & 1.004\(\pm\).012 \\
raw (MLP) & 0.099\(\pm\).006 & 0.228\(\pm\).009 & 0.646\(\pm\).013 & 1.062\(\pm\).005 & -- & -- & -- & -- \\
raw \(+\) msg & 0.072\(\pm\).008 & 0.144\(\pm\).007 & 0.635\(\pm\).012 & 1.032\(\pm\).008 & -- & -- & -- & -- \\
\multicolumn{9}{@{}l}{\emph{RISTO leave-one-out}} \\
RISTO \(-\) PLGS & 0.052\(\pm\).009 & 0.124\(\pm\).009 & 0.601\(\pm\).004 & 0.992\(\pm\).005 & -- & -- & -- & -- \\
RISTO raw-continuous & 0.053\(\pm\).003 & 0.112\(\pm\).024 & 0.597\(\pm\).002 & 0.986\(\pm\).003 & -- & -- & -- & -- \\
RISTO \(-\) book & 0.050\(\pm\).002 & 0.100\(\pm\).008 & 0.594\(\pm\).001 & 0.982\(\pm\).002 & -- & -- & -- & -- \\
\end{longtable}
\endgroup

\subsection*{E.1 Finding T1: RISTO Against the LOBERT-Style Encoding}

Table S5 and Fig. 3 split each representation's predictions by top-label confidence. On the LSTM, RISTO's in-bin macro-F1 is ahead of LOBERT's in every bin from \(0.6\) upward, by \(0.032\)--\(0.060\) (\(6.1\)--\(8.4\%\)), with the largest lead in \([0.8,0.9)\) (\(0.778\) vs.~\(0.718\), \(+8.4\%\)); in the two lowest bins it trails by \(0.004\) and \(0.012\) (\(1.0\%\) and \(2.7\%\)), within LOBERT's seed standard deviation. On the Transformer the two are level in the lowest bin (\(0.396\)) and RISTO leads in every other, by \(0.035\)--\(0.052\) (\(5.7\)--\(8.6\%\)), including all three bins at or above \(0.7\) (\(0.668\) vs.~\(0.632\), \(+5.7\%\); \(0.764\) vs.~\(0.712\), \(+7.3\%\); \(0.783\) vs.~\(0.732\), \(+7.0\%\)). RISTO is also confident more often. It places fewer of its predictions below \(0.5\) (\(49.1\%\) vs.~\(53.3\%\) on the LSTM, \(49.5\%\) vs.~\(50.6\%\) on the Transformer; \(7.9\%\) and \(2.2\%\) fewer in relative terms) and more at or above \(0.7\) (\(13.1\%\) vs.~\(11.7\%\) and \(14.0\%\) vs.~\(12.9\%\); \(12.0\%\) and \(8.5\%\) more in relative terms).

Table~IV and Fig. S2 report what each endpoint representation costs at inference, at the shared configurations. RISTO's embedding takes \(2.94\)\,ms per \(512\)-event window, against \(1.16\)\,ms for LOBERT and \(0.31\)\,ms for raw (linear), and makes up \(32\%\) of the LSTM's full forward pass (\(9.27\)\,ms, against \(7.88\)\,ms for LOBERT and \(7.18\)\,ms for the raw book; on the Transformer \(7.90\), \(7.15\) and \(6.56\)\,ms). Subtracting the embedding leaves \(6.3\)--\(6.9\)\,ms for all three on the LSTM, so the difference in full-classifier latency is the embedding's. Single-sequence latencies differ by less than the run-to-run variation in places: the LSTM's configuration is identical at every horizon (Table S4), so its four horizon timings are of the same network, yet RISTO's embedding median alternates between \(2.2\) and \(3.7\)\,ms across them. The gap widens under batching. With \(256\) windows per batch the LSTM classifies \(15.5\)k sequences per second with RISTO, against \(24.2\)k with LOBERT and \(25.8\)k with the raw book, and RISTO's peak GPU memory is \(2.4\times\) LOBERT's (\(2{,}394\) against \(986\)\,MiB), consistent with the per-level book encoder materializing a ten-level tensor for every event. The ordering is unchanged in full precision (LSTM \(9.79\)\,ms with RISTO, \(7.60\)\,ms with LOBERT). On CPU, RISTO and LOBERT tokenize at the same rate, \(0.50\)M messages per second, against \(0.92\)M for the raw book, which only reads the snapshot; a median TSLA day of \(7.5\)M events tokenizes in about \(15\)\,s.

\begin{figure}[!t]
\centering
\includegraphics[width=0.9\linewidth]{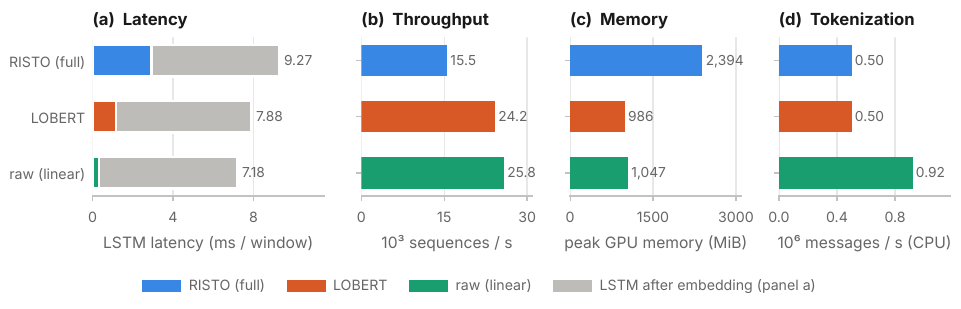}
\caption{Inference cost of the three endpoint representations at the fixed tokenizer-ablation configurations (one NVIDIA GH200, bfloat16 autocast, TSLA test day 2 Feb 2026). (a) Median single-window LSTM latency, split into the embedding (colored) and the rest of the classifier (grey), with totals at right. The remainder is \(6.3\)--\(6.9\) ms for all three, so the difference between representations lies in the embedding. (b) Batched LSTM throughput and (c) peak GPU memory at \(256\) windows per batch. (d) CPU tokenization rate of the fitted representation. The corresponding Transformer latencies are \(7.90\), \(7.15\) and \(6.56\) ms.}
\label{fig:tok-cost}
\end{figure}

The calibration measures separate the two representations more clearly than in-bin discrimination does (Table S6). RISTO's aggregate ECE is \(20\)--\(23\%\) lower (\(0.039\) vs.~\(0.049\) on the LSTM, \(0.037\) vs.~\(0.048\) on the Transformer), and its MCE is lower on both (\(0.081\) vs.~\(0.101\), \(-19.8\%\); \(0.089\) vs.~\(0.098\), \(-9.2\%\)). Its Brier score is \(0.576\) against \(0.592\) (\(-2.7\%\)) and \(0.572\) against \(0.589\) (\(-2.9\%\)), and its NLL \(0.952\) against \(0.972\) (\(-2.1\%\)) and \(0.949\) against \(0.991\) (\(-4.2\%\)). The NLL gap is twice as large on the Transformer (\(0.042\) vs.~\(0.020\)), where LOBERT's NLL lies closer to the raw book's \(1.004\) than to RISTO's, while the Brier gap is the same on both models (\(0.016\) and \(0.017\)). Because NLL, unlike the bounded Brier score, is heavily affected by confidently wrong predictions, this is consistent with LOBERT making more high-confidence errors under the Transformer. Together with its lower ECE, this makes RISTO sharper than LOBERT without being overconfident. On the LSTM the two representations also differ in timing information: RISTO carries the inter-event gap in its continuous channel, whereas the LOBERT-style encoding has no time feature and the LSTM no rotary positions, so the LOBERT variant sees event order but not elapsed time. On the Transformer both receive elapsed time through the same continuous-time rotary positions, and RISTO's lead holds there as well, so the gap feature does not account for it.

Because the LOBERT variant differs from RISTO on several dimensions at once (Appendix B.6, Table S2), T1 compares two complete representations; Appendix E.3 attributes RISTO's performance to individual mechanisms.

\subsection*{E.2 Finding T2: RISTO Against the Raw Book and Its Controls}

Against the standardized DeepLOB 40-vector, RISTO's in-bin macro-F1 is higher in every bin on both models, by \(0.153\)--\(0.211\) (\(25.4\)--\(45.2\%\)) on the LSTM and \(0.160\)--\(0.309\) (\(40.2\)--\(67.9\%\)) on the Transformer from confidence \(0.6\) upward (Table S5, Fig. 3).

LOBERT leads the raw book by similar margins there (\(0.110\)--\(0.166\) and \(0.125\)--\(0.257\), or \(17.4\)--\(35.5\%\) and \(31.4\)--\(56.5\%\)). On the LSTM the raw book is rarely confident: raw (linear) places \(84.2\%\) of its predictions below \(0.5\) and \(3.5\%\) at or above \(0.7\), against RISTO's \(49.1\%\) and \(13.1\%\). On the Transformer it is confident more often (\(9.8\%\) at or above \(0.7\)) but discriminates poorly there, with in-bin macro-F1 of \(0.409\)--\(0.505\) against RISTO's \(0.668\)--\(0.783\), which is \(55.0\)--\(67.9\%\) higher bin by bin.

The capacity control does not close the gap. raw (MLP) is even less often confident than raw (linear) (\(87.4\%\) below \(0.5\), \(2.6\%\) at or above \(0.7\)), its in-bin macro-F1 never exceeds that of raw (linear) by more than \(0.004\) in any bin above \(0.5\) and trails it by up to \(0.062\) (in \([0.8,0.9)\)). It is also worse calibrated on ECE, Brier score and NLL (ECE \(0.099\) vs.~\(0.072\), \(+37.5\%\)), though not on MCE (\(0.228\) vs.~\(0.245\), \(-6.9\%\); Table S6). At \(152{,}576\) parameters its projection is \(14\times\) that of raw (linear) but still about a third of RISTO's embedding, so capacity is not fully matched; the added capacity nonetheless moves it no closer to the tokenized representations.

Adding the message fields does most of the work in discrimination. raw \(+\) msg lowers the share of predictions below \(0.5\) from \(84.2\%\) to \(64.0\%\), against RISTO's \(49.1\%\), and raises the share at or above \(0.7\) from \(3.5\%\) to \(10.2\%\), against \(13.1\%\). It also recovers \(52\)--\(62\%\) of RISTO's in-bin lead over raw (linear) in each bin from \(0.6\) upward. It closes far less of the calibration gap: none on ECE, where it stays at \(0.072\), \(9\%\) on Brier score (\(0.635\), against \(0.641\) for raw (linear) and \(0.576\) for RISTO) and \(22\%\) on NLL (\(1.032\), against \(1.055\) and \(0.952\)), with MCE the exception at \(62\%\) (\(0.144\), against \(0.245\) and \(0.081\)). At matched information content RISTO still leads in every bin, by \(0.005\)--\(0.091\) in-bin macro-F1 (\(1.3\)--\(13.6\%\)), and by \(0.058\)--\(0.091\) (\(8.8\)--\(13.6\%\)) from confidence \(0.6\) upward, well beyond the seed standard deviations there. It places more predictions at or above \(0.7\) (\(13.1\%\) vs.~\(10.2\%\), \(28.4\%\) more in relative terms) and is better calibrated (ECE \(0.039\) vs.~\(0.072\), \(-45.8\%\); MCE \(0.081\) vs.~\(0.144\), \(-43.8\%\); Brier \(0.576\) vs.~\(0.635\), \(-9.3\%\); NLL \(0.952\) vs.~\(1.032\), \(-7.8\%\)).

LOBERT likewise leads raw \(+\) msg, which agrees with the comparison of LOBERT and DeepLOB in \cite{lobert}. Its in-bin macro-F1 is higher in every bin, by \(0.009\)--\(0.036\) (\(1.8\)--\(7.9\%\)), and it places more predictions at or above \(0.7\) (\(11.7\%\) vs.~\(10.2\%\), \(14.7\%\) more in relative terms). It is also superior on every calibration measure (ECE \(0.049\) vs.~\(0.072\), \(-31.9\%\); MCE \(0.101\) vs.~\(0.144\), \(-29.9\%\); Brier \(0.592\) vs.~\(0.635\), \(-6.8\%\); NLL \(0.972\) vs.~\(1.032\), \(-5.8\%\)), closing \(70\)--\(88\%\) of the calibration gap from raw (linear) to RISTO. Exposing the message stream thus accounts for most of the raw-to-RISTO gain in discrimination but little of the gain in calibration, which both tokenized encodings deliver and the raw encoding of the same fields does not.

\subsection*{E.3 Finding T3: RISTO Leave-One-Out}

Removing any one mechanism costs calibration on every measure (Table S6). ECE rises from \(0.039\) to \(0.050\)--\(0.053\) (\(+28.2\)--\(35.9\%\)), MCE from \(0.081\) to \(0.100\)--\(0.124\) (\(+23.5\)--\(53.1\%\)), Brier score from \(0.576\) to \(0.594\)--\(0.601\) (\(+3.1\)--\(4.3\%\)) and NLL from \(0.952\) to \(0.982\)--\(0.992\) (\(+3.2\)--\(4.2\%\)). This places each variant at or just behind LOBERT on ECE and Brier score (\(0.049\), \(0.592\)), between level with it and clearly behind it on MCE (\(0.100\)--\(0.124\) against \(0.101\)), behind it on NLL (\(0.972\)), and still well ahead of raw \(+\) msg (\(0.072\), \(0.144\), \(0.635\), \(1.032\)). Replacing PLGS with linear scaling costs most on MCE (\(0.124\), \(+53.1\%\)), Brier score (\(0.601\), \(+4.3\%\)) and NLL (\(0.992\), \(+4.2\%\)). Replacing the engineered continuous features with their raw counterparts raises ECE most (\(0.053\), \(+35.9\%\)), though the three variants' ECE span only \(0.003\).

The same removals cost RISTO its confident tail (Table S5). Each moves \(11\)--\(14\) percentage points of predictions into the least confident bin (\(60.4\)--\(63.0\%\) against \(49.1\%\)) and shrinks the share at or above \(0.7\) from \(13.1\%\) to \(8.7\)--\(9.4\%\) (\(28.2\)--\(33.6\%\) fewer in relative terms), below the \(10.2\%\) of raw \(+\) msg. In-bin macro-F1 falls in every bin for every variant, by \(0.029\)--\(0.125\) (\(4.4\)--\(17.4\%\)). The book encoder matters most between confidence \(0.6\) and \(0.9\): without it, in-bin macro-F1 drops by \(0.090\)--\(0.125\) (\(16.1\)--\(17.4\%\)) in those three bins, and lies below raw \(+\) msg, which keeps the full depth-ten book, in every bin. Without PLGS the losses in those bins are the smallest (\(0.030\)--\(0.070\), or \(4.4\)--\(10.6\%\)).

The leave-one-out losses are not shares of RISTO's lead over raw \(+\) msg: each measures what one mechanism contributes in the presence of the others. Each removal alone costs more confident coverage than that entire lead (\(3.7\)--\(4.4\) points at or above \(0.7\), against a lead of \(2.9\)), and in calibration each costs roughly a third to a half of it (\(0.033\) ECE, \(0.059\) Brier score, \(0.080\) NLL), so the three together exceed it on every measure.

\section*{Appendix F: Memory Ablation, Extended Results}

Table S7 repeats the aggregate results of Table~V with seed standard deviations, and Tables S8 and S9 break discrimination and calibration down by horizon.

\begingroup\footnotesize\setlength{\tabcolsep}{3pt}
\begin{longtable}{@{}>{\raggedright\arraybackslash}p{0.22\linewidth}rrrrrr@{}}
\caption{Aggregate discrimination and calibration: arithmetic means over the twelve asset\(\times\)horizon evaluations (AAPL, TSLA, NVDA \(\times\) \(h\in\{10,20,50,100\}\)). Higher is better for macro-F1 and MCC, lower for ECE, MCE, Brier score and NLL. \(\pm\) is the seed standard deviation of the 12-cell mean, propagated as in Table S8.}\label{tab:s7}\\
\toprule
Model & macro-F1 & MCC & ECE & MCE & Brier & NLL \\
\midrule
\endfirsthead
\multicolumn{7}{@{}l}{\emph{Table~S7, continued}} \\
\toprule
Model & macro-F1 & MCC & ECE & MCE & Brier & NLL \\
\midrule
\endhead
\midrule
\multicolumn{7}{@{}r}{\emph{continued on next page}} \\
\endfoot
\bottomrule
\endlastfoot
Transformer & 0.487\(\pm\).001 & 0.257\(\pm\).002 & 0.032\(\pm\).003 & 0.085\(\pm\).005 & 0.566\(\pm\).003 & 0.937\(\pm\).003 \\
LSTM & 0.484\(\pm\).001 & 0.257\(\pm\).001 & 0.037\(\pm\).003 & 0.076\(\pm\).007 & 0.569\(\pm\).003 & 0.942\(\pm\).004 \\
Stateful LSTM & 0.495\(\pm\).001 & 0.269\(\pm\).001 & 0.025\(\pm\).002 & 0.062\(\pm\).004 & 0.557\(\pm\).002 & 0.920\(\pm\).003 \\
Memory-bank LSTM & 0.493\(\pm\).002 & 0.264\(\pm\).002 & 0.031\(\pm\).003 & 0.075\(\pm\).005 & 0.556\(\pm\).003 & 0.919\(\pm\).004 \\
PMT-Pure & 0.423\(\pm\).001 & 0.210\(\pm\).001 & 0.062\(\pm\).004 & 0.130\(\pm\).003 & 0.579\(\pm\).003 & 0.970\(\pm\).004 \\
PMT & 0.442\(\pm\).001 & 0.232\(\pm\).001 & 0.065\(\pm\).004 & 0.114\(\pm\).004 & 0.570\(\pm\).004 & 0.949\(\pm\).004 \\
PMT-Recall & 0.449\(\pm\).001 & 0.247\(\pm\).001 & 0.046\(\pm\).004 & 0.095\(\pm\).003 & 0.555\(\pm\).004 & 0.915\(\pm\).003 \\
PMT-Stacked & 0.442\(\pm\).001 & 0.231\(\pm\).001 & 0.045\(\pm\).003 & 0.078\(\pm\).003 & 0.551\(\pm\).004 & 0.912\(\pm\).004 \\
\end{longtable}
\endgroup

\begingroup\footnotesize\setlength{\tabcolsep}{3pt}
\begin{longtable}{@{}>{\raggedright\arraybackslash}p{0.16\linewidth}rrrrrrrr@{}}
\caption{Discrimination: macro-F1 and Matthews correlation coefficient (MCC) by model and horizon, averaged over AAPL, TSLA, and NVDA, mean over seeds. \(\pm\) is the seed standard deviation of the asset average, propagated from the per-cell seed standard deviations assuming independence across assets. The majority / prior floor is the macro-F1 of an always-neutral predictor, \(\tfrac13\cdot 2\pi_{\text{n}}/(1+\pi_{\text{n}})\) for neutral share \(\pi_{\text{n}}\), under the class priors of Table S1; the class-prior sampler draws each prediction from the training class distribution.}\label{tab:s8}\\
\toprule
& \multicolumn{4}{c}{macro-F1} & \multicolumn{4}{c}{MCC} \\
\cmidrule(lr){2-5}\cmidrule(l){6-9}
Model & \(h{=}10\) & \(h{=}20\) & \(h{=}50\) & \(h{=}100\) & \(h{=}10\) & \(h{=}20\) & \(h{=}50\) & \(h{=}100\) \\
\midrule
\endfirsthead
\multicolumn{9}{@{}l}{\emph{Table~S8, continued}} \\
\toprule
& \multicolumn{4}{c}{macro-F1} & \multicolumn{4}{c}{MCC} \\
\cmidrule(lr){2-5}\cmidrule(l){6-9}
Model & \(h{=}10\) & \(h{=}20\) & \(h{=}50\) & \(h{=}100\) & \(h{=}10\) & \(h{=}20\) & \(h{=}50\) & \(h{=}100\) \\
\midrule
\endhead
\midrule
\multicolumn{9}{@{}r}{\emph{continued on next page}} \\
\endfoot
\bottomrule
\endlastfoot
Majority (always neutral) & 0.286 & 0.253 & 0.196 & 0.170 & 0.000 & 0.000 & 0.000 & 0.000 \\
Class-prior sampler & 0.332 & 0.331 & 0.332 & 0.331 & 0.000 & 0.000 & 0.000 & 0.000 \\
Transformer & 0.504\(\pm\).004 & 0.503\(\pm\).003 & 0.477\(\pm\).003 & 0.463\(\pm\).001 & 0.291\(\pm\).003 & 0.287\(\pm\).002 & 0.247\(\pm\).006 & 0.202\(\pm\).001 \\
LSTM & 0.500\(\pm\).004 & 0.496\(\pm\).003 & 0.477\(\pm\).001 & 0.462\(\pm\).001 & 0.292\(\pm\).002 & 0.285\(\pm\).005 & 0.248\(\pm\).002 & 0.204\(\pm\).001 \\
Stateful LSTM & 0.515\(\pm\).001 & 0.506\(\pm\).002 & 0.491\(\pm\).002 & 0.468\(\pm\).003 & 0.309\(\pm\).004 & 0.298\(\pm\).002 & 0.257\(\pm\).002 & 0.211\(\pm\).003 \\
Memory-bank LSTM & 0.515\(\pm\).005 & 0.505\(\pm\).002 & 0.486\(\pm\).004 & 0.467\(\pm\).002 & 0.302\(\pm\).004 & 0.289\(\pm\).007 & 0.254\(\pm\).003 & 0.209\(\pm\).002 \\
PMT-Pure & 0.483\(\pm\).002 & 0.449\(\pm\).002 & 0.380\(\pm\).002 & 0.378\(\pm\).003 & 0.268\(\pm\).002 & 0.246\(\pm\).002 & 0.173\(\pm\).002 & 0.153\(\pm\).002 \\
PMT & 0.495\(\pm\).002 & 0.473\(\pm\).002 & 0.383\(\pm\).003 & 0.417\(\pm\).002 & 0.296\(\pm\).003 & 0.273\(\pm\).003 & 0.191\(\pm\).003 & 0.167\(\pm\).002 \\
PMT-Recall & 0.495\(\pm\).002 & 0.477\(\pm\).002 & 0.435\(\pm\).003 & 0.388\(\pm\).003 & 0.323\(\pm\).003 & 0.275\(\pm\).002 & 0.215\(\pm\).003 & 0.175\(\pm\).002 \\
PMT-Stacked & 0.488\(\pm\).002 & 0.465\(\pm\).002 & 0.425\(\pm\).003 & 0.391\(\pm\).003 & 0.326\(\pm\).003 & 0.237\(\pm\).003 & 0.201\(\pm\).003 & 0.160\(\pm\).003 \\
\end{longtable}
\endgroup

\begingroup\footnotesize\setlength{\tabcolsep}{3pt}
\begin{longtable}{@{}>{\raggedright\arraybackslash}p{0.16\linewidth}rrrrrrrr@{}}
\caption{Calibration by model and horizon: expected calibration error (ECE) and negative log-likelihood (NLL), lower is better, averaged over the three assets. \(\pm\) as in Table S8. Per-asset values, with MCE and Brier score, are in Table S14.}\label{tab:s9}\\
\toprule
& \multicolumn{4}{c}{ECE} & \multicolumn{4}{c}{NLL} \\
\cmidrule(lr){2-5}\cmidrule(l){6-9}
Model & \(h{=}10\) & \(h{=}20\) & \(h{=}50\) & \(h{=}100\) & \(h{=}10\) & \(h{=}20\) & \(h{=}50\) & \(h{=}100\) \\
\midrule
\endfirsthead
\multicolumn{9}{@{}l}{\emph{Table~S9, continued}} \\
\toprule
& \multicolumn{4}{c}{ECE} & \multicolumn{4}{c}{NLL} \\
\cmidrule(lr){2-5}\cmidrule(l){6-9}
Model & \(h{=}10\) & \(h{=}20\) & \(h{=}50\) & \(h{=}100\) & \(h{=}10\) & \(h{=}20\) & \(h{=}50\) & \(h{=}100\) \\
\midrule
\endhead
\midrule
\multicolumn{9}{@{}r}{\emph{continued on next page}} \\
\endfoot
\bottomrule
\endlastfoot
Transformer & 0.042\(\pm\).006 & 0.032\(\pm\).009 & 0.038\(\pm\).004 & 0.017\(\pm\).001 & 0.860\(\pm\).009 & 0.896\(\pm\).008 & 0.981\(\pm\).006 & 1.013\(\pm\).001 \\
LSTM & 0.053\(\pm\).010 & 0.041\(\pm\).008 & 0.039\(\pm\).005 & 0.016\(\pm\).001 & 0.859\(\pm\).014 & 0.910\(\pm\).006 & 0.986\(\pm\).002 & 1.012\(\pm\).001 \\
Stateful LSTM & 0.033\(\pm\).003 & 0.029\(\pm\).004 & 0.021\(\pm\).007 & 0.016\(\pm\).002 & 0.820\(\pm\).008 & 0.891\(\pm\).004 & 0.962\(\pm\).005 & 1.008\(\pm\).002 \\
Memory-bank LSTM & 0.058\(\pm\).008 & 0.027\(\pm\).004 & 0.028\(\pm\).009 & 0.013\(\pm\).001 & 0.811\(\pm\).011 & 0.888\(\pm\).004 & 0.969\(\pm\).009 & 1.007\(\pm\).001 \\
PMT-Pure & 0.066\(\pm\).006 & 0.034\(\pm\).008 & 0.101\(\pm\).008 & 0.048\(\pm\).006 & 0.815\(\pm\).011 & 0.910\(\pm\).004 & 1.113\(\pm\).008 & 1.041\(\pm\).006 \\
PMT & 0.077\(\pm\).009 & 0.031\(\pm\).004 & 0.113\(\pm\).008 & 0.041\(\pm\).006 & 0.801\(\pm\).006 & 0.866\(\pm\).008 & 1.101\(\pm\).007 & 1.026\(\pm\).009 \\
PMT-Recall & 0.026\(\pm\).007 & 0.044\(\pm\).006 & 0.042\(\pm\).009 & 0.070\(\pm\).008 & 0.780\(\pm\).009 & 0.872\(\pm\).007 & 0.966\(\pm\).004 & 1.043\(\pm\).007 \\
PMT-Stacked & 0.058\(\pm\).008 & 0.056\(\pm\).007 & 0.035\(\pm\).007 & 0.029\(\pm\).005 & 0.803\(\pm\).008 & 0.850\(\pm\).008 & 0.964\(\pm\).007 & 1.030\(\pm\).008 \\
\end{longtable}
\endgroup

\subsection*{F.1 Finding M1: Aggregate Discrimination and Calibration}

Carrying recurrent state across the windows of a trading day improves every aggregate measure over the stateless LSTM (Table S7). Averaged over the twelve asset\(\times\)horizon cells, the stateful LSTM reaches macro-F1 \(0.495\) against \(0.484\) (\(+2.3\%\)) and MCC \(0.269\) against \(0.257\) (\(+4.7\%\)), and it is the best-calibrated model in the ablation on ECE (\(0.025\) against the LSTM's \(0.037\), \(-32.4\%\)) and MCE (\(0.062\) against \(0.076\), \(-18.4\%\)), with Brier score \(0.557\) and NLL \(0.920\) against the LSTM's \(0.569\) and \(0.942\) (\(-2.1\%\) and \(-2.3\%\)). The gain is consistent in sign: the stateful LSTM exceeds the LSTM on macro-F1, MCC and NLL in all 12 cells, and the memory-bank LSTM does so on macro-F1 and NLL in all 12 and on MCC in 10, trailing at AAPL \(h{=}20\) (\(0.240\) vs.~\(0.247\)) and tying at NVDA \(h{=}50\) (Table S13). The margins are small in places: below \(0.005\) macro-F1 in five cells for the stateful LSTM and four for the memory-bank LSTM, all on NVDA and TSLA at \(h\geq20\). The discrimination gain is largest at short horizons (\(0.515\) vs.~\(0.500\) macro-F1 at \(h{=}10\), \(+3.0\%\)) and smallest at \(h{=}100\) (\(0.468\) vs.~\(0.462\), \(+1.3\%\)), where the four baselines span only \(0.006\) (Table S8, Fig. 4a). The calibration gain is concentrated at \(h\le50\) (ECE \(0.033\) vs.~\(0.053\) at \(h{=}10\), \(-37.7\%\); \(0.029\) vs.~\(0.041\) at \(h{=}20\), \(-29.3\%\); \(0.021\) vs.~\(0.039\) at \(h{=}50\), \(-46.2\%\); Table S9, Fig. 4c) and absent at \(h{=}100\) (\(0.016\) for both), and in no cell does the stateful LSTM's ECE exceed the LSTM's by more than \(0.002\) (Table S14). The Transformer is close to the LSTM (macro-F1 \(0.487\) vs.~\(0.484\), \(+0.6\%\); identical MCC of \(0.257\)), so within-window attention adds little over recurrence on the same \(512\)-event context. Because the two LSTMs were tuned separately, the gain is attributable to earlier context most cleanly in the four cells where both are single-layer and architecturally identical: AAPL at \(h{=}10\), NVDA at \(h{=}100\), and TSLA at \(h{=}50\) and \(h{=}100\) (Table S16). The stateful LSTM leads in all four, by \(0.017\) macro-F1 (\(+3.7\%\)) on AAPL at \(h{=}10\) and by \(0.004\) (\(+0.8\)--\(0.9\%\)) in each of the other three, a mean of \(0.007\) against the aggregate \(0.011\). The calibration gain at matched architecture is confined to AAPL at \(h{=}10\) (\(0.020\) lower ECE, \(-30.8\%\)); in the other three cells the two ECEs are within \(0.002\) of each other.

Retrieval adds nothing measurable to the carried state. The memory-bank LSTM matches the stateful LSTM on macro-F1 (\(0.493\) vs.~\(0.495\)), Brier score (\(0.556\) vs.~\(0.557\)) and NLL (\(0.919\) vs.~\(0.920\)), and trails it on MCC (\(0.264\), \(-1.9\%\)), ECE (\(0.031\), \(+24.0\%\)) and MCE (\(0.075\), \(+21.0\%\)). Its calibration deficit sits at \(h{=}10\), where its ECE of \(0.058\) is the highest among the baselines.

The test-time-training models do not add to this. Their aggregate macro-F1 is \(0.423\)--\(0.449\) and their MCC \(0.210\)--\(0.247\), below every baseline: the stateful LSTM (\(0.495\), \(0.269\); \(9.3\)--\(14.5\%\) and \(8.2\)--\(21.9\%\) below it), the memory-bank LSTM (\(0.493\), \(0.264\)) and the stateless models (\(0.484\)--\(0.487\), \(0.257\)). Averaged over assets, they trail every baseline on macro-F1 at every horizon (Table S8), least at \(h{=}10\), where the best of them, PMT and PMT-Recall, reach \(0.495\) against the baselines' \(0.500\)--\(0.515\). MCC at \(h{=}10\) is the exception: PMT-Stacked and PMT-Recall have the highest MCC of any model (\(0.326\) and \(0.323\) against the stateful LSTM's \(0.309\), \(+5.5\%\) and \(+4.5\%\)), and PMT (\(0.296\)) exceeds the Transformer and LSTM (\(0.291\) and \(0.292\)). From \(h{=}20\) on, every test-time-training variant trails every baseline on both measures; at \(h{=}50\) the best of them reaches macro-F1 \(0.435\) against the baselines' \(0.477\)--\(0.491\) (\(8.8\)--\(11.4\%\) lower), and at \(h{=}100\) \(0.417\) against \(0.462\)--\(0.468\) (\(9.7\)--\(10.9\%\) lower). Each of the four also has a higher ECE than every baseline (\(0.045\)--\(0.065\) against \(0.025\)--\(0.037\)). Their MCE ranges from \(0.078\) to \(0.130\) (mean \(0.104\)) against \(0.062\)--\(0.085\) for the baselines, with only PMT-Stacked inside the baseline range. The strongest variant on aggregate, PMT-Recall, is also worse calibrated than the stateful LSTM (ECE \(0.046\) vs.~\(0.025\), \(+84.0\%\); MCE \(0.095\) vs.~\(0.062\), \(+53.2\%\)). That aggregate hides a split by horizon: at \(h{=}10\) its mean ECE of \(0.026\) is the lowest of any model (baselines \(0.033\)--\(0.058\), which it undercuts by \(21.2\)--\(55.2\%\)), while at \(h{=}100\) its \(0.070\) is the highest (baselines \(0.013\)--\(0.017\), a factor of \(4.1\)--\(5.4\); Table S9). On the proper scoring rules PMT-Stacked and PMT-Recall are the lowest of any model, marginally below the stateful baselines (Brier \(0.551\)--\(0.555\) against \(0.556\)--\(0.557\); NLL \(0.912\)--\(0.915\) against \(0.919\)--\(0.920\)), by \(0.001\)--\(0.006\) in Brier (\(0.2\)--\(1.1\%\)) and \(0.004\)--\(0.008\) in NLL (\(0.4\)--\(0.9\%\)). PMT-Pure and PMT are worse than every baseline (Brier \(0.570\)--\(0.579\) against \(0.556\)--\(0.569\); NLL \(0.949\)--\(0.970\) against \(0.919\)--\(0.942\)). That deficit is largely confined to AAPL at \(h{=}50\), where both modules are badly miscalibrated (ECE \(0.233\) and \(0.248\); Brier \(0.799\) and \(0.804\)). With that cell dropped for every model, PMT is level with the stateful baselines (Brier \(0.549\) against \(0.549\)--\(0.552\); NLL \(0.910\) against \(0.909\)--\(0.912\)), while the module without attention is level with the Transformer on Brier (\(0.559\)) but still behind every baseline on NLL (\(0.935\) against \(0.909\)--\(0.930\)); the ECE of both (\(0.047\)--\(0.049\)) still exceeds every baseline's on the same cells (\(0.024\)--\(0.033\)). The same cell carries the lead of PMT-Stacked and PMT-Recall on the proper scoring rules: without it they are level with the memory-bank LSTM (Brier \(0.549\)--\(0.550\) against \(0.549\); NLL \(0.908\) against \(0.909\)) and marginally below the stateful LSTM (\(0.552\), \(0.912\)).

\subsection*{F.2 Finding M2: Selective Prediction}

Table S10 reports, at each confidence threshold, the share of predictions retained and the macro-F1 over them, and Fig. 5 plots these operating points as cumulative selective-prediction curves; Table S11 breaks down the most confident operating point by horizon. Because the thresholds apply to raw confidence, coverage is read together with the calibration measures of Finding M1 (Tables S7 and S9; per asset in Table S14). Most predictions are unconfident for every model: \(82\)--\(88\%\) fall below confidence \(0.7\) (\(86\%\) for each baseline), and \(3.9\)--\(6.7\%\) reach \(0.9\). The stateful LSTM retains at least as many predictions as the LSTM at every threshold and is more discriminative at every threshold, by a margin that grows from \(0.016\) macro-F1 at \(0.5\) (\(0.569\) vs.~\(0.553\), \(+2.9\%\)) to \(0.023\) at \(0.7\) (\(0.760\) vs.~\(0.737\), \(+3.1\%\)) and \(0.026\) at \(0.8\) (\(0.813\) vs.~\(0.787\), \(+3.3\%\)). At \(0.9\) it holds \(4.7\%\) of predictions against \(4.1\%\) (\(14.6\%\) more in relative terms), at macro-F1 \(0.840\) against \(0.798\). It is the only baseline that improves on the LSTM in both coverage and macro-F1 at every threshold. With the lower ECE of Finding M1, this shows that the extra confidence is warranted.

Where the extra decisiveness arises depends on the horizon (Table S11). At \(h{=}10\) the stateful LSTM places \(8.2\%\) of its predictions at confidence \(0.9\) or above against the LSTM's \(6.4\%\) (\(29.2\%\) more in relative terms), at macro-F1 \(0.895\) against \(0.870\), so the larger bin is more discriminative. At each of \(h\in\{20,50\}\) the Transformer, LSTM and stateful LSTM are level in the top bin, within \(0.33\) points of coverage and \(0.015\) macro-F1 of each other. At \(h{=}100\) the top bin is small (\(2.2\)--\(2.4\%\) of predictions) and its macro-F1 is \(0.430\)--\(0.508\) for the LSTM, Transformer and memory-bank LSTM, against \(0.631\) for the stateful LSTM. Because macro-F1 scores every class absent from a bin as zero, a bin this small whose predictions fall mostly in one class scores near \(\tfrac13\) however accurate it is, so this gap reflects the class composition of the most confident predictions as much as their correctness.

The retrieval bank does not share this behavior at the confident end. The memory-bank LSTM nearly matches the stateful LSTM's coverage at every threshold (\(4.6\%\) against \(4.7\%\) at \(0.9\)) but not its discrimination: its macro-F1 is above the LSTM's at confidence \(0.5\) (\(0.562\) vs.~\(0.553\), \(+1.6\%\)), level at \(0.6\) (\(0.648\) vs.~\(0.647\)), and below it from \(0.7\) upward, by \(0.014\)--\(0.041\) (about \(2\)--\(5\%\)). In the top bin it trails the LSTM at \(h{=}10\) (\(0.829\) vs.~\(0.870\), \(-4.7\%\)) and \(h{=}20\) (\(0.862\) vs.~\(0.911\), \(-5.4\%\)), and is marginally ahead at \(h{=}50\) (\(0.908\) vs.~\(0.901\), \(+0.8\%\)); it also trails at \(h{=}100\) (\(0.430\) vs.~\(0.508\)).

At every threshold the test-time-training models' macro-F1 is below the stateful LSTM's, and up to confidence \(0.7\) it is also below the LSTM's. Two of them trade discrimination for coverage: PMT-Recall and PMT retain more predictions than any baseline at every threshold (\(6.7\%\) and \(5.7\%\) at \(0.9\), against \(4.0\)--\(4.7\%\)). The other two are not more decisive: PMT-Stacked retains fewer predictions than every baseline up to confidence \(0.8\) (\(47.2\%\) at \(0.5\), against \(50.5\)--\(52.1\%\)), and PMT-Pure fewer from \(0.7\) upward (\(11.6\%\), \(6.5\%\) and \(3.9\%\), against \(13.8\)--\(14.2\%\), \(7.7\)--\(8.4\%\) and \(4.0\)--\(4.7\%\)). Only at the two highest thresholds do PMT-Stacked and PMT-Recall overtake the LSTM, at \(0.8\) (\(0.791\)--\(0.798\) vs.~\(0.787\), \(+0.5\)--\(1.4\%\)) and at \(0.9\) (\(0.827\)--\(0.829\) vs.~\(0.798\), \(+3.6\)--\(3.9\%\)), where their lead, like the stateful LSTM's, comes largely from \(h{=}100\); they remain below the stateful LSTM's \(0.813\) and \(0.840\) (by \(1.8\)--\(2.7\%\) and \(1.3\)--\(1.5\%\)). PMT-Pure and PMT stay below the LSTM at every threshold (\(0.750\) and \(0.793\) at \(0.9\), against \(0.798\); \(-6.0\%\) and \(-0.6\%\)). At the confident end, the best test-time-training variants come close to the stateful LSTM without matching it, at \(24\)--\(25\times\) its per-sequence latency (Appendix F.3).

\begingroup\footnotesize\setlength{\tabcolsep}{4pt}
\begin{longtable}{@{}llrr@{}}
\caption{Operating points across the confidence ladder, mean over asset\(\times\)horizon. Coverage is the share of test predictions whose top-label confidence is at least the threshold; macro-F1 is computed over those predictions within each asset\(\times\)horizon cell and averaged over the \(12\) cells.}\label{tab:s10}\\
\toprule
Confidence & Model & Coverage (\%) & macro-F1 \\
\midrule
\endfirsthead
\multicolumn{4}{@{}l}{\emph{Table~S10, continued}} \\
\toprule
Confidence & Model & Coverage (\%) & macro-F1 \\
\midrule
\endhead
\midrule
\multicolumn{4}{@{}r}{\emph{continued on next page}} \\
\endfoot
\bottomrule
\endlastfoot
\(\ge\) 0.5 & Transformer & 50.5 \(\pm\) 1.0 & 0.552 \(\pm\) .003 \\
 & LSTM & 51.0 \(\pm\) 0.8 & 0.553 \(\pm\) .003 \\
 & Stateful LSTM & 52.1 \(\pm\) 0.6 & \textbf{0.569} \(\pm\) .002 \\
 & Memory-bank LSTM & 51.5 \(\pm\) 0.9 & 0.562 \(\pm\) .003 \\
 & PMT-Pure & 52.3 \(\pm\) 0.9 & 0.481 \(\pm\) .002 \\
 & PMT & 57.0 \(\pm\) 1.1 & 0.492 \(\pm\) .005 \\
 & PMT-Recall & 55.8 \(\pm\) 1.3 & 0.510 \(\pm\) .002 \\
 & PMT-Stacked & 47.2 \(\pm\) 0.9 & 0.524 \(\pm\) .002 \\
\(\ge\) 0.6 & Transformer & 25.9 \(\pm\) 0.7 & 0.644 \(\pm\) .007 \\
 & LSTM & 26.1 \(\pm\) 0.7 & 0.647 \(\pm\) .005 \\
 & Stateful LSTM & 26.2 \(\pm\) 0.4 & \textbf{0.668} \(\pm\) .004 \\
 & Memory-bank LSTM & 26.2 \(\pm\) 0.6 & 0.648 \(\pm\) .008 \\
 & PMT-Pure & 28.7 \(\pm\) 0.3 & 0.525 \(\pm\) .007 \\
 & PMT & 31.2 \(\pm\) 0.5 & 0.565 \(\pm\) .005 \\
 & PMT-Recall & 30.9 \(\pm\) 0.4 & 0.592 \(\pm\) .004 \\
 & PMT-Stacked & 22.9 \(\pm\) 0.5 & 0.601 \(\pm\) .004 \\
\(\ge\) 0.7 & Transformer & 14.0 \(\pm\) 0.4 & 0.725 \(\pm\) .006 \\
 & LSTM & 13.8 \(\pm\) 0.4 & 0.737 \(\pm\) .007 \\
 & Stateful LSTM & 14.2 \(\pm\) 0.3 & \textbf{0.760} \(\pm\) .008 \\
 & Memory-bank LSTM & 13.9 \(\pm\) 0.4 & 0.723 \(\pm\) .017 \\
 & PMT-Pure & 11.6 \(\pm\) 0.4 & 0.682 \(\pm\) .012 \\
 & PMT & 16.0 \(\pm\) 0.2 & 0.699 \(\pm\) .008 \\
 & PMT-Recall & 18.1 \(\pm\) 0.4 & 0.713 \(\pm\) .006 \\
 & PMT-Stacked & 12.1 \(\pm\) 0.3 & 0.723 \(\pm\) .002 \\
\(\ge\) 0.8 & Transformer & 7.7 \(\pm\) 0.2 & 0.772 \(\pm\) .007 \\
 & LSTM & 7.7 \(\pm\) 0.2 & 0.787 \(\pm\) .009 \\
 & Stateful LSTM & 8.4 \(\pm\) 0.3 & \textbf{0.813} \(\pm\) .013 \\
 & Memory-bank LSTM & 8.1 \(\pm\) 0.2 & 0.756 \(\pm\) .027 \\
 & PMT-Pure & 6.5 \(\pm\) 0.1 & 0.754 \(\pm\) .015 \\
 & PMT & 9.6 \(\pm\) 0.2 & 0.772 \(\pm\) .012 \\
 & PMT-Recall & 11.2 \(\pm\) 0.4 & 0.798 \(\pm\) .009 \\
 & PMT-Stacked & 7.5 \(\pm\) 0.2 & 0.791 \(\pm\) .005 \\
\(\ge\) 0.9 & Transformer & 4.0 \(\pm\) 0.1 & 0.783 \(\pm\) .009 \\
 & LSTM & 4.1 \(\pm\) 0.1 & 0.798 \(\pm\) .013 \\
 & Stateful LSTM & 4.7 \(\pm\) 0.1 & \textbf{0.840} \(\pm\) .009 \\
 & Memory-bank LSTM & 4.6 \(\pm\) 0.2 & 0.757 \(\pm\) .021 \\
 & PMT-Pure & 3.9 \(\pm\) 0.1 & 0.750 \(\pm\) .006 \\
 & PMT & 5.7 \(\pm\) 0.1 & 0.793 \(\pm\) .003 \\
 & PMT-Recall & 6.7 \(\pm\) 0.1 & 0.829 \(\pm\) .004 \\
 & PMT-Stacked & 4.5 \(\pm\) 0.1 & 0.827 \(\pm\) .004 \\
\end{longtable}
\endgroup

\begingroup\footnotesize\setlength{\tabcolsep}{4pt}
\begin{longtable}{@{}lrrrr@{}}
\caption{Operating point at confidence \(\ge 90\%\) from Table S10, by horizon \(h\), averaged over assets. Mean \(\pm\) s.d. over seeds; best mean per column in bold.}\label{tab:s11}\\
\toprule
Model & \(h{=}10\) & \(h{=}20\) & \(h{=}50\) & \(h{=}100\) \\
\midrule
\endfirsthead
\multicolumn{5}{@{}l}{\emph{Table~S11, continued}} \\
\toprule
Model & \(h{=}10\) & \(h{=}20\) & \(h{=}50\) & \(h{=}100\) \\
\midrule
\endhead
\midrule
\multicolumn{5}{@{}r}{\emph{continued on next page}} \\
\endfoot
\bottomrule
\endlastfoot
\multicolumn{5}{@{}l}{\emph{Coverage (\%)}} \\
Transformer & 5.60 \(\pm\) 0.28 & 4.91 \(\pm\) 0.36 & 3.36 \(\pm\) 0.19 & 2.21 \(\pm\) 0.01 \\
LSTM & 6.36 \(\pm\) 0.35 & 4.71 \(\pm\) 0.23 & 3.20 \(\pm\) 0.05 & 2.19 \(\pm\) 0.02 \\
Stateful LSTM & 8.22 \(\pm\) 0.29 & 5.04 \(\pm\) 0.23 & 3.30 \(\pm\) 0.06 & 2.39 \(\pm\) 0.02 \\
Memory-bank LSTM & 7.89 \(\pm\) 0.58 & 4.92 \(\pm\) 0.36 & 3.43 \(\pm\) 0.08 & 2.35 \(\pm\) 0.04 \\
PMT-Pure & 5.10 \(\pm\) 0.28 & 4.75 \(\pm\) 0.34 & 3.63 \(\pm\) 0.15 & 2.21 \(\pm\) 0.03 \\
PMT & 9.01 \(\pm\) 0.27 & 7.01 \(\pm\) 0.07 & 4.37 \(\pm\) 0.02 & 2.30 \(\pm\) 0.04 \\
PMT-Recall & \textbf{11.70} \(\pm\) 0.23 & \textbf{8.21} \(\pm\) 0.09 & \textbf{4.53} \(\pm\) 0.09 & \textbf{2.48} \(\pm\) 0.03 \\
PMT-Stacked & 7.48 \(\pm\) 0.25 & 5.26 \(\pm\) 0.22 & 2.94 \(\pm\) 0.13 & 2.22 \(\pm\) 0.04 \\
\addlinespace
\multicolumn{5}{@{}l}{\emph{Macro-F1}} \\
Transformer & 0.883 \(\pm\) .007 & 0.904 \(\pm\) .005 & 0.902 \(\pm\) .005 & 0.441 \(\pm\) .033 \\
LSTM & 0.870 \(\pm\) .012 & 0.911 \(\pm\) .008 & 0.901 \(\pm\) .003 & 0.508 \(\pm\) .016 \\
Stateful LSTM & \textbf{0.895} \(\pm\) .009 & \textbf{0.917} \(\pm\) .002 & \textbf{0.916} \(\pm\) .002 & \textbf{0.631} \(\pm\) .021 \\
Memory-bank LSTM & 0.829 \(\pm\) .040 & 0.862 \(\pm\) .099 & 0.908 \(\pm\) .006 & 0.430 \(\pm\) .023 \\
PMT-Pure & 0.737 \(\pm\) .007 & 0.802 \(\pm\) .004 & 0.877 \(\pm\) .006 & 0.583 \(\pm\) .023 \\
PMT & 0.824 \(\pm\) .004 & 0.860 \(\pm\) .005 & 0.878 \(\pm\) .009 & 0.608 \(\pm\) .004 \\
PMT-Recall & 0.894 \(\pm\) .008 & 0.903 \(\pm\) .004 & 0.896 \(\pm\) .006 & 0.622 \(\pm\) .009 \\
PMT-Stacked & 0.877 \(\pm\) .003 & 0.905 \(\pm\) .005 & 0.912 \(\pm\) .003 & 0.614 \(\pm\) .009 \\
\end{longtable}
\endgroup

\subsection*{F.3 Finding M3: Latency and the Event-Rate Budget}

Table S12 reports per-sequence latency, as the median over the timed calls averaged over the \(12\) asset\(\times\)horizon configurations. At single-sequence inference, within-window attention is faster than recurrence: the Transformer takes \(6.91\)\,ms against the LSTM's \(8.20\)\,ms (\(0.84\times\)). Carrying state is close to free. The stateful LSTM takes \(8.27\)\,ms, \(1.01\times\) the LSTM, and the retrieval bank adds \(14\%\) to the stateful LSTM (\(9.42\)\,ms). The test-time-training variants are \(7\)--\(25\times\) slower: \(60.5\) and \(62.5\)\,ms for PMT-Pure and PMT (\(7.3\times\) and \(7.6\times\) the stateful LSTM), and \(196\) and \(208\)\,ms for PMT-Stacked and PMT-Recall (\(24\times\) and \(25\times\)). The strongest test-time-training variant on aggregate, PMT-Recall, still trails the stateful LSTM by \(0.046\) macro-F1 at \(25\times\) its per-sequence latency.

Each prediction covers \(512\) events, so a model keeps pace as long as it scores a window before the next \(512\) events have arrived. From the dataset profile (Table~I), \(512\) events span \(5.7\)\,ms on AAPL, \(10.9\)\,ms on NVDA and \(11.8\)\,ms on TSLA at the median inter-event gap, the pace inside bursts of activity, and \(2.9\)\,s, \(1.0\)\,s and \(1.6\)\,s at the average pace of a median day (\(6.5\)\,h over \(4.2\)M, \(11.5\)M and \(7.5\)M events). At the average pace every model keeps up comfortably: the baselines (\(6.9\)--\(9.4\)\,ms) have a margin of at least \(110\times\), and even the slowest test-time-training model, PMT-Recall at \(208\)\,ms, has \(5.0\times\) on NVDA, the busiest name. At burst pace the baselines fit the NVDA and TSLA budgets, but all four exceed AAPL's \(5.7\)\,ms, by up to \(1.7\times\). A baseline therefore falls briefly behind during bursts on AAPL only, and catches up as activity subsides. The test-time-training models exceed every burst budget, by \(5.1\)--\(37\times\).

The window budget measures throughput, whether a model keeps up with the stream. At \(h{=}10\) the horizon itself spans about \(0.1\)--\(0.25\)\,ms at the median gap and \(20\)--\(56\)\,ms at the average pace of a median day, so during bursts every model in Table S12 returns its forecast after the predicted move has resolved. A stateful recurrent model can also be advanced one event at a time and emit a forecast after each, whereas a stateless model must re-read its \(512\)-event window for every forecast. We timed whole windows only and did not evaluate event-by-event prediction.

\begingroup\footnotesize\setlength{\tabcolsep}{4pt}
\begin{longtable}{@{}lrrrrr@{}}
\caption{Inference latency per sequence of \(512\) events on an NVIDIA GH200, including the embedding, for the tuned configurations of the memory ablation (Tables S16 and S17; Table~IV covers the fixed configurations of the tokenizer ablation), with the stateful models carrying their state from call to call. Each model is timed on \(200\) calls that reuse one input sequence, after \(10\) untimed warm-up calls; for the memory-bank LSTM the warm-up is extended to \(N{+}1\) calls, \(N\) being its bank size, so the bank is full before timing starts. Latency is the median over the timed calls, averaged over the \(12\) asset\(\times\)horizon configurations of the ablation.}\label{tab:s12}\\
\toprule
Model & Warm-up calls & Timed calls & ms/seq & vs.~LSTM & vs.~stateful LSTM \\
\midrule
\endfirsthead
\multicolumn{6}{@{}l}{\emph{Table~S12, continued}} \\
\toprule
Model & Warm-up calls & Timed calls & ms/seq & vs.~LSTM & vs.~stateful LSTM \\
\midrule
\endhead
\midrule
\multicolumn{6}{@{}r}{\emph{continued on next page}} \\
\endfoot
\bottomrule
\endlastfoot
Transformer & 10 & 200 & 6.912 & \(0.84\times\) & \(0.84\times\) \\
LSTM & 10 & 200 & 8.200 & \(1.00\times\) & \(0.99\times\) \\
Stateful LSTM & 10 & 200 & 8.268 & \(1.01\times\) & \(1.00\times\) \\
Memory-bank LSTM & \(N{+}1\) & 200 & 9.415 & \(1.15\times\) & \(1.14\times\) \\
PMT-Pure & 10 & 200 & 60.490 & \(7.4\times\) & \(7.3\times\) \\
PMT & 10 & 200 & 62.495 & \(7.6\times\) & \(7.6\times\) \\
PMT-Recall & 10 & 200 & 208.088 & \(25\times\) & \(25\times\) \\
PMT-Stacked & 10 & 200 & 195.564 & \(24\times\) & \(24\times\) \\
\end{longtable}
\endgroup

\section*{Appendix G: Per-Asset Results}

\subsection*{G.1 Discrimination}

\begingroup\footnotesize\setlength{\tabcolsep}{4pt}
\begin{longtable}{@{}>{\raggedright\arraybackslash}p{0.22\linewidth}lrrr@{}}
\caption{Per-model, per-asset, per-horizon discrimination metrics. Macro-averaged \(F_1\) and Matthews correlation coefficient (MCC) on the test set, mean \(\pm\) seed standard deviation. Higher is better throughout; \(h\) is the prediction horizon in events.}\label{tab:s13}\\
\toprule
Model & Asset & \(h\) & macro-F1 & MCC \\
\midrule
\endfirsthead
\multicolumn{5}{@{}l}{\emph{Table~S13, continued}} \\
\toprule
Model & Asset & \(h\) & macro-F1 & MCC \\
\midrule
\endhead
\midrule
\multicolumn{5}{@{}r}{\emph{continued on next page}} \\
\endfoot
\bottomrule
\endlastfoot
Transformer & AAPL & 10 & 0.458 \(\pm\) .008 & 0.237 \(\pm\) .005 \\
 &  & 20 & 0.469 \(\pm\) .002 & 0.255 \(\pm\) .001 \\
 &  & 50 & 0.406 \(\pm\) .003 & 0.183 \(\pm\) .003 \\
 &  & 100 & 0.425 \(\pm\) .000 & 0.157 \(\pm\) .001 \\
 & NVDA & 10 & 0.544 \(\pm\) .003 & 0.358 \(\pm\) .003 \\
 &  & 20 & 0.546 \(\pm\) .005 & 0.343 \(\pm\) .005 \\
 &  & 50 & 0.519 \(\pm\) .001 & 0.286 \(\pm\) .002 \\
 &  & 100 & 0.471 \(\pm\) .001 & 0.210 \(\pm\) .001 \\
 & TSLA & 10 & 0.511 \(\pm\) .008 & 0.279 \(\pm\) .007 \\
 &  & 20 & 0.493 \(\pm\) .007 & 0.264 \(\pm\) .004 \\
 &  & 50 & 0.507 \(\pm\) .009 & 0.272 \(\pm\) .017 \\
 &  & 100 & 0.492 \(\pm\) .002 & 0.240 \(\pm\) .003 \\
LSTM & AAPL & 10 & 0.460 \(\pm\) .008 & 0.240 \(\pm\) .004 \\
 &  & 20 & 0.459 \(\pm\) .007 & 0.247 \(\pm\) .013 \\
 &  & 50 & 0.394 \(\pm\) .003 & 0.177 \(\pm\) .005 \\
 &  & 100 & 0.420 \(\pm\) .003 & 0.154 \(\pm\) .002 \\
 & NVDA & 10 & 0.533 \(\pm\) .007 & 0.361 \(\pm\) .003 \\
 &  & 20 & 0.543 \(\pm\) .005 & 0.343 \(\pm\) .005 \\
 &  & 50 & 0.516 \(\pm\) .001 & 0.286 \(\pm\) .001 \\
 &  & 100 & 0.470 \(\pm\) .002 & 0.209 \(\pm\) .002 \\
 & TSLA & 10 & 0.508 \(\pm\) .007 & 0.276 \(\pm\) .004 \\
 &  & 20 & 0.485 \(\pm\) .004 & 0.265 \(\pm\) .001 \\
 &  & 50 & 0.520 \(\pm\) .001 & 0.281 \(\pm\) .002 \\
 &  & 100 & 0.497 \(\pm\) .000 & 0.248 \(\pm\) .001 \\
Stateful LSTM & AAPL & 10 & 0.477 \(\pm\) .002 & 0.243 \(\pm\) .001 \\
 &  & 20 & 0.478 \(\pm\) .000 & 0.263 \(\pm\) .002 \\
 &  & 50 & 0.429 \(\pm\) .006 & 0.192 \(\pm\) .005 \\
 &  & 100 & 0.428 \(\pm\) .008 & 0.165 \(\pm\) .007 \\
 & NVDA & 10 & 0.548 \(\pm\) .002 & 0.377 \(\pm\) .011 \\
 &  & 20 & 0.550 \(\pm\) .004 & 0.359 \(\pm\) .005 \\
 &  & 50 & 0.519 \(\pm\) .002 & 0.288 \(\pm\) .002 \\
 &  & 100 & 0.474 \(\pm\) .001 & 0.214 \(\pm\) .002 \\
 & TSLA & 10 & 0.520 \(\pm\) .002 & 0.306 \(\pm\) .003 \\
 &  & 20 & 0.489 \(\pm\) .003 & 0.273 \(\pm\) .001 \\
 &  & 50 & 0.524 \(\pm\) .001 & 0.290 \(\pm\) .002 \\
 &  & 100 & 0.501 \(\pm\) .001 & 0.254 \(\pm\) .002 \\
Memory-bank LSTM & AAPL & 10 & 0.479 \(\pm\) .008 & 0.246 \(\pm\) .004 \\
 &  & 20 & 0.472 \(\pm\) .006 & 0.240 \(\pm\) .019 \\
 &  & 50 & 0.416 \(\pm\) .011 & 0.186 \(\pm\) .010 \\
 &  & 100 & 0.430 \(\pm\) .005 & 0.163 \(\pm\) .005 \\
 & NVDA & 10 & 0.546 \(\pm\) .008 & 0.375 \(\pm\) .007 \\
 &  & 20 & 0.551 \(\pm\) .002 & 0.353 \(\pm\) .004 \\
 &  & 50 & 0.518 \(\pm\) .002 & 0.286 \(\pm\) .001 \\
 &  & 100 & 0.472 \(\pm\) .003 & 0.213 \(\pm\) .002 \\
 & TSLA & 10 & 0.521 \(\pm\) .008 & 0.286 \(\pm\) .010 \\
 &  & 20 & 0.491 \(\pm\) .001 & 0.275 \(\pm\) .004 \\
 &  & 50 & 0.523 \(\pm\) .002 & 0.289 \(\pm\) .001 \\
 &  & 100 & 0.499 \(\pm\) .002 & 0.250 \(\pm\) .004 \\
PMT-Pure & AAPL & 10 & 0.457 \(\pm\) .003 & 0.225 \(\pm\) .002 \\
 &  & 20 & 0.448 \(\pm\) .002 & 0.227 \(\pm\) .004 \\
 &  & 50 & 0.282 \(\pm\) .003\footnote{For both PMT-Pure and PMT on AAPL at \(h{=}50\), macro-\(F_1\) falls below the \(\approx\tfrac13\) expected from a prior-matched random predictor while MCC remains positive. This combination is consistent with predictions concentrating on two of the three classes: the neglected class contributes an \(F_1\) near zero to the macro average, while the remaining predictions stay informative.} & 0.116 \(\pm\) .002 \\
 &  & 100 & 0.375 \(\pm\) .004 & 0.138 \(\pm\) .002 \\
 & NVDA & 10 & 0.504 \(\pm\) .003 & 0.339 \(\pm\) .006 \\
 &  & 20 & 0.479 \(\pm\) .002 & 0.311 \(\pm\) .004 \\
 &  & 50 & 0.444 \(\pm\) .005 & 0.225 \(\pm\) .003 \\
 &  & 100 & 0.362 \(\pm\) .001 & 0.150 \(\pm\) .007 \\
 & TSLA & 10 & 0.487 \(\pm\) .002 & 0.240 \(\pm\) .002 \\
 &  & 20 & 0.420 \(\pm\) .006 & 0.201 \(\pm\) .003 \\
 &  & 50 & 0.414 \(\pm\) .004 & 0.179 \(\pm\) .005 \\
 &  & 100 & 0.398 \(\pm\) .007 & 0.172 \(\pm\) .001 \\
PMT & AAPL & 10 & 0.472 \(\pm\) .004 & 0.265 \(\pm\) .002 \\
 &  & 20 & 0.455 \(\pm\) .005 & 0.235 \(\pm\) .007 \\
 &  & 50 & 0.259 \(\pm\) .003 & 0.118 \(\pm\) .006 \\
 &  & 100 & 0.457 \(\pm\) .001 & 0.142 \(\pm\) .004 \\
 & NVDA & 10 & 0.506 \(\pm\) .006 & 0.353 \(\pm\) .003 \\
 &  & 20 & 0.499 \(\pm\) .002 & 0.324 \(\pm\) .005 \\
 &  & 50 & 0.442 \(\pm\) .007 & 0.235 \(\pm\) .004 \\
 &  & 100 & 0.375 \(\pm\) .003 & 0.164 \(\pm\) .001 \\
 & TSLA & 10 & 0.507 \(\pm\) .002 & 0.269 \(\pm\) .007 \\
 &  & 20 & 0.466 \(\pm\) .004 & 0.260 \(\pm\) .006 \\
 &  & 50 & 0.448 \(\pm\) .001 & 0.221 \(\pm\) .003 \\
 &  & 100 & 0.418 \(\pm\) .005 & 0.194 \(\pm\) .002 \\
PMT-Recall & AAPL & 10 & 0.462 \(\pm\) .005 & 0.284 \(\pm\) .004 \\
 &  & 20 & 0.464 \(\pm\) .003 & 0.244 \(\pm\) .006 \\
 &  & 50 & 0.389 \(\pm\) .007 & 0.171 \(\pm\) .002 \\
 &  & 100 & 0.365 \(\pm\) .004 & 0.143 \(\pm\) .005 \\
 & NVDA & 10 & 0.509 \(\pm\) .001 & 0.362 \(\pm\) .003 \\
 &  & 20 & 0.501 \(\pm\) .006 & 0.330 \(\pm\) .004 \\
 &  & 50 & 0.456 \(\pm\) .002 & 0.247 \(\pm\) .007 \\
 &  & 100 & 0.356 \(\pm\) .005 & 0.177 \(\pm\) .001 \\
 & TSLA & 10 & 0.515 \(\pm\) .004 & 0.322 \(\pm\) .006 \\
 &  & 20 & 0.465 \(\pm\) .003 & 0.251 \(\pm\) .002 \\
 &  & 50 & 0.461 \(\pm\) .005 & 0.228 \(\pm\) .004 \\
 &  & 100 & 0.444 \(\pm\) .007 & 0.206 \(\pm\) .003 \\
PMT-Stacked & AAPL & 10 & 0.467 \(\pm\) .002 & 0.275 \(\pm\) .005 \\
 &  & 20 & 0.454 \(\pm\) .006 & 0.235 \(\pm\) .001 \\
 &  & 50 & 0.404 \(\pm\) .004 & 0.156 \(\pm\) .007 \\
 &  & 100 & 0.373 \(\pm\) .003 & 0.136 \(\pm\) .006 \\
 & NVDA & 10 & 0.503 \(\pm\) .005 & 0.355 \(\pm\) .002 \\
 &  & 20 & 0.466 \(\pm\) .004 & 0.236 \(\pm\) .007 \\
 &  & 50 & 0.435 \(\pm\) .001 & 0.230 \(\pm\) .003 \\
 &  & 100 & 0.381 \(\pm\) .006 & 0.147 \(\pm\) .005 \\
 & TSLA & 10 & 0.495 \(\pm\) .003 & 0.348 \(\pm\) .006 \\
 &  & 20 & 0.474 \(\pm\) .002 & 0.239 \(\pm\) .004 \\
 &  & 50 & 0.437 \(\pm\) .007 & 0.217 \(\pm\) .001 \\
 &  & 100 & 0.418 \(\pm\) .005 & 0.197 \(\pm\) .003 \\
\end{longtable}
\endgroup

\subsection*{G.2 Calibration}

\begingroup\footnotesize\setlength{\tabcolsep}{4pt}
\begin{longtable}{@{}>{\raggedright\arraybackslash}p{0.20\linewidth}lrrrrr@{}}
\caption{Per-model, per-asset, per-horizon calibration and probabilistic-scoring metrics, mean \(\pm\) seed standard deviation. ECE and MCE are the expected and maximum calibration error over the confidence bins; Brier is the multiclass Brier score and NLL the mean negative log-likelihood on the test set. Lower is better throughout. \(h\) is the prediction horizon in events.}\label{tab:s14}\\
\toprule
Model & Asset & \(h\) & ECE & MCE & Brier & NLL \\
\midrule
\endfirsthead
\multicolumn{7}{@{}l}{\emph{Table~S14, continued}} \\
\toprule
Model & Asset & \(h\) & ECE & MCE & Brier & NLL \\
\midrule
\endhead
\midrule
\multicolumn{7}{@{}r}{\emph{continued on next page}} \\
\endfoot
\bottomrule
\endlastfoot
Transformer & AAPL & 10 & 0.064 \(\pm\) .007 & 0.113 \(\pm\) .009 & 0.584 \(\pm\) .009 & 0.978 \(\pm\) .011 \\
 &  & 20 & 0.043 \(\pm\) .008 & 0.074 \(\pm\) .010 & 0.596 \(\pm\) .003 & 0.988 \(\pm\) .004 \\
 &  & 50 & 0.074 \(\pm\) .008 & 0.164 \(\pm\) .017 & 0.642 \(\pm\) .003 & 1.054 \(\pm\) .004 \\
 &  & 100 & 0.035 \(\pm\) .003 & 0.092 \(\pm\) .003 & 0.637 \(\pm\) .001 & 1.055 \(\pm\) .001 \\
 & NVDA & 10 & 0.034 \(\pm\) .002 & 0.092 \(\pm\) .009 & 0.450 \(\pm\) .003 & 0.746 \(\pm\) .003 \\
 &  & 20 & 0.025 \(\pm\) .023 & 0.096 \(\pm\) .013 & 0.508 \(\pm\) .015 & 0.839 \(\pm\) .014 \\
 &  & 50 & 0.026 \(\pm\) .002 & 0.078 \(\pm\) .004 & 0.569 \(\pm\) .001 & 0.939 \(\pm\) .001 \\
 &  & 100 & 0.009 \(\pm\) .000 & 0.054 \(\pm\) .006 & 0.604 \(\pm\) .000 & 0.995 \(\pm\) .000 \\
 & TSLA & 10 & 0.027 \(\pm\) .017 & 0.087 \(\pm\) .043 & 0.511 \(\pm\) .019 & 0.857 \(\pm\) .024 \\
 &  & 20 & 0.028 \(\pm\) .008 & 0.099 \(\pm\) .020 & 0.526 \(\pm\) .012 & 0.860 \(\pm\) .017 \\
 &  & 50 & 0.013 \(\pm\) .010 & 0.044 \(\pm\) .026 & 0.569 \(\pm\) .011 & 0.950 \(\pm\) .018 \\
 &  & 100 & 0.006 \(\pm\) .002 & 0.027 \(\pm\) .005 & 0.593 \(\pm\) .001 & 0.988 \(\pm\) .002 \\
LSTM & AAPL & 10 & 0.065 \(\pm\) .013 & 0.069 \(\pm\) .028 & 0.558 \(\pm\) .012 & 0.939 \(\pm\) .012 \\
 &  & 20 & 0.051 \(\pm\) .011 & 0.082 \(\pm\) .013 & 0.606 \(\pm\) .005 & 1.002 \(\pm\) .007 \\
 &  & 50 & 0.085 \(\pm\) .014 & 0.178 \(\pm\) .013 & 0.650 \(\pm\) .005 & 1.068 \(\pm\) .007 \\
 &  & 100 & 0.035 \(\pm\) .002 & 0.068 \(\pm\) .010 & 0.639 \(\pm\) .001 & 1.058 \(\pm\) .001 \\
 & NVDA & 10 & 0.055 \(\pm\) .019 & 0.112 \(\pm\) .020 & 0.476 \(\pm\) .021 & 0.772 \(\pm\) .025 \\
 &  & 20 & 0.031 \(\pm\) .016 & 0.066 \(\pm\) .028 & 0.513 \(\pm\) .012 & 0.842 \(\pm\) .011 \\
 &  & 50 & 0.026 \(\pm\) .001 & 0.062 \(\pm\) .003 & 0.571 \(\pm\) .000 & 0.942 \(\pm\) .001 \\
 &  & 100 & 0.006 \(\pm\) .001 & 0.041 \(\pm\) .002 & 0.604 \(\pm\) .001 & 0.996 \(\pm\) .001 \\
 & TSLA & 10 & 0.039 \(\pm\) .018 & 0.074 \(\pm\) .032 & 0.516 \(\pm\) .023 & 0.867 \(\pm\) .029 \\
 &  & 20 & 0.040 \(\pm\) .014 & 0.117 \(\pm\) .062 & 0.545 \(\pm\) .010 & 0.886 \(\pm\) .012 \\
 &  & 50 & 0.005 \(\pm\) .001 & 0.029 \(\pm\) .003 & 0.567 \(\pm\) .002 & 0.947 \(\pm\) .003 \\
 &  & 100 & 0.006 \(\pm\) .003 & 0.018 \(\pm\) .009 & 0.588 \(\pm\) .000 & 0.981 \(\pm\) .001 \\
Stateful LSTM & AAPL & 10 & 0.045 \(\pm\) .007 & 0.055 \(\pm\) .015 & 0.516 \(\pm\) .008 & 0.876 \(\pm\) .009 \\
 &  & 20 & 0.030 \(\pm\) .006 & 0.047 \(\pm\) .008 & 0.587 \(\pm\) .000 & 0.972 \(\pm\) .001 \\
 &  & 50 & 0.037 \(\pm\) .021 & 0.099 \(\pm\) .034 & 0.615 \(\pm\) .010 & 1.014 \(\pm\) .015 \\
 &  & 100 & 0.037 \(\pm\) .007 & 0.069 \(\pm\) .008 & 0.637 \(\pm\) .003 & 1.055 \(\pm\) .005 \\
 & NVDA & 10 & 0.047 \(\pm\) .007 & 0.089 \(\pm\) .014 & 0.451 \(\pm\) .018 & 0.728 \(\pm\) .019 \\
 &  & 20 & 0.025 \(\pm\) .007 & 0.058 \(\pm\) .014 & 0.508 \(\pm\) .006 & 0.826 \(\pm\) .009 \\
 &  & 50 & 0.019 \(\pm\) .001 & 0.061 \(\pm\) .004 & 0.568 \(\pm\) .001 & 0.936 \(\pm\) .002 \\
 &  & 100 & 0.005 \(\pm\) .001 & 0.044 \(\pm\) .004 & 0.602 \(\pm\) .001 & 0.993 \(\pm\) .001 \\
 & TSLA & 10 & 0.006 \(\pm\) .002 & 0.046 \(\pm\) .007 & 0.519 \(\pm\) .002 & 0.855 \(\pm\) .002 \\
 &  & 20 & 0.031 \(\pm\) .008 & 0.127 \(\pm\) .010 & 0.539 \(\pm\) .005 & 0.874 \(\pm\) .007 \\
 &  & 50 & 0.007 \(\pm\) .001 & 0.034 \(\pm\) .008 & 0.560 \(\pm\) .002 & 0.936 \(\pm\) .003 \\
 &  & 100 & 0.007 \(\pm\) .001 & 0.019 \(\pm\) .003 & 0.585 \(\pm\) .001 & 0.976 \(\pm\) .002 \\
Memory-bank LSTM & AAPL & 10 & 0.076 \(\pm\) .017 & 0.125 \(\pm\) .029 & 0.512 \(\pm\) .019 & 0.870 \(\pm\) .029 \\
 &  & 20 & 0.022 \(\pm\) .007 & 0.051 \(\pm\) .009 & 0.589 \(\pm\) .006 & 0.978 \(\pm\) .010 \\
 &  & 50 & 0.057 \(\pm\) .026 & 0.125 \(\pm\) .027 & 0.628 \(\pm\) .016 & 1.034 \(\pm\) .026 \\
 &  & 100 & 0.028 \(\pm\) .003 & 0.068 \(\pm\) .006 & 0.635 \(\pm\) .001 & 1.053 \(\pm\) .002 \\
 & NVDA & 10 & 0.046 \(\pm\) .012 & 0.092 \(\pm\) .023 & 0.454 \(\pm\) .013 & 0.730 \(\pm\) .014 \\
 &  & 20 & 0.023 \(\pm\) .009 & 0.056 \(\pm\) .018 & 0.502 \(\pm\) .005 & 0.819 \(\pm\) .006 \\
 &  & 50 & 0.022 \(\pm\) .001 & 0.073 \(\pm\) .006 & 0.569 \(\pm\) .002 & 0.938 \(\pm\) .003 \\
 &  & 100 & 0.006 \(\pm\) .002 & 0.041 \(\pm\) .005 & 0.602 \(\pm\) .001 & 0.993 \(\pm\) .004 \\
 & TSLA & 10 & 0.051 \(\pm\) .009 & 0.099 \(\pm\) .027 & 0.498 \(\pm\) .015 & 0.834 \(\pm\) .012 \\
 &  & 20 & 0.035 \(\pm\) .004 & 0.122 \(\pm\) .007 & 0.535 \(\pm\) .001 & 0.867 \(\pm\) .003 \\
 &  & 50 & 0.006 \(\pm\) .001 & 0.032 \(\pm\) .008 & 0.560 \(\pm\) .001 & 0.936 \(\pm\) .002 \\
 &  & 100 & 0.005 \(\pm\) .002 & 0.017 \(\pm\) .002 & 0.586 \(\pm\) .000 & 0.976 \(\pm\) .004 \\
PMT-Pure & AAPL & 10 & 0.108 \(\pm\) .009 & 0.175 \(\pm\) .015 & 0.478 \(\pm\) .012 & 0.839 \(\pm\) .024 \\
 &  & 20 & 0.039 \(\pm\) .012 & 0.050 \(\pm\) .004 & 0.572 \(\pm\) .007 & 0.958 \(\pm\) .008 \\
 &  & 50 & 0.233 \(\pm\) .015 & 0.294 \(\pm\) .006 & 0.799 \(\pm\) .006 & 1.357 \(\pm\) .012 \\
 &  & 100 & 0.027 \(\pm\) .007 & 0.096 \(\pm\) .003 & 0.637 \(\pm\) .012 & 1.055 \(\pm\) .005 \\
 & NVDA & 10 & 0.030 \(\pm\) .012 & 0.106 \(\pm\) .007 & 0.445 \(\pm\) .018 & 0.742 \(\pm\) .010 \\
 &  & 20 & 0.025 \(\pm\) .016 & 0.120 \(\pm\) .009 & 0.504 \(\pm\) .014 & 0.844 \(\pm\) .006 \\
 &  & 50 & 0.041 \(\pm\) .008 & 0.125 \(\pm\) .019 & 0.591 \(\pm\) .011 & 0.976 \(\pm\) .015 \\
 &  & 100 & 0.097 \(\pm\) .017 & 0.117 \(\pm\) .013 & 0.639 \(\pm\) .005 & 1.051 \(\pm\) .016 \\
 & TSLA & 10 & 0.059 \(\pm\) .009 & 0.196 \(\pm\) .014 & 0.501 \(\pm\) .006 & 0.864 \(\pm\) .018 \\
 &  & 20 & 0.037 \(\pm\) .011 & 0.152 \(\pm\) .017 & 0.561 \(\pm\) .010 & 0.929 \(\pm\) .007 \\
 &  & 50 & 0.029 \(\pm\) .019 & 0.076 \(\pm\) .008 & 0.609 \(\pm\) .015 & 1.007 \(\pm\) .012 \\
 &  & 100 & 0.020 \(\pm\) .006 & 0.051 \(\pm\) .016 & 0.614 \(\pm\) .013 & 1.016 \(\pm\) .009 \\
PMT & AAPL & 10 & 0.133 \(\pm\) .018 & 0.207 \(\pm\) .011 & 0.472 \(\pm\) .007 & 0.833 \(\pm\) .014 \\
 &  & 20 & 0.030 \(\pm\) .005 & 0.044 \(\pm\) .015 & 0.558 \(\pm\) .012 & 0.931 \(\pm\) .019 \\
 &  & 50 & 0.248 \(\pm\) .013 & 0.304 \(\pm\) .009 & 0.804 \(\pm\) .016 & 1.370 \(\pm\) .006 \\
 &  & 100 & 0.042 \(\pm\) .010 & 0.096 \(\pm\) .018 & 0.635 \(\pm\) .008 & 1.050 \(\pm\) .017 \\
 & NVDA & 10 & 0.065 \(\pm\) .014 & 0.098 \(\pm\) .006 & 0.460 \(\pm\) .019 & 0.746 \(\pm\) .011 \\
 &  & 20 & 0.050 \(\pm\) .007 & 0.089 \(\pm\) .013 & 0.515 \(\pm\) .016 & 0.842 \(\pm\) .009 \\
 &  & 50 & 0.061 \(\pm\) .015 & 0.124 \(\pm\) .010 & 0.590 \(\pm\) .005 & 0.972 \(\pm\) .018 \\
 &  & 100 & 0.068 \(\pm\) .012 & 0.113 \(\pm\) .017 & 0.631 \(\pm\) .008 & 1.034 \(\pm\) .014 \\
 & TSLA & 10 & 0.033 \(\pm\) .016 & 0.109 \(\pm\) .009 & 0.493 \(\pm\) .012 & 0.825 \(\pm\) .007 \\
 &  & 20 & 0.012 \(\pm\) .008 & 0.105 \(\pm\) .019 & 0.500 \(\pm\) .014 & 0.825 \(\pm\) .011 \\
 &  & 50 & 0.029 \(\pm\) .013 & 0.047 \(\pm\) .006 & 0.580 \(\pm\) .017 & 0.960 \(\pm\) .010 \\
 &  & 100 & 0.014 \(\pm\) .009 & 0.032 \(\pm\) .015 & 0.600 \(\pm\) .005 & 0.994 \(\pm\) .018 \\
PMT-Recall & AAPL & 10 & 0.018 \(\pm\) .011 & 0.039 \(\pm\) .017 & 0.490 \(\pm\) .008 & 0.821 \(\pm\) .014 \\
 &  & 20 & 0.027 \(\pm\) .006 & 0.050 \(\pm\) .012 & 0.551 \(\pm\) .019 & 0.922 \(\pm\) .010 \\
 &  & 50 & 0.047 \(\pm\) .015 & 0.149 \(\pm\) .009 & 0.604 \(\pm\) .013 & 0.994 \(\pm\) .007 \\
 &  & 100 & 0.065 \(\pm\) .018 & 0.143 \(\pm\) .005 & 0.650 \(\pm\) .016 & 1.073 \(\pm\) .011 \\
 & NVDA & 10 & 0.033 \(\pm\) .010 & 0.088 \(\pm\) .014 & 0.454 \(\pm\) .006 & 0.739 \(\pm\) .018 \\
 &  & 20 & 0.081 \(\pm\) .017 & 0.153 \(\pm\) .008 & 0.522 \(\pm\) .012 & 0.847 \(\pm\) .015 \\
 &  & 50 & 0.048 \(\pm\) .009 & 0.098 \(\pm\) .019 & 0.580 \(\pm\) .011 & 0.954 \(\pm\) .005 \\
 &  & 100 & 0.113 \(\pm\) .013 & 0.131 \(\pm\) .007 & 0.649 \(\pm\) .016 & 1.063 \(\pm\) .010 \\
 & TSLA & 10 & 0.028 \(\pm\) .014 & 0.045 \(\pm\) .008 & 0.466 \(\pm\) .018 & 0.781 \(\pm\) .012 \\
 &  & 20 & 0.025 \(\pm\) .006 & 0.106 \(\pm\) .016 & 0.519 \(\pm\) .009 & 0.847 \(\pm\) .013 \\
 &  & 50 & 0.032 \(\pm\) .019 & 0.067 \(\pm\) .010 & 0.574 \(\pm\) .015 & 0.950 \(\pm\) .007 \\
 &  & 100 & 0.032 \(\pm\) .011 & 0.075 \(\pm\) .005 & 0.599 \(\pm\) .017 & 0.993 \(\pm\) .014 \\
PMT-Stacked & AAPL & 10 & 0.062 \(\pm\) .008 & 0.081 \(\pm\) .015 & 0.505 \(\pm\) .011 & 0.852 \(\pm\) .019 \\
 &  & 20 & 0.037 \(\pm\) .013 & 0.053 \(\pm\) .006 & 0.559 \(\pm\) .017 & 0.932 \(\pm\) .010 \\
 &  & 50 & 0.061 \(\pm\) .016 & 0.088 \(\pm\) .009 & 0.573 \(\pm\) .014 & 0.954 \(\pm\) .007 \\
 &  & 100 & 0.044 \(\pm\) .005 & 0.082 \(\pm\) .018 & 0.641 \(\pm\) .012 & 1.060 \(\pm\) .015 \\
 & NVDA & 10 & 0.024 \(\pm\) .010 & 0.061 \(\pm\) .017 & 0.469 \(\pm\) .006 & 0.772 \(\pm\) .013 \\
 &  & 20 & 0.062 \(\pm\) .014 & 0.087 \(\pm\) .008 & 0.495 \(\pm\) .019 & 0.820 \(\pm\) .011 \\
 &  & 50 & 0.013 \(\pm\) .005 & 0.075 \(\pm\) .015 & 0.582 \(\pm\) .010 & 0.967 \(\pm\) .018 \\
 &  & 100 & 0.029 \(\pm\) .012 & 0.066 \(\pm\) .007 & 0.629 \(\pm\) .016 & 1.037 \(\pm\) .009 \\
 & TSLA & 10 & 0.089 \(\pm\) .019 & 0.136 \(\pm\) .011 & 0.465 \(\pm\) .014 & 0.786 \(\pm\) .006 \\
 &  & 20 & 0.069 \(\pm\) .008 & 0.092 \(\pm\) .016 & 0.512 \(\pm\) .010 & 0.798 \(\pm\) .017 \\
 &  & 50 & 0.032 \(\pm\) .013 & 0.086 \(\pm\) .005 & 0.588 \(\pm\) .018 & 0.972 \(\pm\) .009 \\
 &  & 100 & 0.013 \(\pm\) .008 & 0.032 \(\pm\) .007 & 0.598 \(\pm\) .012 & 0.992 \(\pm\) .016 \\
\end{longtable}
\endgroup

\section*{Appendix H: Hyperparameters}

Every model of the memory ablation is tuned in a separate study for each asset and horizon (Appendix D.4). Table S15 gives the search space and the settings fixed across all studies. Tables S16 and S17 list the configuration selected in each study, which is the configuration retrained under eight seeds and evaluated in Section~VII.

\begingroup\footnotesize\setlength{\tabcolsep}{4pt}
\begin{longtable}{@{}>{\raggedright\arraybackslash}p{0.30\linewidth}>{\raggedright\arraybackslash}p{0.36\linewidth}>{\raggedright\arraybackslash}p{0.28\linewidth}@{}}
\caption{Hyperparameter search space for the memory ablation. Learning rates, weight decay, and the memory step-size ceiling \(\gamma_{\max}\) are sampled log-uniformly. Baseline models use width \(d=256\); test-time training (TTT) models jointly tune width and the number of attention heads. The neural memory itself is single-head in every TTT model.}\label{tab:s15}\\
\toprule
Hyperparameter & Search space / value & Model(s) \\
\midrule
\endfirsthead
\multicolumn{3}{@{}l}{\emph{Table~S15, continued}} \\
\toprule
Hyperparameter & Search space / value & Model(s) \\
\midrule
\endhead
\midrule
\multicolumn{3}{@{}r}{\emph{continued on next page}} \\
\endfoot
\bottomrule
\endlastfoot
\multicolumn{3}{@{}l}{\emph{Optimizer and schedule}} \\
Peak learning rate \(\eta_{\max}\) & \([5\times10^{-6},\,5\times10^{-5}]\) & TTT models \\
Learning-rate ratio \(\omega\) & \([0.05,\,0.30]\) & TTT models \\
Weight decay & \([10^{-3},\,5\times10^{-2}]\) & TTT models \\
Adam \((\beta_1,\beta_2,\epsilon)\) & \((0.9,\,0.98,\,10^{-6})\) (fixed) & TTT models \\
Learning rate & \([10^{-4},\,5\times10^{-4}]\) & Transformer \\
 & \([3\times10^{-4},\,2\times10^{-3}]\) & LSTM \\
 & \([10^{-4},\,6\times10^{-4}]\) & Stateful LSTM \\
 & \([3\times10^{-5},\,10^{-3}]\) & Memory-bank LSTM \\
Weight decay & \([0.01,\,0.1]\) & Transformer \\
 & \([0.005,\,0.03]\) & LSTM \\
 & \([0.005,\,0.1]\) & Stateful LSTM \\
 & \([10^{-5},\,5\times10^{-2}]\) & Memory-bank LSTM \\
\addlinespace
\multicolumn{3}{@{}l}{\emph{Architecture: test-time training}} \\
Width \(d\) & \(\{128,160,192,224,256\}\) & TTT models \\
Attention heads & head dimension \(d/\text{heads}\geq64\) & TTT models with attention blocks \\
Neural-memory heads & \(1\) (fixed) & TTT models \\
Model depth & \(1\) (fixed) or \(\{2,3,4\}\) & PMT-Pure and PMT / PMT-Stacked and PMT-Recall \\
Memory MLP depth & \(\{1,2,3\}\) & TTT models \\
Memory chunk length & \(\{128,256,512\}\) & TTT models \\
Memory batch size & \(\{\text{chunk},\,2\,\text{chunk}\}\); must divide \(T\) & TTT models \\
Momentum order & \(\{1,2\}\) & TTT models \\
Memory step scale \(\gamma_{\max}\) & \([0.3,\,3.0]\) & TTT models \\
Initial step / momentum / decay bias & \([-3,-1]\) / \([-0.5,1]\) / \([-3,-1.5]\) & TTT models \\
Attention dropout & \([0,\,0.3]\) & TTT models with attention blocks \\
Memory MLP gating & SwiGLU (fixed) & TTT models \\
\addlinespace
\multicolumn{3}{@{}l}{\emph{Architecture: baselines}} \\
Transformer depth & \(\{2,\ldots,6\}\) & Transformer \\
Feed-forward multiplier & \(\{2,3,4\}\) & Transformer \\
Attention heads & \(4\); head dimension \(d/4\) (fixed) & Transformer \\
Dropout & \([0.05,\,0.25]\) & Transformer \\
LSTM layers & \(\{1,2,3,4\}\) & LSTM family \\
Inter-layer dropout & LSTM: \([0.05,\,0.30]\); Stateful and memory-bank LSTM: \([0,\,0.30]\) & LSTM family \\
Memory-bank size & \(\{64,128,256\}\) & Memory-bank LSTM \\
Retrieval heads & \(\{2,4\}\) & Memory-bank LSTM \\
\end{longtable}
\endgroup

\begingroup\footnotesize\setlength{\tabcolsep}{4pt}
\begin{longtable}{@{}llrlrr@{}}
\caption{Selected hyperparameters of the baselines, per model, asset and horizon \(h\) (events ahead). Structure gives the Transformer's depth \(L\), FFN width multiplier (ff) and dropout; for the LSTM family the number of layers \(L\) and dropout; and for the memory-bank LSTM additionally the bank size \(N\) and the number of retrieval heads. Dropout is \(0\) for single-layer LSTMs. \(\eta\) is the base learning rate; the schedule peaks at \(\alpha\eta\) with the fixed per-model multiplier \(\alpha\) of Appendix D.4. Width is \(d=256\) throughout, and the Transformer has \(4\) attention heads.}\label{tab:s16}\\
\toprule
Model & Asset & \(h\) & Structure & \(\eta\) & Weight decay \\
\midrule
\endfirsthead
\multicolumn{6}{@{}l}{\emph{Table~S16, continued}} \\
\toprule
Model & Asset & \(h\) & Structure & \(\eta\) & Weight decay \\
\midrule
\endhead
\midrule
\multicolumn{6}{@{}r}{\emph{continued on next page}} \\
\endfoot
\bottomrule
\endlastfoot
Transformer & AAPL & 10 & \(L{=}2\), ff \(3\), dropout \(0.11\) & \(4.9{\times}10^{-4}\) & \(3.5{\times}10^{-2}\) \\
 &  & 20 & \(L{=}3\), ff \(2\), dropout \(0.08\) & \(1.4{\times}10^{-4}\) & \(4.3{\times}10^{-2}\) \\
 &  & 50 & \(L{=}2\), ff \(3\), dropout \(0.08\) & \(2.1{\times}10^{-4}\) & \(1.1{\times}10^{-2}\) \\
 &  & 100 & \(L{=}3\), ff \(2\), dropout \(0.08\) & \(1.2{\times}10^{-4}\) & \(4.1{\times}10^{-2}\) \\
 & NVDA & 10 & \(L{=}2\), ff \(3\), dropout \(0.11\) & \(4.9{\times}10^{-4}\) & \(3.5{\times}10^{-2}\) \\
 &  & 20 & \(L{=}3\), ff \(3\), dropout \(0.20\) & \(3.8{\times}10^{-4}\) & \(1.3{\times}10^{-2}\) \\
 &  & 50 & \(L{=}5\), ff \(2\), dropout \(0.07\) & \(1.2{\times}10^{-4}\) & \(7.7{\times}10^{-2}\) \\
 &  & 100 & \(L{=}3\), ff \(2\), dropout \(0.08\) & \(1.2{\times}10^{-4}\) & \(4.1{\times}10^{-2}\) \\
 & TSLA & 10 & \(L{=}4\), ff \(2\), dropout \(0.20\) & \(1.8{\times}10^{-4}\) & \(8.9{\times}10^{-2}\) \\
 &  & 20 & \(L{=}3\), ff \(2\), dropout \(0.08\) & \(1.2{\times}10^{-4}\) & \(4.1{\times}10^{-2}\) \\
 &  & 50 & \(L{=}3\), ff \(3\), dropout \(0.20\) & \(3.8{\times}10^{-4}\) & \(1.3{\times}10^{-2}\) \\
 &  & 100 & \(L{=}3\), ff \(2\), dropout \(0.08\) & \(1.2{\times}10^{-4}\) & \(4.1{\times}10^{-2}\) \\
LSTM & AAPL & 10 & \(L{=}1\), dropout \(0\) & \(3.7{\times}10^{-4}\) & \(1.5{\times}10^{-2}\) \\
 &  & 20 & \(L{=}3\), dropout \(0.20\) & \(6.1{\times}10^{-4}\) & \(2.7{\times}10^{-2}\) \\
 &  & 50 & \(L{=}3\), dropout \(0.20\) & \(6.1{\times}10^{-4}\) & \(2.7{\times}10^{-2}\) \\
 &  & 100 & \(L{=}3\), dropout \(0.20\) & \(6.1{\times}10^{-4}\) & \(2.7{\times}10^{-2}\) \\
 & NVDA & 10 & \(L{=}1\), dropout \(0\) & \(4.0{\times}10^{-4}\) & \(6.6{\times}10^{-3}\) \\
 &  & 20 & \(L{=}1\), dropout \(0\) & \(3.7{\times}10^{-4}\) & \(1.5{\times}10^{-2}\) \\
 &  & 50 & \(L{=}1\), dropout \(0\) & \(3.7{\times}10^{-4}\) & \(1.5{\times}10^{-2}\) \\
 &  & 100 & \(L{=}1\), dropout \(0\) & \(3.7{\times}10^{-4}\) & \(1.5{\times}10^{-2}\) \\
 & TSLA & 10 & \(L{=}3\), dropout \(0.20\) & \(6.1{\times}10^{-4}\) & \(2.7{\times}10^{-2}\) \\
 &  & 20 & \(L{=}1\), dropout \(0\) & \(3.7{\times}10^{-4}\) & \(1.5{\times}10^{-2}\) \\
 &  & 50 & \(L{=}1\), dropout \(0\) & \(3.7{\times}10^{-4}\) & \(1.5{\times}10^{-2}\) \\
 &  & 100 & \(L{=}1\), dropout \(0\) & \(3.7{\times}10^{-4}\) & \(1.5{\times}10^{-2}\) \\
Stateful LSTM & AAPL & 10 & \(L{=}1\), dropout \(0\) & \(1.7{\times}10^{-4}\) & \(4.1{\times}10^{-2}\) \\
 &  & 20 & \(L{=}3\), dropout \(0.18\) & \(2.0{\times}10^{-4}\) & \(8.6{\times}10^{-2}\) \\
 &  & 50 & \(L{=}3\), dropout \(0.12\) & \(2.0{\times}10^{-4}\) & \(8.6{\times}10^{-2}\) \\
 &  & 100 & \(L{=}1\), dropout \(0\) & \(1.2{\times}10^{-4}\) & \(3.1{\times}10^{-2}\) \\
 & NVDA & 10 & \(L{=}3\), dropout \(0.07\) & \(2.0{\times}10^{-4}\) & \(8.6{\times}10^{-2}\) \\
 &  & 20 & \(L{=}2\), dropout \(0.12\) & \(5.9{\times}10^{-4}\) & \(2.6{\times}10^{-2}\) \\
 &  & 50 & \(L{=}2\), dropout \(0.15\) & \(5.9{\times}10^{-4}\) & \(2.6{\times}10^{-2}\) \\
 &  & 100 & \(L{=}1\), dropout \(0\) & \(1.7{\times}10^{-4}\) & \(4.1{\times}10^{-2}\) \\
 & TSLA & 10 & \(L{=}3\), dropout \(0.08\) & \(2.0{\times}10^{-4}\) & \(8.6{\times}10^{-2}\) \\
 &  & 20 & \(L{=}3\), dropout \(0.06\) & \(2.0{\times}10^{-4}\) & \(8.6{\times}10^{-2}\) \\
 &  & 50 & \(L{=}1\), dropout \(0\) & \(1.7{\times}10^{-4}\) & \(4.1{\times}10^{-2}\) \\
 &  & 100 & \(L{=}1\), dropout \(0\) & \(1.2{\times}10^{-4}\) & \(3.1{\times}10^{-2}\) \\
Memory-bank LSTM & AAPL & 10 & \(L{=}2\), dropout \(0.13\), \(N{=}256\), heads \(2\) & \(3.6{\times}10^{-4}\) & \(3.6{\times}10^{-2}\) \\
 &  & 20 & \(L{=}3\), dropout \(0.30\), \(N{=}128\), heads \(2\) & \(2.7{\times}10^{-4}\) & \(1.5{\times}10^{-2}\) \\
 &  & 50 & \(L{=}1\), dropout \(0\), \(N{=}256\), heads \(2\) & \(4.5{\times}10^{-5}\) & \(1.8{\times}10^{-3}\) \\
 &  & 100 & \(L{=}3\), dropout \(0.18\), \(N{=}64\), heads \(2\) & \(1.1{\times}10^{-4}\) & \(3.3{\times}10^{-2}\) \\
 & NVDA & 10 & \(L{=}3\), dropout \(0.11\), \(N{=}128\), heads \(4\) & \(5.6{\times}10^{-4}\) & \(2.4{\times}10^{-5}\) \\
 &  & 20 & \(L{=}3\), dropout \(0.11\), \(N{=}128\), heads \(4\) & \(5.6{\times}10^{-4}\) & \(2.4{\times}10^{-5}\) \\
 &  & 50 & \(L{=}3\), dropout \(0.30\), \(N{=}128\), heads \(2\) & \(2.7{\times}10^{-4}\) & \(1.5{\times}10^{-2}\) \\
 &  & 100 & \(L{=}3\), dropout \(0.30\), \(N{=}128\), heads \(2\) & \(2.7{\times}10^{-4}\) & \(1.5{\times}10^{-2}\) \\
 & TSLA & 10 & \(L{=}3\), dropout \(0.11\), \(N{=}128\), heads \(4\) & \(5.6{\times}10^{-4}\) & \(2.4{\times}10^{-5}\) \\
 &  & 20 & \(L{=}3\), dropout \(0.18\), \(N{=}64\), heads \(2\) & \(1.1{\times}10^{-4}\) & \(3.3{\times}10^{-2}\) \\
 &  & 50 & \(L{=}3\), dropout \(0.30\), \(N{=}128\), heads \(2\) & \(2.7{\times}10^{-4}\) & \(1.5{\times}10^{-2}\) \\
 &  & 100 & \(L{=}3\), dropout \(0.18\), \(N{=}64\), heads \(2\) & \(1.1{\times}10^{-4}\) & \(3.3{\times}10^{-2}\) \\
\end{longtable}
\endgroup

\begingroup\footnotesize\setlength{\tabcolsep}{3pt}
\begin{longtable}{@{}>{\raggedright\arraybackslash}p{0.13\linewidth}lrrrrrrrrr@{}}
\caption{Selected hyperparameters of the test-time-training variants, per model, asset and horizon \(h\). d/heads: model width and number of attention heads; heads are shown as -- for PMT-Pure, which has no attention, and the neural memory is single-head in every variant. Depth: number of memory layers, fixed at 1 for PMT-Pure and PMT. MLP: memory MLP depth. Chunk/batch: memory chunk length \(T_c\) and test-time-training batch, in events. The one-cycle schedule starts at \(\omega\eta_{\max}\) and peaks at \(\eta_{\max}\). Attn. dropout: rate inside the causal attention blocks; shown as -- for PMT-Pure. Momentum order, the memory step scale \(\gamma_{\max}\), and the initial step-size, momentum and decay biases are also tuned and omitted for space. AdamW \(\beta_1,\beta_2,\epsilon\) and SwiGLU memory gating are fixed (Table S15), as are a memory MLP expansion factor of 2, query/key LayerNorm and logarithmic RoPE compression. The one-cycle schedule warms up over the first 10\% of steps and anneals with a cosine to \(\omega\eta_{\max}/1000\); gradients are clipped at norm 1 and each update accumulates 4 day-parallel groups.}\label{tab:s17}\\
\toprule
Model & Asset & \(h\) & \(d\)/heads & Depth & MLP & \makecell[r]{Chunk/\\batch} & \(\eta_{\max}\) & \(\omega\) & \makecell[r]{Wt.\\decay} & \makecell[r]{Attn.\\dropout} \\
\midrule
\endfirsthead
\multicolumn{11}{@{}l}{\emph{Table~S17, continued}} \\
\toprule
Model & Asset & \(h\) & \(d\)/heads & Depth & MLP & \makecell[r]{Chunk/\\batch} & \(\eta_{\max}\) & \(\omega\) & \makecell[r]{Wt.\\decay} & \makecell[r]{Attn.\\dropout} \\
\midrule
\endhead
\midrule
\multicolumn{11}{@{}r}{\emph{continued on next page}} \\
\endfoot
\bottomrule
\endlastfoot
PMT-Pure & AAPL & 10 & 256/-- & 1 & 2 & 512/512 & \(2.27{\times}10^{-5}\) & 0.088 & 0.0161 & -- \\
 &  & 20 & 256/-- & 1 & 2 & 128/128 & \(1.42{\times}10^{-5}\) & 0.070 & 0.0055 & -- \\
 &  & 50 & 192/-- & 1 & 3 & 128/128 & \(7.28{\times}10^{-6}\) & 0.051 & 0.0018 & -- \\
 &  & 100 & 224/-- & 1 & 3 & 256/256 & \(9.59{\times}10^{-6}\) & 0.057 & 0.0201 & -- \\
 & NVDA & 10 & 256/-- & 1 & 2 & 512/512 & \(3.65{\times}10^{-5}\) & 0.192 & 0.0014 & -- \\
 &  & 20 & 192/-- & 1 & 3 & 512/512 & \(6.45{\times}10^{-6}\) & 0.087 & 0.0218 & -- \\
 &  & 50 & 256/-- & 1 & 3 & 128/128 & \(2.17{\times}10^{-5}\) & 0.107 & 0.0019 & -- \\
 &  & 100 & 160/-- & 1 & 1 & 256/256 & \(6.83{\times}10^{-6}\) & 0.270 & 0.0013 & -- \\
 & TSLA & 10 & 192/-- & 1 & 1 & 256/512 & \(2.60{\times}10^{-5}\) & 0.169 & 0.0318 & -- \\
 &  & 20 & 160/-- & 1 & 1 & 512/512 & \(2.53{\times}10^{-5}\) & 0.216 & 0.0057 & -- \\
 &  & 50 & 192/-- & 1 & 1 & 128/256 & \(1.09{\times}10^{-5}\) & 0.184 & 0.0126 & -- \\
 &  & 100 & 192/-- & 1 & 1 & 512/512 & \(5.25{\times}10^{-6}\) & 0.186 & 0.0183 & -- \\
PMT & AAPL & 10 & 256/2 & 1 & 3 & 512/512 & \(6.95{\times}10^{-6}\) & 0.070 & 0.0394 & 0.12 \\
 &  & 20 & 160/1 & 1 & 3 & 256/512 & \(8.60{\times}10^{-6}\) & 0.165 & 0.0043 & 0.15 \\
 &  & 50 & 192/2 & 1 & 3 & 256/256 & \(8.59{\times}10^{-6}\) & 0.174 & 0.0012 & 0.09 \\
 &  & 100 & 256/4 & 1 & 3 & 128/128 & \(3.36{\times}10^{-5}\) & 0.171 & 0.0055 & 0.13 \\
 & NVDA & 10 & 224/2 & 1 & 3 & 256/256 & \(2.73{\times}10^{-5}\) & 0.128 & 0.0015 & 0.12 \\
 &  & 20 & 256/2 & 1 & 1 & 256/256 & \(8.51{\times}10^{-6}\) & 0.117 & 0.0488 & 0.17 \\
 &  & 50 & 128/2 & 1 & 2 & 256/512 & \(1.72{\times}10^{-5}\) & 0.289 & 0.0166 & 0.08 \\
 &  & 100 & 256/2 & 1 & 2 & 256/256 & \(2.24{\times}10^{-5}\) & 0.171 & 0.0056 & 0.21 \\
 & TSLA & 10 & 160/2 & 1 & 2 & 512/512 & \(4.28{\times}10^{-5}\) & 0.076 & 0.0013 & 0.15 \\
 &  & 20 & 192/1 & 1 & 2 & 128/128 & \(5.31{\times}10^{-6}\) & 0.085 & 0.0028 & 0.08 \\
 &  & 50 & 224/2 & 1 & 2 & 512/512 & \(1.73{\times}10^{-5}\) & 0.156 & 0.0050 & 0.12 \\
 &  & 100 & 128/2 & 1 & 2 & 128/256 & \(5.46{\times}10^{-6}\) & 0.058 & 0.0176 & 0.21 \\
PMT-Recall & AAPL & 10 & 256/1 & 4 & 1 & 256/256 & \(3.79{\times}10^{-5}\) & 0.071 & 0.0187 & 0.19 \\
 &  & 20 & 160/2 & 2 & 3 & 128/256 & \(2.91{\times}10^{-5}\) & 0.251 & 0.0093 & 0.12 \\
 &  & 50 & 256/2 & 4 & 3 & 128/256 & \(3.53{\times}10^{-5}\) & 0.167 & 0.0014 & 0.16 \\
 &  & 100 & 160/1 & 3 & 3 & 128/128 & \(3.44{\times}10^{-5}\) & 0.121 & 0.0055 & 0.24 \\
 & NVDA & 10 & 224/1 & 3 & 2 & 128/256 & \(6.34{\times}10^{-6}\) & 0.262 & 0.0132 & 0.12 \\
 &  & 20 & 192/2 & 2 & 2 & 256/256 & \(4.25{\times}10^{-5}\) & 0.070 & 0.0022 & 0.16 \\
 &  & 50 & 256/1 & 2 & 2 & 512/512 & \(1.09{\times}10^{-5}\) & 0.059 & 0.0304 & 0.18 \\
 &  & 100 & 256/2 & 2 & 1 & 512/512 & \(1.12{\times}10^{-5}\) & 0.264 & 0.0010 & 0.07 \\
 & TSLA & 10 & 128/2 & 4 & 2 & 512/512 & \(2.48{\times}10^{-5}\) & 0.290 & 0.0292 & 0.12 \\
 &  & 20 & 160/2 & 3 & 1 & 256/512 & \(4.39{\times}10^{-5}\) & 0.163 & 0.0036 & 0.15 \\
 &  & 50 & 128/2 & 4 & 3 & 128/256 & \(1.26{\times}10^{-5}\) & 0.229 & 0.0252 & 0.16 \\
 &  & 100 & 256/4 & 3 & 3 & 256/512 & \(7.32{\times}10^{-6}\) & 0.257 & 0.0019 & 0.26 \\
PMT-Stacked & AAPL & 10 & 224/1 & 2 & 1 & 512/512 & \(6.19{\times}10^{-6}\) & 0.190 & 0.0024 & 0.05 \\
 &  & 20 & 224/1 & 2 & 3 & 256/256 & \(9.66{\times}10^{-6}\) & 0.102 & 0.0367 & 0.09 \\
 &  & 50 & 256/2 & 2 & 3 & 128/128 & \(5.77{\times}10^{-6}\) & 0.121 & 0.0011 & 0.12 \\
 &  & 100 & 128/1 & 3 & 1 & 512/512 & \(4.20{\times}10^{-5}\) & 0.225 & 0.0243 & 0.07 \\
 & NVDA & 10 & 224/1 & 3 & 3 & 128/256 & \(1.19{\times}10^{-5}\) & 0.148 & 0.0261 & 0.25 \\
 &  & 20 & 224/1 & 4 & 3 & 256/512 & \(1.45{\times}10^{-5}\) & 0.148 & 0.0054 & 0.23 \\
 &  & 50 & 128/2 & 3 & 2 & 512/512 & \(5.87{\times}10^{-6}\) & 0.222 & 0.0088 & 0.17 \\
 &  & 100 & 160/1 & 4 & 2 & 256/512 & \(1.47{\times}10^{-5}\) & 0.171 & 0.0048 & 0.06 \\
 & TSLA & 10 & 256/4 & 4 & 3 & 128/256 & \(1.38{\times}10^{-5}\) & 0.275 & 0.0197 & 0.08 \\
 &  & 20 & 224/1 & 4 & 3 & 512/512 & \(2.49{\times}10^{-5}\) & 0.077 & 0.0344 & 0.22 \\
 &  & 50 & 160/2 & 3 & 2 & 512/512 & \(1.84{\times}10^{-5}\) & 0.065 & 0.0205 & 0.16 \\
 &  & 100 & 224/2 & 2 & 1 & 128/256 & \(9.40{\times}10^{-6}\) & 0.123 & 0.0119 & 0.19 \\
\end{longtable}
\endgroup